%% file: main.tex
\pdfoutput=1
\documentclass[11pt,letterpaper]{article}
\usepackage[margin=1in]{geometry}
\usepackage[T1]{fontenc}
\usepackage{lmodern,microtype}
\usepackage{amsmath,amssymb,amsthm,mathtools}
\usepackage{enumitem,booktabs,array}
\usepackage{graphicx,xcolor}
\usepackage[numbers,sort&compress]{natbib}
\usepackage{xurl}
\usepackage[colorlinks=true,linkcolor=blue!45!black,citecolor=blue!45!black,
  urlcolor=blue!45!black]{hyperref}
\hypersetup{pdftitle={Weighted Steiner Tree in Subexponential Time},
  pdfauthor={MohammadTaghi Hajiaghayi and Danny Mittal}}
\setlist{itemsep=2pt,topsep=4pt}

\newtheorem{theorem}{Theorem}[section]
\newtheorem{lemma}[theorem]{Lemma}
\newtheorem{proposition}[theorem]{Proposition}
\newtheorem{corollary}[theorem]{Corollary}
\newtheorem{claim}[theorem]{Claim}
\newtheorem{fact}[theorem]{Fact}
\newtheorem{hypothesis}[theorem]{Hypothesis}
\theoremstyle{definition}
\newtheorem{definition}[theorem]{Definition}
\theoremstyle{remark}
\newtheorem{remark}[theorem]{Remark}

\newcommand{\E}{\mathbb E}
\newcommand{\Z}{\mathbb Z}
\newcommand{\N}{\mathbb N}

\newcommand{\MSF}{\operatorname{MSF}}
\newcommand{\poly}{\operatorname{poly}}
\newcommand{\sgn}{\operatorname{sgn}}
\newcommand{\supp}{\operatorname{supp}}

\newcommand{\prob}[1]{\textup{\textsc{#1}}}

\title{\vspace{-1.0em}Weighted Steiner Tree in Subexponential Time}
\author{MohammadTaghi Hajiaghayi\thanks{University of Maryland, College Park. Email: \texttt{hajiaghayi@gmail.com}.}
\and Danny Mittal\thanks{University of Maryland, College Park. Email: \texttt{dannymittal@gmail.com}.}}
\date{}

\begin{document}
\maketitle

\begin{abstract}
We give the first algorithm for \prob{Steiner Tree} with edge costs whose
running time is subexponential in the number $n$ of vertices on graphs of
any density. For integer costs of up to $n^{1-\delta}$ bits, for any constant
$\delta>0$, a deterministic algorithm finds an optimal Steiner tree in time
$2^{O(n\log\log n/\sqrt{\log n})}$, and a second deterministic algorithm runs in
polynomial space and time $2^{O(n(\log\log n)^{3/2}/(\log n)^{1/8})}$. Previously, no subexponential
algorithm was known for \prob{Steiner Tree} with unbounded edge costs, even on
sparse graphs. For other problems with edge costs, such as Hamiltonian cycle
and the traveling salesman problem, the subexponential algorithms derived
from the recent algorithms for counting satisfying assignments apply only to
sparse graphs, since they spend a variable on every edge.

The polynomial-space algorithm also gives the first subexponential
algorithm for \prob{Group Steiner Tree} with edge costs, where the tree must
meet each of $\ell$ given vertex sets. For $\ell=O(n)$ groups it runs in
the same time as for \prob{Steiner Tree}, and it remains subexponential for
every $\ell=o(n\sqrt{\log n}/(\log\log n)^3)$. Previous algorithms, with
running times $3^\ell$ and $2^n$, are exponential once $\ell=\Theta(n)$.

Our main tool is a combinatorial theorem stating that every graph has
$2^{O(n\log\log n/\sqrt{\log n})}$ subgraphs with $O(n(\log n)^{3/2})$ edges
each, such that the minimum spanning forest of every induced subgraph lies
in one of them. The proof combines a vertex-sampling analogue of the
sampling lemma of Karger, Klein and Tarjan with an enumeration of sparse
induced subgraphs. Since an optimal tree can be replaced by the minimum
spanning tree on its own vertex set, this theorem reduces the problem to
sparse graphs. There we give two deterministic solvers based on clique
contraction. The first encodes a tree by parent pointers, so that it pays for
the edges only through the logarithm of the average degree; it is new even
for graphs with $O(n)$ edges.

The same reduction gives the first subexponential algorithms for
edge-weighted \prob{$k$-MST}, \prob{Prize-Collecting Steiner Tree},
\prob{Prize-Collecting Group Steiner Tree}, \prob{Dominating Tree},
\prob{Tree Cover} and the \prob{Generalized Minimum Spanning Tree} on graphs
of any density. Applied to a few copies of the graph, it also gives the
first subexponential algorithms for \prob{Steiner Forest} with a bounded
number of nets, for vertex-disjoint Steiner trees, and for
\prob{Min-Sum Vertex-Disjoint Paths} with a fixed number of pairs. Our
polynomial-space solver also gives the first deterministic polynomial-space
subexponential algorithms for vertex-weighted problems such as
\prob{Connected Dominating Set} and \prob{Connected Vertex Cover}, and,
together with our enumeration of sparse induced subgraphs, for
\prob{Feedback Vertex Set} with large weights and its connected and
independent versions. All our algorithms use the satisfiability algorithms
only through the evaluation of clique-shaped networks, so any faster
evaluation algorithm speeds them up correspondingly, up to a limit of
$2^{n^{1-\gamma}}$ for a constant $\gamma>0$ set by our reductions. The cover theorem extends to every
matroid on the edges of a graph whose rank on the edges induced by any
vertex set $S$ is $O(|S|)$.
\end{abstract}

\input{sections/intro}
\input{sections/prelim}
\input{sections/cover}
\input{sections/enum}

\input{sections/framework}
\input{sections/applications}

\input{sections/counting}

\paragraph{Acknowledgements.}
We thank Saeed Seddighin for useful discussions.

\paragraph{AI use statement.}
The results of this paper were obtained with extensive use of AI systems
(Claude Opus 5.5, Claude Fable 5.2, Gemini 4 Carbon, and GPT-6.2 Astra),
which proposed and checked proofs under the direction of the authors. These
systems were also used, through detailed prompts from the authors, to write
and revise the manuscript. The authors directed the work and are responsible
for the arguments and their presentation.

Our results have been formalized in Lean 4. The formalization was completed using GPT-6.3 Astra and is available online at \href{https://github.com/TlatoaniHJ/weighted-steiner-tree-lean}{https://github.com/TlatoaniHJ/weighted-steiner-tree-lean}.

\bibliographystyle{abbrvnat}
\bibliography{refs}

\appendix
\input{sections/app_polyspace}
\end{document}

%% file: sections/intro.tex
\section{Introduction}\label{sec:intro}

In the \prob{Steiner Tree} problem, we are given a graph $G$ with $n$
vertices, nonnegative edge costs, and a set $T$ of terminals, and we seek a
minimum-cost tree in $G$ that contains every terminal. It is one of Karp's
original NP-complete problems~\cite{Karp72} and a central test case for
exact algorithms. With $k=|T|$, the dynamic program of Dreyfus and
Wagner~\cite{DreyfusWagner71} runs in time $3^k\poly(n)$, and the
subset-convolution and inclusion--exclusion methods of Bj\"orklund,
Husfeldt, Kaski and Koivisto~\cite{BHKK07} and Nederlof~\cite{Nederlof13}
bring this to $2^k\poly(n,W)$ for integer costs bounded by $W$. When the
terminals are a constant fraction of the vertices, all of these algorithms
are exponential in $n$. The fastest algorithms in terms of $n$ run in time
$O(1.42^n)$, in time $O(1.59^n)$ with polynomial space, and in time
$O(1.36^n)$ on unweighted graphs~\cite{FGKLS13}. The Exponential Time
Hypothesis (ETH) of Impagliazzo and Paturi~\cite{IP01,IPZ01} ruled out any
algorithm running in time $2^{o(n)}$, since \prob{3-SAT} with $N$ variables
reduces to \prob{Steiner Tree} on graphs with $O(N)$ vertices.

Recent manuscripts of
OpenAI~\cite{Ope26} and Anthropic~\cite{Ant26} refute ETH by giving
deterministic algorithms that count the satisfying assignments of a $k$-CNF
formula in time subexponential in its number of variables. At the core of
both is a fast algorithm for contracting tensor networks, that is, for
evaluating a sum, over all assignments to $s$ Boolean wires, of a product of
local functions, in time $2^{O(s/\sqrt{\log s})}$. In~\cite{Ant26}, this
takes the form of a contraction algorithm for networks shaped like
cliques. Any problem whose solutions admit a local encoding with $O(n)$
wires therefore becomes solvable in time $2^{o(n)}$, and recent papers
develop such encodings for feedback vertex sets, Hamiltonian cycles,
and weighted counting problems~\cite{KPSXZ27,Gaj27,WuWang26,Bha26}. For \prob{Steiner Tree},
this gives randomized algorithms for the unweighted
problem~\cite{KPSXZ27,Senge26}. In the unweighted problem, a solution is
determined by its vertex set, which takes $n$ bits to describe, and
connectivity can be certified algebraically.

With edge costs, a solution is a set of edges, and the natural encodings use
one variable per edge. One can instead move the costs to vertices by
subdividing every edge, but the resulting graph has $n+m$ vertices for a
graph with $m$ edges. Consequently, the subexponential algorithms known for
problems whose solutions are edge sets run in time $2^{O(s/\sqrt{\log s})}$,
where $s=n\max\{1,\log(m/n)\}$ for weighted and unweighted Hamiltonian
cycles~\cite{Gaj27,WuWang26} and $s=m$ for the traveling salesman problem
with small weights~\cite{Tulsyan26}. These bounds are subexponential in $n$
only for graphs with $n\,2^{o(\sqrt{\log n})}$ and $O(n)$ edges,
respectively. For \prob{Steiner Tree}, subdividing every edge reduces costs
bounded by a constant to unit costs on sparse graphs, but no algorithm subexponential in $n$ was known for unbounded edge
costs, even on sparse graphs, or for costs in $\{1,2\}$ on general graphs,
including metric instances on complete graphs~\cite{HwangRichardsWinter92}.

Replacement suggests a way around the edges. An optimal tree can be
exchanged for the minimum spanning tree of its own vertex set, so an
edge-weighted solution, too, is determined by $n$ bits. An encoding must
still evaluate the cost of that spanning tree, however, and this cost
depends on every edge inside the vertex set, of which a dense graph has
$\Theta(n^2)$. We show that this dependence can be removed.

\subsection{Our results}\label{sec:results}

\begin{theorem}\label{thm:main}
Let $0<\delta<1$ be a constant. \prob{Steiner Tree} on $n$-vertex graphs with nonnegative
integer edge costs (and, optionally, nonnegative integer vertex costs) of at most $n^{1-\delta}$
bits each can be solved by a deterministic algorithm
\begin{enumerate}[label=(\arabic*)]
\item in time $2^{O(n\log\log n/\sqrt{\log n})}$; and
\item in polynomial space and time $2^{O(n(\log\log n)^{3/2}/(\log n)^{1/8})}$,
\end{enumerate}
where the constants in the $O$ depend only on $\delta$.
\end{theorem}

These are the first algorithms subexponential in $n$ for \prob{Steiner Tree}
with edge costs on graphs of any density, even with randomization and
already for costs in $\{1,2\}$, and for unbounded costs they are the first
even on sparse graphs. For unweighted \prob{Steiner Tree} on graphs
of any density, they are the first deterministic algorithms subexponential
in $n$, which answers a question of Senge~\cite{Senge26}.
Part~(2) extends to \prob{Group Steiner Tree} with $\ell$ groups, in time
$2^{O(n(\log\log n)^{3/2}/(\log n)^{1/8}+\ell(\log\log n)^3/\sqrt{\log n})}$
(Corollary~\ref{cor:clauses}), so with $\ell=O(n)$ groups it costs no more
than \prob{Steiner Tree}. The previous bounds, $3^\ell$ by dynamic
programming over sets of groups and $2^n$ by enumeration, are exponential
for $\ell=\Theta(n)$.

The algorithm of part~(1) is assembled from the cover theorem below and a
solver for sparse graphs. For costs that are not bounded by a constant, this
solver is new even for graphs with $O(n)$ edges.

\begin{theorem}[Sparse graphs; see Theorem~\ref{thm:ct-restated}]\label{thm:sparse-intro}
Let $0<\delta<1$ be a constant. \prob{Steiner Tree} on graphs with $n$ vertices and $m$
edges, with integer edge and vertex costs of at most $n^{1-\delta}$ bits each, can be solved by a
deterministic algorithm in time $2^{O(n\log(2+m/n)/\sqrt{\log n})}$. The same
algorithm counts the trees that contain the terminals by number of
vertices, edge cost and vertex cost.
\end{theorem}

Our main tool is a cover theorem for induced minimum spanning forests. Fix
an order on the edges that refines the costs, and write $\MSF(S)$ for
the minimum spanning forest of the subgraph induced by a vertex set $S$.

\begin{theorem}[Cover theorem, informal version of Theorem~\ref{thm:cover}]\label{thm:cover-intro}
For every $n$-vertex graph, there are $2^{O(n\log\log n/\sqrt{\log n})}$
subgraphs, each with $O(n(\log n)^{3/2})$ edges, such that for every vertex
set $S$, one of them contains $\MSF(S)$. They can be listed deterministically
in polynomial space within the same time bound.
\end{theorem}

We call the listed subgraphs \emph{hosts}. Many hosts are needed, since
$\MSF(\{u,v\})=\{uv\}$ for every edge $uv$, so together they must contain
all of $G$. The proof is elementary and does not use the new satisfiability
algorithms. Because an
optimal Steiner tree with vertex set $S$ can be replaced by $\MSF(S)$ without
increasing its cost, some host contains an optimal tree, and our solvers,
built on the contraction algorithm of~\cite{Ant26}, run on each host in time
subexponential in $n$. The list does not depend on the terminals, so the
same reduction applies to every problem whose objective is nondecreasing in
the edge cost of the tree and otherwise depends only on its vertex set
(Definition~\ref{def:vd}); Table~\ref{tab:results} lists the resulting
algorithms.

\begin{table}[t]
\centering
\small
\renewcommand{\arraystretch}{1.15}
\begin{tabular}{@{}lll@{}}
\toprule
Problem & This paper & Previous best in $n$\\
\midrule
\multicolumn{3}{@{}l}{\emph{Edge costs, any density}}\\
\prob{Steiner Tree} & $\tau_{\mathrm{ps}}{}^\star$, $\tau_{\mathrm{ct}}$ & $1.42^n$; $1.59^n{}^\star$~\cite{FGKLS13}\\
\prob{Prize-Collecting Steiner Tree}; \prob{Net Worth} & $\tau_{\mathrm{ps}}{}^\star$, $\tau_{\mathrm{ct}}$ & $2^n$\\
\prob{$k$-MST} & $\tau_{\mathrm{ct}}$ & $\min\{\binom nk,2^{O(k)}\}$~\cite{AYZ95}\\
\prob{Quota Tree}; \prob{Budget Prize-Collecting Tree} & $\tau_{\mathrm{ct}}$ & $2^n$\\
\prob{Group Steiner Tree}, $\ell=O(n)$ & $\tau_{\mathrm{ps}}{}^\star$ & $\min\{2^n,3^\ell,2^\ell W\}$\\
\prob{Dominating Tree}, \prob{Tree Cover} & $\tau_{\mathrm{ps}}{}^\star$ & $2^n$\\
\prob{Generalized Minimum Spanning Tree} & $\tau_{\mathrm{ps}}{}^\star$ & $3^{n/3}$\\
\prob{Prize-Collecting Group Steiner Tree}, $\ell=O(n)$ & $\tau_{\mathrm{ps}}{}^\star$ & $2^n$\\
\prob{Steiner Forest}, $k=O(1)$ nets & $\tau_{\mathrm{ps}}{}^\star$ & $\min\{3^t,(k+1)^n\}$~\cite{DreyfusWagner71}\\
\prob{Vertex-Disjoint Steiner Trees}, $k=O(1)$ & $\tau_{\mathrm{ps}}{}^\star$ & $(k+1)^n$\\
\prob{Min-Sum Disjoint Paths}, $k=O(1)$ pairs & $\tau_{\mathrm{ps}}{}^\star$ & $(k+1)^n$\\
\addlinespace
\multicolumn{3}{@{}l}{\emph{Vertex costs, any density}}\\
\prob{Connected Dominating Set}; \prob{Maximum Leaf Spanning Tree} & $\tau_{\mathrm{vw}}{}^\star$ & $1.7361^n$~\cite{Gaspers26}\\
\prob{Connected $r$-Dominating Set}; \prob{Weakly Conn.\ Dom.\ Set} & $\tau_{\mathrm{vw}}{}^\star$ & $1.7361^n$~\cite{Gaspers26}\\
\prob{Connected Vertex Cover} & $\tau_{\mathrm{vw}}{}^\star$ & $1.6444^n$ (rand.)~\cite{Gaspers26}\\
\prob{Tropical Connected Set} & $\tau_{\mathrm{vw}}{}^\star$ & $1.5359^n$~\cite{CCKLL17}\\
\prob{Colorful Graph Motif} & $\tau_{\mathrm{vw}}{}^\star$ & $1.4143^n$ (rand.)~\cite{Gaspers26}\\
\prob{Group Steiner Tree}, $\ell=O(n)$ & $\tau_{\mathrm{vw}}{}^\star$ & $2^n$\\
\prob{Node-Weighted Steiner Tree} & $\tau_{\mathrm{vw}}{}^\star$, $\tau_{\mathrm{ct}}$ & $1.53^n$\\
\prob{Maximum-Weight Connected Subgraph} & $\tau_{\mathrm{vw}}{}^\star$, $\tau_{\mathrm{ct}}$ & $2^n$\\
\addlinespace
\multicolumn{3}{@{}l}{\emph{Induced subgraphs, vertex costs, any density}}\\
\prob{Weighted Feedback Vertex Set} & $\tau_{\mathrm{if}}{}^\star$ & $1.7347^n$~\cite{FTV15}\\
\prob{Connected Feedback Vertex Set} & $\tau_{\mathrm{if}}{}^\star$ & $1.8^n$ (rand.)~\cite{Gaspers26}\\
\prob{Independent Feedback Vertex Set} & $\tau_{\mathrm{if}}{}^\star$ & $1.5981^n$~\cite{AGSS16}\\
\prob{Maximum-Weight Induced Cycle} & $\tau_{\mathrm{ps}}{}^\star$ & $1.7347^n$~\cite{FTV15}\\
\bottomrule
\end{tabular}
\caption{Deterministic algorithms in this paper, on $n$-vertex graphs with any
number of edges. Here
$\tau_{\mathrm{ps}}(n)=2^{O(n(\log\log n)^{3/2}/(\log n)^{1/8})}$,
$\tau_{\mathrm{ct}}(n)=2^{O(n\log\log n/\sqrt{\log n})}$,
$\tau_{\mathrm{vw}}(n)=2^{O(n(\log\log n)^3/\sqrt{\log n})}$ and
$\tau_{\mathrm{if}}(n)=2^{O(n(\log\log n)^{5/3}/(\log n)^{1/6})}$, all for costs of
$n^{1-\delta}$ bits for any constant $\delta>0$ (for $\tau_{\mathrm{vw}}$, costs of up to
$n/\poly\log n$ bits are allowed at a slower rate); polynomial factors in the input length are omitted, and ${}^\star$ marks polynomial space. The last column gives
the best bound we know (deterministic unless marked) without the new satisfiability
algorithms; $2^n$ is the enumeration of vertex sets of
Section~\ref{sec:prelim}, and $W$ bounds integer costs. Proofs are in
Section~\ref{sec:applications}. Randomized subexponential algorithms for some vertex-weighted problems with unit or
polynomial costs are discussed in Section~\ref{sec:vertex-weighted}.}
\label{tab:results}
\end{table}

The first part of the table contains \prob{$k$-MST}~\cite{Garg05},
prize-collecting problems~\cite{GoemansWilliamson95}, \prob{Group Steiner
Tree}~\cite{ReichWidmayer89,GKR00}, and \prob{Dominating
Tree}~\cite{ShinShenThai10} and \prob{Tree Cover}~\cite{AHH93}, the
edge-weighted analogues of connected domination and connected vertex
cover, as well as the \prob{Generalized Minimum Spanning
Tree}~\cite{MyungLeeTcha95}. Two general
theorems contain all of these cases. Theorem~\ref{thm:ctp} allows a CNF
constraint on the vertex set of the tree, with any number of clauses of
width two and polynomially many wider clauses, and
Theorem~\ref{thm:spt} an arbitrary objective in the number of vertices and a
vertex profit. Running Theorem~\ref{thm:ctp} on $k$ copies of the graph
handles forests with $k$ trees (Theorem~\ref{thm:forests}). This gives
subexponential algorithms for \prob{Steiner Forest} with a bounded number of
nets of any size, for vertex-disjoint Steiner trees, and for
\prob{Min-Sum Vertex-Disjoint Paths} with a fixed number $k$ of pairs. For
the last problem, no polynomial-time algorithm is known for any fixed
$k\ge3$, even on planar graphs~\cite{BjorklundHusfeldt19,PSW25}.

For problems with vertex costs only, our polynomial-space solver applies to
the input graph directly. It gives the first deterministic
polynomial-space algorithms subexponential in $n$ for the problems in the
second part of the table, for costs of up to $n^{1-\delta}$ bits and, more
generally, $n/2^{\omega((\log\log n)^6)}$ bits.
The enumeration behind the cover theorem also applies to induced subgraphs
that are sparse. Combined with the same solver, it gives the third part of
the table: \prob{Feedback Vertex Set} with large weights, its connected and
independent versions, and maximum-weight induced cycles
(Section~\ref{sec:app-induced}).

The cover theorem extends from graphic matroids to every matroid on the
edges of a graph whose rank on the edges induced by any vertex set $S$ is
$O(|S|)$, such as bicircular and rigidity matroids
(Theorem~\ref{thm:matroid-cover}).

\paragraph{Faster clique algorithms.} Our algorithms use the new satisfiability algorithms only
through the evaluation of one kind of sum, the value of a clique-shaped network
(Section~\ref{sec:ant}). The algorithm of~\cite{Ant26} evaluates a clique of $K$ nodes with
$\lambda$ bits on each pair in time about $2^{e_K K^2\lambda}$, compared with $2^{K^2\lambda/2}$
for term-by-term summation, where the \emph{savings factor} is $e_K=O(1/\sqrt{\log K})$;
\cite[Theorem~D(a)]{Ant26} derives its algorithm for counting satisfying assignments from such
a bound alone. Every result of this paper holds for an arbitrary clique algorithm.

\begin{theorem}[Informal version of Theorem~\ref{thm:general-apps}]\label{thm:general-intro}
Suppose that cliques can be evaluated with savings factor $e$ on cliques of size polynomial in
$n$, and let $0<\delta<1$. Then, for costs of $n^{1-\delta}$ bits, \prob{Steiner Tree} and the
other problems solved by counting (prize-collecting problems, \prob{$k$-MST},
\prob{Quota Tree}, and others) can be solved in time $2^{O(e\,n\log(2/e))+O(n^{1-\gamma})}$,
the problems with clause constraints and edge costs, among them \prob{Group Steiner Tree},
in time $2^{\tilde O(e^{1/4}n)+O(n^{1-\gamma})}$, the vertex-weighted problems in time
$2^{\tilde O(e\,n)+O(n^{1-\gamma})}$, and the induced-subgraph problems in time
$2^{\tilde O(e^{1/3}n)+O(n^{1-\gamma})}$, for a constant $\gamma>0$ that depends only on $\delta$
and on how the clique sizes of the algorithm grow. If the evaluation also runs in space about
$e K^2\lambda$, the last three hold in polynomial space.
\end{theorem}

Here $\tilde O$ hides factors of $\log(2/e)+\log\log n$. With the algorithm of~\cite{Ant26},
$e=O(1/\sqrt{\log n})$, and Theorem~\ref{thm:general-intro} gives Table~\ref{tab:results} up
to $(\log\log n)^{O(1)}$ factors in the exponents. From the same hypothesis,
\cite[Theorem~D(a)]{Ant26} counts the satisfying assignments of a $3$-CNF formula on $n$
variables in time $2^{O(e\,n\log(1/e))}$, the same form as our bound for \prob{Steiner Tree}.
The term $n^{1-\gamma}$ is the cost of our reductions themselves: whatever the savings factor,
our analysis gives nothing better than $2^{O(n^{1-\gamma})}$.

\subsection{Overview of the approach}\label{sec:overview}

\paragraph{Sampling inside the solution.} Let $S$ be the vertex set of an
optimal Steiner tree, so that $\MSF(S)$ is optimal as well. The algorithm
does not know $S$, so it needs a list of sparse subgraphs that contains
$\MSF(S)$ for every $S$ simultaneously. Suppose for a moment that we knew a
small set $R\subseteq S$. Keep an edge $uv$ of $G$ if
$uv\in\MSF(R\cup\{u,v\})$, that is, if $G[R\cup\{u,v\}]$ has no $u$--$v$
path of cheaper edges, and call the resulting graph $J_R$. No edge of
$\MSF(S)$ is lost, because removing vertices other than $u$ and $v$ cannot
create such a path (Lemma~\ref{lem:mono}). Moreover, if $R$ is a random subset of $S$
with density $p$, then few edges inside $S$ survive. The test for $uv$ adds $u$
and $v$ to the sample, so it is independent of whether $u$ and $v$ were
sampled. Conditioned on both being sampled, survival means $uv\in\MSF(R)$.
Thus
\[
p^2\cdot\E\,|E(J_R[S])|=\E\,|\MSF(R)|\le\E\,|R|=p|S|,
\]
and $J_R[S]$ has $O(|S|/p)$ edges in expectation. This is a vertex-sampling
analogue of the sampling lemma of Karger, Klein and Tarjan~\cite{KKT95}. The
algorithm cannot sample from the unknown $S$, so it enumerates all sets $R$
of size at most $3pn$, of which there are $2^{O(pn\log(1/p))}$.

\paragraph{Sparsifying around the solution.} After sampling, $J_R$ is sparse
inside $S$ but may be dense around it. The second step enumerates supersets
$U\supseteq S$ on which $J_R[U]$ is sparse. This needs only that $J_R[S]$ is
sparse, so that $S$ contains few vertices of high degree in $J_R[S]$. We branch
on the high-degree vertices of the current candidate set, refining a
branching of Novotn\'a et al.~\cite{NOPRLW21}, and, with a
potential-function analysis, find $U$ among $2^{O(n\log L/L)}$ candidates, each with $J_R[U]$ of average degree
$\poly(L)$ (Theorem~\ref{thm:tame}). With $p=1/L$ and
$L=\Theta(\sqrt{\log n})$, this gives Theorem~\ref{thm:cover-intro}.

\paragraph{Why sparsity alone is not enough.} Each host has $n$ vertices
and $n\,\poly\log n$ edges, but weighted \prob{Steiner Tree} is not easy on
such graphs either. Encodings that spend a variable on every edge, or
subdivide every edge, have $\Theta(n(\log n)^{3/2})$ variables on a host of
Theorem~\ref{thm:cover-intro}, and the bound $2^{O(s/\sqrt{\log s})}$ is then
$2^{O(n\log n)}$. The encodings used for unweighted \prob{Steiner Tree}
describe a solution by its vertex set, but with edge costs the cost of the
best tree on a vertex set depends on every edge inside it. We give two
solvers for sparse graphs, both built on the clique contraction algorithm
of~\cite{Ant26}. Neither uses randomness.

\paragraph{Counting trees by parent pointers.} The first solver
(Theorem~\ref{thm:ct-restated}) counts, for all $s$, $c$ and $q$, the trees
that contain the terminals and have $s$ vertices, edge cost $c$ and vertex
profit $q$, in time $2^{O(n\log(2+m/n)/\sqrt{\log n})}$ on graphs with $m$
edges. It describes a tree, rooted at a terminal, by the parent of each
other vertex. This takes about $\log$ of the degree bits per vertex instead
of one bit per edge, which is why the edges are charged only through the
logarithm of the average degree. A choice of parents is a functional digraph
and may contain cycles. Each cycle $C$ gets the factor $1-\alpha(C)$, which
vanishes for $\alpha\equiv1$, so only trees contribute. Expanding these
factors gives a signed sum over permutations, and we show that its sign can
be computed block by block (Lemma~\ref{ct:sign}), so that it splits across
the nodes of the clique of~\cite{Ant26}. The costs enter exactly: a Kronecker
substitution packs the size, the edge cost and the profit into the exponent
of a single integer weight, so that one weighted sum yields all the counts.
Finally, the clique algorithm of~\cite{Ant26} sends the same number of bits
along every pair of nodes, and vertices of large in-degree break this
balance. We guess these vertices, balance the others, and prove a version
of the clique algorithm with a separate budget at each node
(Theorem~\ref{ct:spread}).

\paragraph{Polynomial space and longer costs.} The second solver
(Theorem~\ref{thm:ps-restated}) finds a cheapest connected vertex set that
contains the terminals and satisfies a CNF formula, with vertex costs of
either sign. We apply it to a host with every edge subdivided, the cost of
the edge being put on the new vertex (Lemma~\ref{lem:subdivide}). On the
input graph this would create $n+m$ vertices. On a host of the cover with
$L\approx(\log n)^{1/8}$ it creates $O(n(\log n)^{3/8})$, which the solver can
afford, so the density of the cover is chosen to match the solver.
Connectivity is written as a nonnegative signed sum over arborescences, after
a branching that bounds the degrees and replaces vertices of high degree by
virtual stars (Section~\ref{ps:sec-conn}). The solver decides whether some
feasible set has cost at most a threshold, carrying the running cost in a
counter through the nodes of the network; binary search and self-reduction
then give the optimum. Deterministic parity-check certification takes the
place of random isolation (Section~\ref{ps:sec-check}). Finally, clauses
are shortened by branching, and the clique recursion of~\cite{Ant26} is
carried out in polynomial space.

\subsection{Related work}\label{sec:related}

\paragraph{Exact algorithms for Steiner Tree.} Fuchs et al.~\cite{Fuchs07}
solve \prob{Steiner Tree} with arbitrary costs in time
$(2+\varepsilon)^k n^{f(1/\varepsilon)}$, and the $2^k\poly(n,W)$ bound for
integer costs also holds in polynomial
space~\cite{LokshtanovNederlof10,Nederlof13}. On planar graphs,
subexponential algorithms are known in terms of
$k$~\cite{PilipczukPilipczukSankowskiVanLeeuwen13,MarxPilipczukPilipczuk18}.
The ETH lower bounds that ruled out $2^{o(n)}$ algorithms in general are
surveyed in~\cite{LokshtanovMarxSaurabh11,CFKLMPPS15}.

\paragraph{After the refutation of ETH.} Kundu, Panolan, Saurabh, Xue and
Zehavi~\cite{KPSXZ27} derive subexponential parameterized and exact
algorithms from explicit satisfiability and counting assumptions. Among
other results, they obtain randomized algorithms for unweighted
\prob{Steiner Tree}, \prob{Connected Dominating Set} and
\prob{Connected Vertex Cover} on graphs of any density, using random
isolation weights. Senge~\cite{Senge26} gives machine-checked randomized
algorithms for unweighted \prob{Steiner Tree} in time
$C_\varepsilon2^{\varepsilon n}$ for every $\varepsilon>0$, and lists
deterministic \prob{Steiner Tree} on dense graphs as an open problem.
Gajulapalli~\cite{Gaj27} isolates the tensor contraction lemma behind both
refutations and derives many consequences, including weighted Hamiltonian
cycles, through networks with a linear number of edges. Wu and
Wang~\cite{WuWang26} count feedback vertex sets of every size and
Hamiltonian cycles, Tulsyan~\cite{Tulsyan26} solves the traveling salesman
problem with small weights, and Bhattacharjee~\cite{Bha26} gives weighted
counting and exact optimization for sparse instances.

\paragraph{Sampling and minimum spanning forests.} Karger, Klein and
Tarjan~\cite{KKT95} showed that, for a random edge sample of density $p$, the
expected number of edges that are not heavy for the sample's minimum
spanning forest is at most $n/p$; this is the core of their randomized
linear-time algorithm. Goemans and Vondr\'ak~\cite{GoemansVondrak06}
construct small edge sets that contain the minimum spanning tree of a random
subgraph with high probability, and for the subgraph induced by a random
vertex set of density $p$, $O(n\log n/p)$ edges suffice. Our sampling lemma
holds for every vertex set, because it samples inside the unknown set and
replaces the probability bound by an enumeration over samples.

\subsection{Organization}

Section~\ref{sec:prelim} sets up notation and the replacement lemma.
Section~\ref{sec:cover} proves the cover theorem and its matroid version,
using the enumeration of tame sets proved in Section~\ref{sec:enum}.
Section~\ref{sec:framework} combines the cover with the two sparse solvers
into two general theorems, and Section~\ref{sec:applications} derives the
results of Table~\ref{tab:results}. Section~\ref{sec:counting} proves the
counting solver. Together, Sections~\ref{sec:prelim}--\ref{sec:counting}
give a complete proof of part~1 of Theorem~\ref{thm:main} and of all results
that rest on counting. Appendix~\ref{app:polyspace} proves the
polynomial-space solver, on which part~2 of Theorem~\ref{thm:main} and the
results marked $\star$ in Table~\ref{tab:results} rely. The only external
input is the list of statements from~\cite{Ant26} given in
Section~\ref{sec:ant}.

%% file: sections/prelim.tex
\section{Preliminaries}\label{sec:prelim}

\paragraph{Graphs and costs.}
Graphs are finite, simple and undirected. For a graph $G=(V,E)$, we write
$n=|V|$ and $m=|E|$. For $S\subseteq V$, $G[S]$ is the induced subgraph and
$E(S)$ its edge set. A \emph{tree in $G$} is a connected acyclic subgraph $Y$
of $G$; a single vertex is a tree. We write $V(Y)$ and $E(Y)$ for its vertex
and edge sets, and say that $Y$ \emph{spans} $V(Y)$. Edge costs are
nonnegative integers $w:E\to\N$, and vertex costs are integers
$c:V\to\Z$ of either sign. For $F\subseteq E$ and $S\subseteq V$, we write
$w(F)=\sum_{e\in F}w(e)$ and $c(S)=\sum_{v\in S}c(v)$. The cost of a tree $Y$
is $w(E(Y))+c(V(Y))$. Logarithms are binary. Running times count bit
operations, and the bit length of the input is at least $n+m$.

\paragraph{Induced minimum spanning forests.}
Fix once and for all a strict total order $\prec$ on $E$ that refines the
costs: $w(e)<w(f)$ implies $e\prec f$, and ties are broken by position in the
input. For $S\subseteq V$, let $\MSF(S)$ be the set of edges that Kruskal's
algorithm selects when it scans $E(S)$ in the order $\prec$; it is the unique
minimum spanning forest of $G[S]$ with respect to $\prec$, and $\MSF(S)=\emptyset$
when $|S|\le1$. We use three elementary properties.

\begin{lemma}[Cycle criterion]\label{lem:cycle}
Let $S\subseteq V$ and $uv\in E(S)$. Then $uv\notin\MSF(S)$ if and only if
$G[S]$ contains a $u$--$v$ path all of whose edges precede $uv$.
\end{lemma}

\begin{proof}
Kruskal's algorithm rejects $uv$ exactly when $u$ and $v$ are connected by
the edges it has selected before reaching $uv$. These edges have the same
connected components as the set of all edges of $E(S)$ preceding $uv$.
\end{proof}

\begin{lemma}[Monotonicity]\label{lem:mono}
If $u,v\in S'\subseteq S$ and $uv\in\MSF(S)$, then $uv\in\MSF(S')$.
\end{lemma}

\begin{proof}
A $u$--$v$ path of earlier edges in $G[S']$ is also such a path in $G[S]$.
Apply Lemma~\ref{lem:cycle} to both sets.
\end{proof}

\begin{lemma}[Replacement]\label{lem:replace}
Let $Y$ be a tree in $G$ with $V(Y)=S$. Then $\MSF(S)$ is a spanning tree
of $G[S]$, and $w(\MSF(S))\le w(E(Y))$.
\end{lemma}

\begin{proof}
The graph $G[S]$ is connected because it contains $Y$, so $\MSF(S)$ is a
minimum spanning tree of $G[S]$ for an order that refines $w$. The tree $Y$
is another spanning tree of $G[S]$.
\end{proof}

Lemma~\ref{lem:replace} says that, for edge costs, a tree is never worse than
the minimum spanning tree of the subgraph induced by its own vertices. The
rest of the paper exploits this in one direction only: once the vertex set
of a solution is fixed, its edges carry no further information.

\begin{definition}[Vertex-determined tree problems]\label{def:vd}
A \emph{tree problem} on $G$ asks for a tree $Y$ in $G$ minimizing an
objective $f(Y)\in\Z\cup\{+\infty\}$, where $f(Y)=+\infty$ marks infeasible
trees. It is \emph{vertex-determined} if
$f(Y)=F\bigl(w(E(Y)),\,V(Y)\bigr)$ for a function
$F:\N\times2^V\to\Z\cup\{+\infty\}$ that is nondecreasing in its first
argument.
\end{definition}

Every problem studied in this paper is of this form. For example, Steiner
Tree with terminal set $T$ takes $F(x,S)=x+c(S)$ if $T\subseteq S$ and
$+\infty$ otherwise; $k$-MST takes $F(x,S)=x$ if $|S|=k$ and $+\infty$
otherwise.

\begin{lemma}\label{lem:vd}
For every vertex-determined tree problem with a feasible solution, there
is an optimal solution whose edge set is $\MSF(S)$, where $S$ is its vertex
set.
\end{lemma}

\begin{proof}
Let $Y$ be optimal with $V(Y)=S$. By Lemma~\ref{lem:replace}, $\MSF(S)$ is a
tree spanning $S$ with $w(\MSF(S))\le w(E(Y))$, so
$F(w(\MSF(S)),S)\le F(w(E(Y)),S)$.
\end{proof}

Lemma~\ref{lem:vd} also gives the baseline against which our algorithms
should be measured. Enumerating all $S\subseteq V$, computing $\MSF(S)$, and
keeping the best value of $F$ solves every vertex-determined tree problem in
time $2^n\cdot\poly(n)$ and polynomial space, for arbitrary costs, provided $F$
can be evaluated in polynomial time. For most problems in this paper, we know
of no algorithm that is faster by more than a polynomial factor in the worst
case; Section~\ref{sec:applications} lists the exceptions.

%% file: sections/cover.tex
\section{Covering all induced minimum spanning forests}\label{sec:cover}

This section proves the structural theorem behind all our algorithms.

\begin{theorem}[Cover theorem]\label{thm:cover}
Let $G$ be a graph on $n$ vertices with a total order $\prec$ on its edges,
and let $2\le L\le n$ be an integer. One can enumerate spanning subgraphs
$H_1,\dots,H_q$ of $G$, each with at most $nL^3+3nL$ edges, such that for
every $S\subseteq V$ some $H_i$ contains $\MSF(S)$. The enumeration is
deterministic, uses polynomial space, and runs in total time
$2^{O(n\log L/L)}\cdot\poly(n)$; in particular $q=2^{O(n\log L/L)}$.
\end{theorem}

We call such a list a \emph{cover} and its members \emph{hosts}. The hosts
depend only on $G$ and the order $\prec$, not on terminals or other
constraints, and one list serves every vertex set at once. An algorithm can
therefore use the list without knowing the vertex set of an optimal
solution.

Several hosts are necessary. A single sparse subgraph cannot contain
$\MSF(S)$ for every $S$: in a complete graph with distinct costs, $\MSF(\{u,v\})=\{uv\}$
for every pair, so the union of all induced forests is the whole graph. The
theorem replaces one subgraph by subexponentially many, each with
$n\cdot\poly(L)$ edges. With $L=(\log n)^{\Theta(1)}$, the number of hosts is
$2^{O(n\log\log n/\poly\log n)}$ while each host has $n\,\poly\log n$ edges.
The proof has two steps. A sampling argument removes all but $O(nL)$ edges
inside the unknown set $S$ (Section~\ref{sec:sample}); an enumeration of
\emph{tame} vertex sets then removes the edges leaving $S$
(Section~\ref{sec:tame}).

\subsection{Sampling inside the unknown set}\label{sec:sample}

For $R\subseteq V$, let $J_R$ be the spanning subgraph of $G$ that keeps an
edge $uv$ exactly when
\[
uv\in\MSF\bigl(R\cup\{u,v\}\bigr).
\]
In words, $uv$ survives unless the sample $R$ supplies a $u$--$v$ path of
earlier edges. One run of Kruskal's algorithm per edge computes $J_R$ in
polynomial time and space.

\begin{lemma}[Sampling lemma]\label{lem:sample}
Let $S\subseteq V$.
\begin{enumerate}[label=(\alph*)]
\item\label{it:sample-keep} For every $R\subseteq S$, the graph $J_R[S]$
 contains $\MSF(S)$.
\item\label{it:sample-sparse} For every $0<p\le1$, there is $R\subseteq S$
 with $|R|\le3p|S|$ and $|E(J_R[S])|\le3|S|/p$.
\end{enumerate}
\end{lemma}

\begin{proof}
\ref{it:sample-keep}: Let $uv\in\MSF(S)$. Since $R\cup\{u,v\}\subseteq S$,
Lemma~\ref{lem:mono} gives $uv\in\MSF(R\cup\{u,v\})$, so $uv\in J_R$.

\ref{it:sample-sparse}: Put every vertex of $S$ into $R$ independently with
probability $p$. Fix an edge $uv\in E(S)$, and consider the events
$A_{uv}=\{uv\in J_R\}$ and $B_{uv}=\{u,v\in R\}$. The event $A_{uv}$ depends
only on $R\setminus\{u,v\}$, since $u$ and $v$ are added to $R$ in the test.
Hence $A_{uv}$ and $B_{uv}$ are independent, and $\Pr[B_{uv}]=p^2$. On
$B_{uv}$ we have $R\cup\{u,v\}=R$, so $A_{uv}\cap B_{uv}$ is the event
$uv\in\MSF(R)$. Summing over $uv\in E(S)$,
\[
p^2\,\E\bigl|E(J_R[S])\bigr|
=\sum_{uv\in E(S)}\Pr[uv\in\MSF(R)]
=\E\,|\MSF(R)|\le\E\,|R|=p|S|.
\]
So $\E|E(J_R[S])|\le|S|/p$ and $\E|R|=p|S|$. By Markov's inequality, each of
the events $|R|>3p|S|$ and $|E(J_R[S])|>3|S|/p$ has probability less than
$1/3$, so with positive probability neither occurs.
\end{proof}

The lemma is the vertex-sampling counterpart of the sampling lemma of
Karger, Klein and Tarjan~\cite{KKT95}, which bounds the expected number of
edges that are not heavy for the minimum spanning forest of a random
\emph{edge} sample. Two features matter here. First, the sample consists of
vertices of $S$, and an edge is tested against the forest induced by the
sample together with its own endpoints; this keeps the test independent of
whether the endpoints were sampled, which is what turns a sum over edges into
the size of one forest. Second, we never sample: $S$ is the vertex set of an
unknown optimal solution, so the algorithm enumerates all sets $R$ of size at
most $3pn$ and relies only on the existence of a good one. Goemans and
Vondr\'ak~\cite{GoemansVondrak06} show that for a random vertex set (or
edge set) of density $p$, a fixed set of $O(n\log n/p)$ edges contains the
minimum spanning tree of the random subgraph with high probability. Our
guarantee is worst case over all $S$, which is the form an exact algorithm
needs, since the optimal vertex set is not random.

\subsection{Removing the edges that leave the set}\label{sec:tame}

After sampling, $J_R[S]$ is sparse, but $J_R$ itself can still be dense
outside $S$, and $S$ is unknown. The second step enumerates supersets $U$ of
$S$ on which $J_R[U]$ is sparse. It applies to every vertex set that induces a
sparse subgraph, through the following notion.

\begin{definition}[Hubs and tameness]\label{def:tame}
Let $H_0$ be a graph on $V$ and let $t\ge1$, $h,g\ge0$ be integers. For
$S\subseteq V$, the \emph{hubs} of $S$ are the vertices of degree greater
than $t$ in $H_0[S]$. The set $S$ is \emph{$(h,g)$-tame} in $H_0$ if it has
at most $h$ hubs and the hubs span at most $g$ edges of $H_0$.
\end{definition}

\begin{theorem}[Enumerating supersets of tame sets]\label{thm:tame}
Let $t\ge1$, $d\ge2t$, $h\ge0$ and $g\ge0$ be integers with
$\eta:=4t\log(ed/t)/d\le1$. Given a graph $H_0$ on $n$ vertices, one can
enumerate pairs $(U_1,X_1),\dots,(U_q,X_q)$ with $X_j\subseteq U_j\subseteq V$
such that:
\begin{enumerate}[label=(\roman*)]
\item every $(h,g)$-tame set $S$ satisfies $S\subseteq U_j$ for some $j$;
\item every vertex of $U_j\setminus X_j$ has degree at most $d$ in
 $H_0[U_j]$, and $X_j$ spans at most $g$ edges of $H_0$; hence $H_0[U_j]$ has
 at most $dn+g$ edges;
\item $q\le(1+\eta)^n(4/\eta)^h$, and the enumeration is deterministic and
 runs in polynomial space and time $(1+\eta)^n(4/\eta)^h\cdot\poly(n)$.
\end{enumerate}
\end{theorem}

The proof, given in Section~\ref{sec:enum}, is a branching procedure.
Whenever some non-hub vertex $v$ of the current set $U$ has more than $d$
neighbours in $U$, it branches on whether $v$ lies outside $S$, lies in $S$
with at most $t$ neighbours in $S$ (which are then guessed, and the other
neighbours deleted), or is a hub of $S$. The middle branch deletes at least
$d+1-t$ vertices at the price of $\binom{\deg}{\le t}$ children, and the third
branch is charged to the budget $h$ on hubs. A potential argument bounds the
number of leaves.

Branching of this kind goes back to Novotn\'a, Okrasa, Pilipczuk,
Rz\k{a}\.zewski, van Leeuwen and Walczak~\cite{NOPRLW21}. To find large
induced sparse subgraphs, they first guess the high-degree vertices of the
solution and then, at a vertex $v$ of high degree, either discard $v$ or keep
it and discard all but a few of its neighbours. Wu and
Wang~\cite[Section~6.2]{WuWang26} use a pinned form of this branching, in
which the retaining branch fixes the exact set of kept neighbours, to count
induced forests on graphs of any density; they too guess in advance a set
containing the high-degree vertices. Like Novotn\'a et al., and unlike Wu
and Wang, we output supersets of the solutions rather than restrictions that
partition them. Theorem~\ref{thm:tame} differs from both in two ways: the
hubs are found by the branching itself (the third branch) rather than
guessed in advance, and the edges among the hubs are bounded by a separate
budget~$g$ rather than by the structure of the solutions (acyclicity
in~\cite{WuWang26}). These two changes give the bound
$(1+\eta)^n(4/\eta)^h$, whose dependence on $d$ and $t$ is what the cover
theorem needs.

\subsection{Proof of the cover theorem}\label{sec:cover-proof}

\begin{proof}[Proof of Theorem~\ref{thm:cover}]
If $L<25$, enumerate all $S\subseteq V$ and output the spanning subgraph with
edge set $\MSF(S)$; this takes $2^n\poly(n)=2^{O(n\log L/L)}\poly(n)$ time.
Assume $L\ge25$ and put
\[
t=L^2,\qquad d=L^3,\qquad g=3nL,\qquad h=\Bigl\lfloor\frac{6nL}{t+1}\Bigr\rfloor\le\frac{6n}{L}.
\]
Then $d\ge2t$ and $\eta=4\log(eL)/L\le1$, since $x\mapsto\log(ex)/x$ is
decreasing for $x\ge1$ and $4\log(25e)<25$.

The algorithm enumerates every $R\subseteq V$ with $|R|\le3n/L$, computes
$J_R$, and runs the enumeration of Theorem~\ref{thm:tame} on $H_0=J_R$. For
every pair $(U,X)$, it outputs the spanning subgraph of $G$ with edge set
$E(J_R[U])$. Every output has at most $dn+g=nL^3+3nL$ edges by
Theorem~\ref{thm:tame}(ii).

\emph{Coverage.} Fix $S\subseteq V$. Lemma~\ref{lem:sample} with $p=1/L$
gives $R\subseteq S$ with $|R|\le3n/L$ and $|E(J_R[S])|\le3nL$. The degrees of
$J_R[S]$ sum to at most $6nL$, and every hub has degree at least $t+1$, so
there are at most $h$ hubs; they span at most $|E(J_R[S])|\le g$ edges. Thus
$S$ is $(h,g)$-tame in $J_R$, and some enumerated $U$ contains $S$. The
corresponding output contains $J_R[S]$, which contains $\MSF(S)$ by
Lemma~\ref{lem:sample}\ref{it:sample-keep}.

\emph{Resources.} There are at most $\sum_{i\le3n/L}\binom ni\le(eL/3)^{3n/L}=2^{O(n\log L/L)}$
sets $R$, enumerated in polynomial space. For each,
Theorem~\ref{thm:tame} runs in time $(1+\eta)^n(4/\eta)^h\poly(n)$. Here
$(1+\eta)^n\le2^{2\eta n}=2^{O(n\log L/L)}$ and
$(4/\eta)^h\le L^{6n/L}=2^{O(n\log L/L)}$, because $4/\eta=L/\log(eL)\le L$.
Hosts are written one at a time, so the space stays polynomial.
\end{proof}

\begin{remark}\label{rem:cover-choices}
Two choices of $L$ recur. With $L=\Theta((\log n)^{1/2})$, there are
$2^{O(n\log\log n/\sqrt{\log n})}$ hosts with $O(n(\log n)^{3/2})$ edges each;
this matches the rate of the counting algorithm of
Theorem~\ref{thm:ct-restated}, whose running time depends on the average degree only
logarithmically. With $L=\Theta((\log n)^{1/8}(\log\log n)^{-1/2})$ the hosts
have $O(n(\log n)^{3/8})$ edges; this suits the polynomial-space solver of
Theorem~\ref{thm:ps-restated}, whose running time is linear, in the exponent, in the
number of vertices after subdivision.
\end{remark}

Applied with all costs equal, the theorem gives a statement about
connectivity alone.

\begin{corollary}[Connectivity cover]\label{cor:conn-cover}
For every $n$-vertex graph $G$ there are $2^{O(n\log\log n/\sqrt{\log n})}$
spanning subgraphs, each with $O(n(\log n)^{3/2})$ edges and listable in
polynomial space, such that for every $S\subseteq V$ with $G[S]$ connected,
$H[S]$ is connected for some listed $H$.
\end{corollary}

\begin{proof}
Take $L=\lceil\sqrt{\log n}\rceil$ in Theorem~\ref{thm:cover}. If $G[S]$ is
connected, $\MSF(S)$ is a spanning tree of $G[S]$, and the host containing it
induces a connected subgraph on $S$.
\end{proof}

Thus, any question about connected vertex sets of a dense graph reduces to
subexponentially many sparse graphs on the same vertices, provided the rest
of the question can be evaluated on the original graph. Our vertex-weighted
results do not need this, since the polynomial-space solver handles dense
graphs directly, but the counting solver does
(Corollary~\ref{cor:kmst}).

\subsection{Beyond graphic matroids}\label{sec:matroid}

Only two facts about forests entered the proof: induced greedy forests are
monotone under shrinking the vertex set (Lemma~\ref{lem:mono}), and a
forest on $s$ vertices has fewer than $s$ edges. Both hold for any matroid
whose elements are edges of a graph and whose rank grows linearly with the
number of vertices.

Let $\mathcal M$ be a matroid on the ground set $E$ of a graph $G=(V,E)$, with
a total order $\prec$ on $E$. For $S\subseteq V$, let $B(S)$ be the greedy
basis of the restriction $\mathcal M|E(S)$ with respect to $\prec$: scan $E(S)$
in order and keep an element if it is independent of the elements kept so
far. Call $\mathcal M$ \emph{$C$-sparse on $G$} if $\operatorname{rank}(E(S))\le C|S|$
for every $S\subseteq V$. The graphic matroid of $G$ is $1$-sparse and
$B(S)=\MSF(S)$. The bicircular matroid is $1$-sparse, and the generic
two-dimensional rigidity matroid is $2$-sparse by Laman's
count~\cite{Laman70}; more generally the $(k,\ell)$-count matroids are
$k$-sparse.

\begin{theorem}[Matroid cover]\label{thm:matroid-cover}
Let $\mathcal M$ be a $C$-sparse matroid on the edge set of a graph $G$ with
$n$ vertices, given by an independence oracle, and let $2\le L\le n$. One can
enumerate spanning subgraphs of $G$, each with at most $nL^3+3CnL$ edges,
such that for every $S\subseteq V$ some subgraph contains $B(S)$. The
enumeration is deterministic, uses polynomial space and polynomially many
oracle calls per subgraph, and runs in time $2^{O(Cn\log L/L)}\cdot\poly(n)$.
\end{theorem}

\begin{proof}
An element $e$ of $E(S)$ belongs to $B(S)$ if and only if it is not spanned
by the elements of $E(S)$ preceding it. If $e=uv\in B(S)$ and
$u,v\in S'\subseteq S$, then the elements of $E(S')$ preceding $e$ form a
subset of those of $E(S)$, so they do not span $e$ either, and $e\in B(S')$.
This replaces Lemma~\ref{lem:mono}. Define $J_R$ by keeping $uv$ when
$uv\in B(R\cup\{u,v\})$. The proof of Lemma~\ref{lem:sample} goes through
verbatim, except that $\E|B(R)|\le C\,\E|R|$, which gives a sample with
$|R|\le3p|S|$ and $|E(J_R[S])|\le3C|S|/p$. In the proof of
Theorem~\ref{thm:cover}, take $g=3CnL$ and $h=\lfloor6CnL/(t+1)\rfloor\le6Cn/L$,
keeping $t=L^2$ and $d=L^3$; the bound $(4/\eta)^h\le2^{6Cn\log L/L}$ gives
the running time.
\end{proof}

The cover alone does not solve an optimization problem; it reduces any
problem whose optimal solutions may be taken to be greedy bases $B(S)$ of
their own vertex sets to sparse instances. We record the theorem because the
argument is not specific to spanning trees, and because sparse-instance
solvers for other matroids would combine with it in the same way as in
Section~\ref{sec:framework}.

%% file: sections/enum.tex
\section{Enumerating supersets of tame sets}\label{sec:enum}

\providecommand{\spSol}{\mathrm{Sol}}
\providecommand{\spdeg}{\mathrm{deg}}

This section proves Theorem~\ref{thm:tame}, in the slightly stronger form of Theorem~\ref{sp:main} below. The argument is elementary. Its first two branches are those of Wu and Wang~\cite[Section~6.2]{WuWang26}, a pinned form of the branching of Novotn\'a et al.~\cite{NOPRLW21}; the third branch and the potential analysis are what give the bound in~\ref{sp:main-count}. We write $G=(V,E)$ for the graph called $H_0$ in Section~\ref{sec:tame}.

\paragraph{Notation.} We write $\ln$ for the natural logarithm and $e$ for Euler's number. Graphs are given by adjacency matrices. For a vertex $v$ and $A\subseteq V$, we write $N(v)$ for the neighbourhood of $v$, $\spdeg_A(v)=|N(v)\cap A|$, and $e(G[A])$ for the number of edges of $G[A]$. For $v\in A$, $\spdeg_A(v)$ is the degree of $v$ in $G[A]$. If $A\subseteq U\subseteq V$, then $(G[U])[A]=G[A]$. We assume $n\ge2$, since the case $n\le1$ is trivial.

\begin{definition}[Hubs, tameness, restrictions]\label{sp:def}
Let $G=(V,E)$ be a graph and $t\ge1$ an integer.
\begin{enumerate}[label=(\alph*)]
\item For $S\subseteq V$, the \emph{hub set} of $S$ is $X_S=\{v\in S:\ \spdeg_S(v)>t\}$, the vertices of degree greater than $t$ in $G[S]$.
\item For integers $h,g\ge0$, the set $S$ is \emph{$(h,g)$-tame} if $|X_S|\le h$ and $e(G[X_S])\le g$.
\item A \emph{restriction} is a triple $Q=(U,P,X)$ with $X\subseteq P\subseteq U\subseteq V$. Its \emph{solution set} is
\[
\spSol(Q)=\bigl\{A\subseteq V:\ P\subseteq A\subseteq U\ \text{and}\ \spdeg_A(x)>t\ \text{for all}\ x\in X\bigr\}.
\]
\end{enumerate}
\end{definition}

Note that $A\in\spSol(U,P,X)$ implies $X\subseteq X_A$, because $X\subseteq P\subseteq A$.

\begin{theorem}\label{sp:main}
Let $t\ge1$, $d\ge2t$, $h\ge0$ and $g\ge0$ be integers such that
\[
\eta:=\frac{4t\log(ed/t)}{d}\le1 .
\]
There is a deterministic algorithm that, given a graph $G=(V,E)$ on $n$ vertices, outputs pairs $(U_1,X_1),\dots,(U_q,X_q)$ with $X_j\subseteq U_j\subseteq V$, one at a time, such that:
\begin{enumerate}[label=(\roman*)]
\item\label{sp:main-cover} \textup{(containment)} for every $(h,g)$-tame $S\subseteq V$ there is a $j$ with $S\subseteq U_j$; moreover this $j$ can be chosen with $X_j\subseteq X_S$;
\item\label{sp:main-deg} \textup{(sparse outside the hubs)} for every $j$, every $v\in U_j\setminus X_j$ satisfies $\spdeg_{U_j}(v)\le d$, i.e.\ has degree at most $d$ in $G[U_j]$;
\item\label{sp:main-hub} \textup{(few hub edges)} for every $j$, $|X_j|\le h$ and $e(G[X_j])\le g$; consequently $e(G[U_j])\le d\,|U_j\setminus X_j|+g\le dn+g$;
\item\label{sp:main-count} $q\le(1+\eta)^n(4/\eta)^h\le 2^{2\eta n}(d/t)^h$;
\item\label{sp:main-time} the algorithm runs in time at most $(1+\eta)^n(4/\eta)^h\,n^{O(1)}$ and space $n^{O(1)}$, with absolute implied constants (independent of $t,d,h,g$).
\end{enumerate}
\end{theorem}

\subsection{The branching procedure}\label{sp:sec-alg}

Fix an order of $V$. The algorithm is a depth-first traversal of a rooted tree $\mathcal T$ whose nodes are restrictions; the root is $(V,\emptyset,\emptyset)$. At a node $Q=(U,P,X)$:
\begin{itemize}
\item If no vertex $v\in U\setminus X$ has $\spdeg_U(v)>d$, then $Q$ is a \emph{leaf}; the algorithm outputs the pair $(U,X)$ and has no children.
\item Otherwise, let $v$ be the first vertex (in the fixed order) of $U\setminus X$ with $\spdeg_U(v)>d$; put $N_U=N(v)\cap U$ and $\delta=|N_U|=\spdeg_U(v)\ge d+1$. The children of $Q$ are:
\begin{enumerate}[label=(\alph*)]
\item[\textup{(a)}] if $v\notin P$: the restriction $(U\setminus\{v\},\,P,\,X)$;
\item[\textup{(b$_J$)}] for every $J$ with $N_U\cap P\subseteq J\subseteq N_U$ and $|J|\le t$: the restriction $\bigl(U\setminus(N_U\setminus J),\ P\cup J\cup\{v\},\ X\bigr)$;
\item[\textup{(c)}] if $|X|+1\le h$ and $e(G[X\cup\{v\}])\le g$: the restriction $(U,\ P\cup\{v\},\ X\cup\{v\})$.
\end{enumerate}
\end{itemize}
A non-leaf node may have no children (for example, if $v\in P$, $|N_U\cap P|>t$ and \textup{(c)} is not allowed); we call it a \emph{dead end}. Dead ends are not output. Leaves and dead ends together are the \emph{childless} nodes.

\begin{lemma}\label{sp:wellformed}
Every child of a restriction is a restriction. Along every edge of $\mathcal T$ from a node $(U,P,X)$ to a child $(U',P',X')$, either $|U'|<|U|$ and $X'=X$, or $U'=U$ and $|X'|=|X|+1$. Every node $(U,P,X)$ satisfies $|X|\le h$ and $e(G[X])\le g$.
\end{lemma}

\begin{proof}
Child (a): $v\notin P$, so $X\subseteq P\subseteq U\setminus\{v\}$, and $|U|$ drops by one. Child (b$_J$): the removed set $N_U\setminus J$ is disjoint from $P$ (because $N_U\cap P\subseteq J$), from $J$, and from $\{v\}$ (as $v\notin N(v)$); hence $X\subseteq P\cup J\cup\{v\}\subseteq U\setminus(N_U\setminus J)$, and $|U|$ drops by $\delta-|J|\ge d+1-t\ge1$. Child (c): $v\in U$, so $X\cup\{v\}\subseteq P\cup\{v\}\subseteq U$, and since $v\notin X$ the hub set grows by exactly one. The last claim holds at the root ($X=\emptyset$) and is preserved, because $X$ changes only in (c), whose condition is exactly $|X\cup\{v\}|\le h$ and $e(G[X\cup\{v\}])\le g$.
\end{proof}

\begin{lemma}[Finiteness and depth]\label{sp:depth}
Every root-to-node path of $\mathcal T$ has at most $n+\min(h,n)\le 2n$ edges. In particular, $\mathcal T$ is finite.
\end{lemma}

\begin{proof}
By Lemma~\ref{sp:wellformed}, along a path $|U|$ never increases and strictly decreases on every edge that does not increase $|X|$; $|U|\le n$ throughout. The quantity $|X|$ never decreases and increases by one on the remaining edges, and $|X|\le\min(h,|U|)\le\min(h,n)$ at every node.
\end{proof}

\subsection{Containment and sparsity}\label{sp:sec-correct}

\begin{lemma}[One branching step]\label{sp:step}
Let $Q=(U,P,X)$ be a node that is not a leaf, with chosen vertex $v$. If $A\in\spSol(Q)$ is $(h,g)$-tame, then $Q$ has a child $Q'$ with $A\in\spSol(Q')$.
\end{lemma}

\begin{proof}
Since $A\subseteq U$, we have $N(v)\cap A=N_U\cap A$. We distinguish three cases.

\emph{Case $v\notin A$.} Then $v\notin P$ since $P\subseteq A$, so child (a) exists. Clearly $P\subseteq A\subseteq U\setminus\{v\}$, and the hub conditions for $X$ are unchanged, so $A\in\spSol(U\setminus\{v\},P,X)$.

\emph{Case $v\in A$ and $\spdeg_A(v)\le t$.} Put $J=N_U\cap A$. Then $J\subseteq N_U$, $|J|=\spdeg_A(v)\le t$, and $N_U\cap P\subseteq N_U\cap A=J$; so child (b$_J$) exists. We have $P\cup J\cup\{v\}\subseteq A$, and $A\cap(N_U\setminus J)=\emptyset$ by the choice of $J$, so $A\subseteq U\setminus(N_U\setminus J)$. The hub conditions are those of $Q$. Hence $A\in\spSol\bigl(U\setminus(N_U\setminus J),P\cup J\cup\{v\},X\bigr)$.

\emph{Case $v\in A$ and $\spdeg_A(v)>t$.} Then $v\in X_A$. Since $A\in\spSol(Q)$ we have $X\subseteq X_A$, hence $X\cup\{v\}\subseteq X_A$. As $v\notin X$ (it was chosen in $U\setminus X$) and $A$ is $(h,g)$-tame,
\[
|X|+1=|X\cup\{v\}|\le|X_A|\le h,\qquad e(G[X\cup\{v\}])\le e(G[X_A])\le g ,
\]
where the second inequality uses that $G[X\cup\{v\}]$ is a subgraph of $G[X_A]$. So child (c) exists, and $A\in\spSol(U,P\cup\{v\},X\cup\{v\})$ because $P\cup\{v\}\subseteq A\subseteq U$ and every $x\in X\cup\{v\}$ has $\spdeg_A(x)>t$.
\end{proof}

\begin{proof}[Proof of Theorem~\ref{sp:main}\ref{sp:main-cover}--\ref{sp:main-hub}]
\ref{sp:main-cover}: Let $S$ be $(h,g)$-tame. Every subset of $V$ lies in $\spSol(V,\emptyset,\emptyset)$, so $S$ lies in the solution set of the root. Starting at the root, as long as the current node $Q$ with $S\in\spSol(Q)$ is not a leaf, Lemma~\ref{sp:step} gives a child $Q'$ with $S\in\spSol(Q')$; in particular $Q$ is not a dead end. By Lemma~\ref{sp:depth} this walk stops after at most $2n$ steps, necessarily at a leaf $(U_j,P_j,X_j)$ with $S\in\spSol(U_j,P_j,X_j)$. Thus $S\subseteq U_j$ and $X_j\subseteq X_S$, and the pair $(U_j,X_j)$ is output.

\ref{sp:main-deg}: At a leaf no $v\in U_j\setminus X_j$ has $\spdeg_{U_j}(v)>d$, by definition of a leaf.

\ref{sp:main-hub}: $|X_j|\le h$ and $e(G[X_j])\le g$ by Lemma~\ref{sp:wellformed}. Each edge of $G[U_j]$ either has both ends in $X_j$ (at most $g$ such edges) or has an end in $U_j\setminus X_j$; the latter number at most $\sum_{v\in U_j\setminus X_j}\spdeg_{U_j}(v)\le d\,|U_j\setminus X_j|\le dn$.
\end{proof}

\subsection{Counting the leaves}\label{sp:sec-count}

\begin{lemma}\label{sp:ineq}
Let $t,d,\eta$ be as in Theorem~\ref{sp:main}, and put $\lambda=1+\eta$, $\mu=4/\eta$. Then $\mu\le d/t$, and for every integer $\delta\ge d+1$,
\[
\frac1\lambda+\frac1\mu+\sum_{j=0}^{t}\binom{\delta}{j}\lambda^{-(\delta-j)}\le1 .
\]
\end{lemma}

\begin{proof}
Since $d\ge2t$, $\log(ed/t)\ge\log(2e)>2$; hence $\eta>8t/d$, and $\log(ed/t)\ge1$ gives $\mu=4/\eta=d/(t\log(ed/t))\le d/t$.

Since $0<\eta\le1$, we have $1/\lambda=1-\eta/(1+\eta)\le1-\eta/2$, and $1/\mu=\eta/4$. It therefore suffices to show
\[
\Sigma:=\sum_{j=0}^{t}\binom{\delta}{j}\lambda^{-(\delta-j)}\le\frac\eta4 .
\]
First, for integers $1\le t\le\delta$,
\[
\Bigl(\frac t\delta\Bigr)^t\sum_{j=0}^{t}\binom\delta j\le\sum_{j=0}^{t}\binom\delta j\Bigl(\frac t\delta\Bigr)^j\le\Bigl(1+\frac t\delta\Bigr)^\delta\le e^t,
\qquad\text{so}\qquad \sum_{j=0}^{t}\binom\delta j\le\Bigl(\frac{e\delta}t\Bigr)^t .
\]
Here $t\le d<\delta$. Second, $\lambda\ge1$ and $\delta-j\ge\delta-t$ for $j\le t$, so $\lambda^{-(\delta-j)}\le\lambda^{-(\delta-t)}$. Third, $1+\eta\ge2^\eta$ for $\eta\in[0,1]$, since the convex function $x\mapsto2^x$ agrees with $x\mapsto1+x$ at $x=0$ and $x=1$. Together,
\[
\log\Sigma\le t\log\frac{e\delta}t-\eta(\delta-t)=:-F(\delta).
\]
Regard $F$ as a function of real $\delta\ge d$. Its derivative is $F'(\delta)=\eta-\frac{t}{\delta\ln2}\ge\eta-\frac{t}{d\ln2}>\frac{8t}d-\frac{t}{d\ln 2}>0$, because $1/\ln2<8$. Hence $F(\delta)\ge F(d)$ for all $\delta\ge d$. Using $d-t\ge d/2$ and $\eta d=4t\log(ed/t)$,
\[
F(d)=\eta(d-t)-t\log\frac{ed}t\ge\frac{\eta d}2-t\log\frac{ed}t=t\log\frac{ed}t .
\]
Finally $\log(4/\eta)=\log\mu\le\log(d/t)\le\log(ed/t)\le t\log(ed/t)\le F(\delta)$. Therefore $\Sigma\le2^{-F(\delta)}\le\eta/4$, and
\[
\frac1\lambda+\frac1\mu+\Sigma\le\Bigl(1-\frac\eta2\Bigr)+\frac\eta4+\frac\eta4=1.\qedhere
\]
\end{proof}

\begin{lemma}[Number of childless nodes]\label{sp:tau}
For a node $Q=(U,P,X)$ of $\mathcal T$ let $\tau(Q)$ be the number of childless nodes in the subtree of $\mathcal T$ rooted at $Q$. With $\lambda=1+\eta$ and $\mu=4/\eta$,
\[
\tau(Q)\le\lambda^{|U|}\mu^{\,h-|X|}.
\]
In particular, $\tau(V,\emptyset,\emptyset)\le(1+\eta)^n(4/\eta)^h$.
\end{lemma}

\begin{proof}
Note $h-|X|\ge0$ by Lemma~\ref{sp:wellformed}, and $\lambda\ge1$, $\mu\ge4\ge1$. We use induction on the height of the subtree, which is finite by Lemma~\ref{sp:depth}. If $Q$ is childless, $\tau(Q)=1\le\lambda^{|U|}\mu^{h-|X|}$. Otherwise, $\tau(Q)$ is the sum of $\tau$ over the children of $Q$. Let $u=|U|$, $r=h-|X|$, and let $v,\delta$ be as in the procedure, so $\delta\ge d+1$. By induction and Lemma~\ref{sp:wellformed}:
\begin{itemize}
\item child (a), if present, contributes at most $\lambda^{u-1}\mu^{r}$;
\item a child (b$_J$) with $|J|=j$ contributes at most $\lambda^{u-(\delta-j)}\mu^{r}$, and there are at most $\binom\delta j$ such sets $J\subseteq N_U$, for each $0\le j\le t$;
\item child (c), if present (then $r\ge1$), contributes at most $\lambda^{u}\mu^{r-1}$.
\end{itemize}
Hence
\[
\tau(Q)\le\lambda^u\mu^r\Bigl(\frac1\lambda+\frac1\mu+\sum_{j=0}^{t}\binom\delta j\lambda^{-(\delta-j)}\Bigr)\le\lambda^u\mu^r
\]
by Lemma~\ref{sp:ineq}.
\end{proof}

\begin{proof}[Proof of Theorem~\ref{sp:main}\ref{sp:main-count}]
The output pairs correspond to the leaves of $\mathcal T$, which are among the childless nodes, so $q\le\tau(V,\emptyset,\emptyset)\le(1+\eta)^n(4/\eta)^h$ by Lemma~\ref{sp:tau}. Moreover $1+\eta\le e^\eta\le 2^{2\eta}$ (as $e<4$) and $4/\eta\le d/t$ by Lemma~\ref{sp:ineq}.
\end{proof}

\subsection{Polynomial-space enumeration}\label{sp:sec-space}

\begin{proof}[Proof of Theorem~\ref{sp:main}\ref{sp:main-time}]
\emph{Size of the tree.} Every node of $\mathcal T$ has a childless descendant (follow children until none exist; this terminates by Lemma~\ref{sp:depth}), so every node lies on a root-to-childless-node path. Such a path has at most $2n+1$ nodes by Lemma~\ref{sp:depth}, and there are $\tau:=\tau(V,\emptyset,\emptyset)$ such paths. Hence $\mathcal T$ has at most $(2n+1)\tau\le(2n+1)(1+\eta)^n(4/\eta)^h$ nodes.

\emph{The traversal.} The algorithm performs a depth-first traversal of $\mathcal T$, generating children lazily. It keeps a stack holding the current root-to-node path. For every node $(U,P,X)$ on the stack, it stores the three sets as $n$-bit indicator vectors, the chosen vertex $v$, and a cursor recording which child is currently being explored: first (a) (if it exists), then the sets $J$ of the (b$_J$) children in a fixed order, then (c) (if it exists). The (b$_J$) children are exactly the sets $J=(N_U\cap P)\cup J'$ with $J'\subseteq N_U\setminus P$ and $|J'|\le t-|N_U\cap P|$ (none if $|N_U\cap P|>t$); the cursor stores the current $J'$ as an $n$-bit vector, and the next $J'$ in the order ``by size, then lexicographic'' is computed from the current one in time polynomial in $n$. Thus every cursor step produces an actual child, and no time is spent on non-existent children.

\emph{Work per node.} At a node, computing $\spdeg_U(w)$ for all $w\in U$, finding $v$ (or detecting a leaf), computing $N_U$, $N_U\cap P$, checking $v\in P$, checking the condition of (c) by counting the edges of $G[X\cup\{v\}]$, forming a child, and advancing a cursor all take time polynomial in $n$ (the parameters $t,d,h,g$ enter only through comparisons of integers; we may replace $h$ and $g$ by $\min(h,n)$ and $\min(g,n^2)$ without changing the procedure, and $t\le d$ may be replaced by $\min(t,n)$, $d$ by $\min(d,n)$ in these comparisons, so all numbers involved have $O(\log n)$ bits). Each node is created once and visited a bounded number of times per child, so the total time is $(2n+1)\tau\cdot n^{O(1)}=(1+\eta)^n(4/\eta)^h\,n^{O(1)}$.

\emph{Space.} The stack has depth at most $2n+1$ and each frame uses $O(n)$ bits plus $O(\log n)$ bits of counters, so the space is $O(n^2)$ bits beyond the input; outputs are written one at a time and not stored. The implied constants are absolute.
\end{proof}

%% file: sections/framework.tex
\section{From the cover to exact algorithms}\label{sec:framework}

The cover reduces a vertex-determined tree problem on an arbitrary graph to
the same problem on subexponentially many hosts with $n\,\poly\log n$ edges
each. On a host, edge costs can be handled in two ways, and each gives a
general theorem. Subdividing every host edge turns edge costs into vertex
costs while keeping the number of vertices at $n\,\poly\log n$; a
polynomial-space solver for connected vertex sets then applies
(Section~\ref{sec:framework-ps}). Alternatively, an algorithm that counts
trees by size and cost works with the host's edges directly and pays only
$\log$ of the average degree in the exponent
(Section~\ref{sec:framework-ct}).

\subsection{Clique contraction}\label{sec:ant}

The new satisfiability algorithms enter our algorithms only through one kind of sum. For
integers $K\ge2$ and $\lambda\ge1$, the \emph{$(K,\lambda)$-clique} with tables
$W_1,\dots,W_K:(\{0,1\}^\lambda)^{K-1}\to\Z$ has the value
\[
\sum_{s}\ \prod_{u=1}^K W_u\bigl((s_{uv})_{v\ne u}\bigr),
\]
where $s$ ranges over all ways of putting a string $s_{uv}\in\{0,1\}^\lambda$ on each of the
$\binom K2$ pairs $\{u,v\}$ of nodes~\cite[Definition~3]{Ant26} (see Fact~\ref{ct:fact-def3}).
The tables are given by query access. Summing term by term takes about $2^{K^2\lambda/2}$
queries. We state our results for an arbitrary algorithm for this sum, through the following
two hypotheses.

\begin{hypothesis}[Clique contraction in time]\label{hyp:time}
There are constants $C_0\ge1$ and $C_{\rm g}\ge2$, integers $3\le K_0<K_1<\cdots$ with
$K_{\ell+1}\le K_\ell^{C_{\rm g}}$, and reals $1\ge e_0\ge e_1\ge\cdots>0$, such that $K_\ell$ and a number
in $[e_\ell,2e_\ell]$ can be computed from $\ell$ in time at most $K_\ell^{C_0}$, and one
deterministic algorithm, given $\ell\ge0$, integers $\lambda,B\ge1$ and query access to tables
$W_1,\dots,W_{K_\ell}$ with $|W_u|<2^B$, outputs the value of the $(K_\ell,\lambda)$-clique within
\[
2^{\,e_\ell K_\ell^2\lambda}\,\bigl(K_\ell(\lambda+B)\bigr)^{C_0K_\ell^2}
\]
operations, in the cost model of Fact~\ref{ct:fact-cost}.
\end{hypothesis}

\begin{hypothesis}[Clique contraction in space]\label{hyp:space}
There are $C_0$, $C_{\rm g}$, $(K_\ell)$ and $(e_\ell)$ as in Hypothesis~\ref{hyp:time}, and a
deterministic procedure that, given $\ell\ge0$, an integer $\lambda\ge1$, a prime
$q\ge(K_\ell^2\lambda)^{C_0}$, an integer $w\ge\lceil\log q\rceil$ and a halting oracle for tables
$W_1,\dots,W_{K_\ell}$ modulo $q$, halts and returns the value of the $(K_\ell,\lambda)$-clique
modulo $q$, in own space at most
\[
e_\ell K_\ell^2\lambda+C_0K_\ell^2\bigl(\log(\lambda+1)+w\bigr),
\]
in the model of Section~\ref{ps:sec-conv}.
\end{hypothesis}

The number $e_\ell$ is the \emph{savings factor}: compared with term-by-term summation, the
exponent shrinks by the factor $2e_\ell$. The second factor in Hypothesis~\ref{hyp:time} does not
depend on $\lambda$ and is small in all our applications.
Hypothesis~\ref{hyp:time} is modelled on the hypothesis of~\cite[Theorem~D(a)]{Ant26}, from
which that paper derives its counting algorithm for $k$-CNF formulas. The differences are that
\cite{Ant26} requires $e_\ell\ge(\log K_\ell)^{-C_0}$, which we drop so as to allow any savings
factor; that we require the $e_\ell$ to be nonincreasing and $K_0\ge3$; and that we name the
growth exponent $C_{\rm g}$ separately (in~\cite{Ant26} it is $C_0$).

\begin{fact}[{\cite[Theorems~A, B and~D(b)]{Ant26}}]\label{fact:ant-time}
The clique algorithm of~\cite[Theorem~A(b)]{Ant26}, with the pieces of~\cite[Theorem~B]{Ant26},
satisfies Hypothesis~\ref{hyp:time} with $C_{\rm g}=10$ and $e_\ell=0.85\cdot2^{-\ell/2}$, and
these satisfy $e_\ell\le c_D(\log K_\ell)^{-1/2}$ with $c_D=0.85\sqrt{3x_0+6}$, where $x_0$ is an
absolute constant of~\cite{Ant26}.
\end{fact}

Indeed, \cite[Theorem~A(a)]{Ant26} gives $K_{\ell+1}\le K_\ell^{10}$, a savings factor at most
$0.85\rho^\ell$ with $\rho=1/\sqrt2$, and $2^\ell\ge\log K_\ell/(3x_0+6)$; \cite[Theorem~A(c)]{Ant26}
notes that a number between $0.85\rho^\ell$ and $\rho^\ell$ is computable in time polynomial in
$K_\ell$; and \cite[Theorem~D(b)]{Ant26} states that these parameters satisfy the hypothesis of
its Theorem~D(a). The operation count of~\cite[Theorem~A(b)]{Ant26} includes all arithmetic on
integers longer than a word: its base case charges a polynomial in $K_0(\lambda+B)$ operations
per term, its induction step charges a polynomial in $g_\ell^2(\lambda+B)$ operations for each
arithmetic step, and its reduction from networks to cliques~\cite[Lemma~8]{Ant26} is charged in
the same way.

\begin{proposition}[Appendix~\ref{ps:sec-clq}]\label{prop:ant-space}
The clique recursion of~\cite{Ant26}, with the pieces of its Appendix~B, can be carried out so
that it satisfies Hypothesis~\ref{hyp:space}, with $C_{\rm g}=4$ and $e_\ell=0.83\cdot2^{-\ell/2}\le
O\bigl((\log K_\ell)^{-1/2}\bigr)$.
\end{proposition}

\paragraph{Parameters.} For $0<\delta<1$ put
\[
\theta_\delta=\min\Bigl\{\frac1{18},\frac\delta{10}\Bigr\},\qquad\gamma_\delta=\frac{\theta_\delta}{C_{\rm g}},
\]
and for $x\ge2$ let $\bar e_\delta(x)=e_\ell$ for the largest $\ell$ with $K_\ell\le x^{\theta_\delta}$,
and $\bar e_\delta(x)=1$ if there is none. Since the $e_\ell$ do not increase, $\bar e_\delta$ is
nonincreasing. Since $K_{\ell+1}\le K_\ell^{C_{\rm g}}$, the $K_\ell$ used lies in
$(x^{\gamma_\delta},x^{\theta_\delta}]$ once $x\ge K_0^{1/\theta_\delta}$, so $\bar e_\delta(x)$ is the
savings factor on cliques of size polynomial in $x$. For the algorithms of~\cite{Ant26},
$\bar e_\delta(x)=O_\delta\bigl((\log x)^{-1/2}\bigr)$.

\paragraph{Other uses of~\cite{Ant26}.} Besides the clique, the polynomial-space solver uses
the definitions of networks and pieces~\cite[Definitions~1, 2 and~7]{Ant26} and the grouping
lemmas~\cite[Lemma~1 and Lemma~8(ii)]{Ant26}, which reduce networks to cliques; and, for
Proposition~\ref{prop:ant-space}, one level of piece contraction~\cite[Proposition~3]{Ant26}
and the vertex-operator construction of~\cite[Appendix~B]{Ant26}. Each statement is quoted where
it is used. Everything else, including the cover theorem, the reductions of this section, the
clique constructions of Section~\ref{sec:counting} and the network constructions of
Appendix~\ref{app:polyspace}, is proved here. The main theorem of~\cite{Ant26} has been
formalized in Lean, along a route that passes through the clique algorithm of its
Theorem~A(b)~\cite[Appendix~E]{Ant26}.

\subsection{The two sparse solvers}\label{sec:solvers}

The counting solver is proved in Section~\ref{sec:counting} and the polynomial-space solver in Appendix~\ref{app:polyspace}. Both rest on clique
contraction (Section~\ref{sec:ant}). The first solver works with vertex costs and clause
constraints on the chosen vertex set.

\begin{theorem}[Appendix~\ref{app:polyspace}]\label{thm:ps-restated}
There is an absolute constant $C\ge1$ with the following property. Let $H$ be
a graph on $N$ vertices, let $\emptyset\ne T\subseteq V(H)$, let
$c:V(H)\to\Z$ satisfy $|c(v)|<2^B$, and let $\Phi$ be a CNF formula over the
variables $\{x_v:v\in V(H)\}$ with any number of clauses of width at most two
and $m_3$ clauses of width at least three. Put $N^*=N+m_3$ and suppose
$B+\lceil\log N^*\rceil+2\le N^*/(\log N^*)^{900}$. A deterministic algorithm finds a set
$A\subseteq V(H)$ minimizing $c(A)$ subject to $T\subseteq A$, $H[A]$
connected and $\Phi(\mathbf 1_A)=1$, or reports that none exists. It uses
space $(N^*+B+|\Phi|)^{C}$ and time
\[
(N^*+B+|\Phi|)^{C}\cdot
2^{\,C\,N^*(\log\log N^*)^3/\sqrt{\log(2+N^*/(B+\log N^*))}}.
\]
\end{theorem}

This is Theorem~\ref{ps:main}, proved with the clique recursion of~\cite{Ant26}
(Proposition~\ref{prop:ant-space}). Already on its own it gives deterministic
polynomial-space algorithms for vertex-weighted problems on graphs of any
density (Section~\ref{sec:vertex-weighted}). For an arbitrary clique algorithm,
Theorem~\ref{ps:general} gives the same solver for costs of length $N^{\ast\,1-\delta}$ in time
\[
(N^*+|\Phi|)^{C}\cdot2^{\,C\left(e\,N^*(\log(2/e)+\log\log N^*)^3\,+\,N^{*\,1-\gamma'_\delta}\right)},\qquad
e=\bar e_\delta(N^*),\quad\gamma'_\delta=\gamma_\delta/40,
\]
under Hypothesis~\ref{hyp:time}, and also in polynomial space under
Hypothesis~\ref{hyp:space}. The second solver counts trees.

\begin{theorem}[Section~\ref{sec:counting}]\label{thm:ct-restated}
Assume Hypothesis~\ref{hyp:time} and let $0<\delta<1$. There are a constant $C$, depending only
on $\delta$ and on the constants of the hypothesis, and a deterministic algorithm with the
following behaviour. The input is a graph $G$ with $n\ge2$ vertices and $m$
edges, a nonempty set $R\subseteq V$, edge costs $\gamma:E\to\{0,\dots,W\}$
and vertex profits $\pi:V\to\{0,\dots,P\}$ with
$\log\bigl((W+1)(P+1)\bigr)\le n^{1-\delta}$. For all $s,x,y$, it outputs the
number of trees $Y$ in $G$ with at least one edge, $R\subseteq V(Y)$,
$|V(Y)|=s$, $\gamma(E(Y))=x$ and $\pi(V(Y))=y$. It runs in time
\[
2^{\,C\,(\bar e_\delta(n)\,n\log(2+m/n)\,+\,n^{1-\gamma_\delta}\log n)},
\]
which is $2^{O_\delta(n\log(2+m/n)/\sqrt{\log n})}$ with the algorithm of~\cite{Ant26}.
\end{theorem}

Note the factor $\log(2+m/n)$: on a host with
$n\,\poly\log n$ edges it is $O(\log\log n)$, whereas on the input graph it
can be $\Theta(\log n)$, which would make the bound exponential. The cover
is what brings the average degree down. The term $n^{1-\gamma_\delta}\log n$ is the cost of
the reduction itself; it depends on the clique algorithm only through the growth exponent
$C_{\rm g}$ of its clique sizes, not through its savings factor, so it bounds what any clique
algorithm with these clique sizes can give through this theorem.

Applied to the input graph itself with $R=T$, $\gamma=w$ and $\pi=c$,
Theorem~\ref{thm:ct-restated} gives Theorem~\ref{thm:sparse-intro}: the
optimum is the least $x+y$ over the triples $(s,x,y)$ with a nonzero count.
If $|T|\le1$, a cheapest tree has at most one vertex, since the costs are
nonnegative.

\subsection{Problems with clause constraints, in polynomial space}\label{sec:framework-ps}

The first general problem asks for a cheapest tree whose vertex set
contains given terminals and satisfies a CNF formula.

\begin{definition}[Clause-constrained tree problem]\label{def:ctp}
An instance consists of a graph $G=(V,E)$, a set $T\subseteq V$, edge costs
$w:E\to\N$, vertex costs $c:V\to\Z$, and a CNF formula $\Phi$ over
$\{x_v:v\in V\}$. A tree $Y$ in $G$ is \emph{feasible} if $T\subseteq V(Y)$ and
$\Phi(\mathbf 1_{V(Y)})=1$. The goal is a feasible tree minimizing
$w(E(Y))+c(V(Y))$.
\end{definition}

The problem is vertex-determined. Steiner Tree is the case $\Phi\equiv1$. We
write $b$ for the cost length, meaning that every cost has absolute value
below $2^b$, and $m_3$ for the number of clauses of $\Phi$ of width at least
three.

\begin{theorem}\label{thm:ctp}
Let $0<\delta<1$. The clause-constrained tree problem with $b\le n^{1-\delta}$ and
$m_3\le n^{O(1)}$ can be solved by a deterministic algorithm in polynomial
space and time
\[
\poly(|I|)\cdot2^{\,O\left(n(\log\log n)^{3/2}/(\log n)^{1/8}\;+\;m_3(\log\log n)^3/\sqrt{\log n}\right)},
\]
where $|I|$ is the bit length of the instance and the constant in the $O$ depends only
on $\delta$.
\end{theorem}

The proof subdivides the edges of each host. Let $H$ be a spanning subgraph
of $G$. Its \emph{subdivision} $H^\circ$ replaces every edge $e=uv$ of $H$ by
a path $u\,z_e\,v$ through a new vertex $z_e$, of cost $c(z_e)=w(e)\ge0$;
original vertices keep their costs, $T$ and $\Phi$ are unchanged, and the
variables $x_{z_e}$ do not occur in $\Phi$.

\begin{lemma}\label{lem:subdivide}
The minimum of $c(A)$ over sets $A\subseteq V(H^\circ)$ with $T\subseteq A$,
$H^\circ[A]$ connected and $\Phi(\mathbf 1_{A\cap V})=1$ equals the minimum cost
of a feasible tree in $H$; if $T\ne\emptyset$, one exists if and only if the
other does. A tree attaining the second minimum can be read off from a set
attaining the first in polynomial time.
\end{lemma}

\begin{proof}
A feasible tree $Y$ in $H$ gives the set
$A=V(Y)\cup\{z_e:e\in E(Y)\}$, which induces a connected subgraph of $H^\circ$,
contains $T$, satisfies $A\cap V=V(Y)$, and has $c(A)=w(E(Y))+c(V(Y))$.
Conversely, let $A$ be as in the statement. Take a spanning tree of
$H^\circ[A]$ and repeatedly delete leaves of the form $z_e$; this does not
increase the cost, because $c(z_e)\ge0$, and it does not change $A\cap V$.
In the resulting tree, each remaining $z_e$ has degree two, since its only
neighbours in $H^\circ$ are the endpoints of $e$. Suppressing these vertices
gives a tree $Y$ in $H$ with $V(Y)=A\cap V$ and cost at most $c(A)$; it is
feasible because $T\subseteq A\cap V$ and $\Phi$ depends only on $A\cap V$.
(If $T\ne\emptyset$, then $A\cap V\ne\emptyset$, so $Y$ is not empty.)
\end{proof}

\begin{proof}[Proof of Theorem~\ref{thm:ctp}]
Instances with $n$ below a constant are solved by enumerating vertex sets
and using Lemma~\ref{lem:vd}. If $T=\emptyset$, solve the $n$ instances with
$T=\{r\}$ for $r\in V$ and return the best; every nonempty tree is feasible
for one of them. So assume $T\ne\emptyset$.

Let $L$ be the integer nearest to $(\log n)^{1/8}(\log\log n)^{-1/2}$.
Enumerate the cover of Theorem~\ref{thm:cover} for this $L$. For every host
$H$, solve the instance of Lemma~\ref{lem:subdivide} on $H^\circ$ with
Theorem~\ref{thm:ps-restated}, and keep the best tree found. By
Lemma~\ref{lem:vd} some optimal tree has edge set $\MSF(S)$ for its vertex set
$S$, and some host contains $\MSF(S)$. Every tree in a host is a tree in $G$.
So the best tree over all hosts is optimal, and if no host has a feasible
tree, then $G$ has none.

\emph{Running time.} A host has at most $nL^3+3nL$ edges, so $H^\circ$ has
$N\le n+nL^3+3nL$ vertices and $N^*=N+m_3$. The costs on $H^\circ$ have
length at most $b\le n^{1-\delta}$. Since $N^*\ge n$ and $m_3\le n^{O(1)}$, we have
$\log\log N^*=O(\log\log n)$ and $N^*/(b+\log N^*)\ge n^{\delta}/2$, so the
hypothesis of Theorem~\ref{thm:ps-restated} holds for large $n$ and the
denominator in its exponent is $\Omega(\sqrt{\delta\log n})$. One host therefore
costs
\[
\poly(|I|)\cdot2^{O\left((nL^3+m_3)(\log\log n)^3/\sqrt{\log n}\right)}.
\]
There are $2^{O(n\log L/L)}$ hosts. With our choice of $L$, both
$n\log L/L$ and $nL^3(\log\log n)^3/\sqrt{\log n}$ are
$O(n(\log\log n)^{3/2}/(\log n)^{1/8})$. Hosts are processed one at a time,
so the space is polynomial.
\end{proof}

The same proof works with any clique algorithm. With savings factor $e$, the subdivided host
costs about $e\,nL^3$, against $2^{O(n\log L/L)}$ hosts, so the best choice is $L\approx e^{-1/4}$.

\begin{theorem}\label{thm:ctp-general}
Assume Hypothesis~\ref{hyp:time}, let $0<\delta<1$, put $e=\bar e_\delta(n)$ and
$\gamma'_\delta=\gamma_\delta/40$, and let $\Lambda_e=\log(2/e)+\log\log n$. The
clause-constrained tree problem with $b\le n^{1-\delta}$ and $m_3\le n^{O(1)}$ can be solved by
a deterministic algorithm in time
\[
\poly(|I|)\cdot2^{\,O\left((e^{1/4}n+e\,m_3)\Lambda_e^3\,+\,n^{1-\gamma'_\delta/5}+m_3^{1-\gamma'_\delta}\right)},
\]
with constants depending only on $\delta$, on the constants of the hypothesis and on the
exponent in $m_3\le n^{O(1)}$. Under Hypothesis~\ref{hyp:space} it runs in polynomial space.
\end{theorem}

\begin{proof}
Follow the proof of Theorem~\ref{thm:ctp}, with $L=\max\{2,\min\{\lceil\tilde e^{-1/4}\rceil,
\lceil n^{\gamma'_\delta/4}\rceil\}\}$ for a computed $\tilde e\in[e,2e]$, and with
Theorem~\ref{ps:general} in place of Theorem~\ref{thm:ps-restated}. A host gives $N^*\le
5nL^3+m_3$, costs of length $b\le n^{1-\delta}\le N^{*\,1-\delta}$, and, since $\bar e_\delta$ is
nonincreasing and $N^*\ge n$, savings factor $\bar e_\delta(N^*)\le e$. Since $N^*\le n^{O(1)}$,
$\log\log N^*\le\log\log n+O(1)$, and since $x\mapsto x(\log(2/x)+c)^3$ increases on $(0,1]$
whenever $c\ge3/\ln2$, which holds for $c=\log\log n$ and large $n$, one host costs
$2^{O((nL^3+m_3)e\Lambda_e^3+(5nL^3)^{1-\gamma'_\delta}+m_3^{1-\gamma'_\delta})}$ up to polynomial
factors, and there are $2^{O(n\log L/L)}$ hosts. If $L=\lceil\tilde e^{-1/4}\rceil$, then
$eL^3=O(e^{1/4})$ and $n\log L/L=O(e^{1/4}n\log(2/e))$. If $L=\lceil n^{\gamma'_\delta/4}\rceil$,
then $e\le2n^{-\gamma'_\delta}$, so, as $x(\log(2/x)+\log\log n)^3$ increases in $x$,
$e\,nL^3\Lambda_e^3$ and $n\log L/L$ are
$O(n^{1-\gamma'_\delta/4}\log^3n)$. In both cases
$(5nL^3)^{1-\gamma'_\delta}=O(n^{1-\gamma'_\delta/4})$. The case $L=2$ occurs only when $e$ is
bounded below by a constant. Finally $n^{1-\gamma'_\delta/4}\log^3n\le n^{1-\gamma'_\delta/5}$
for large $n$. Hosts are processed one at a time.
\end{proof}

\subsection{Problems with size and profit, by counting}\label{sec:framework-ct}

The second general problem allows the objective to depend on the number of
vertices and on a second additive quantity, the profit, collected on them.

\begin{definition}[Size--profit tree problem]\label{def:spt}
An instance consists of a graph $G=(V,E)$, a set $R\subseteq V$, edge costs
$w:E\to\{0,\dots,W\}$, vertex profits $\pi:V\to\{0,\dots,P\}$, and an
objective $\Psi:\N^3\to\Z\cup\{+\infty\}$ that is nondecreasing in its first
argument and computable in time polynomial in the length of its arguments.
The goal is a tree $Y$ in $G$ with $R\subseteq V(Y)$ minimizing
$\Psi\bigl(w(E(Y)),\,|V(Y)|,\,\pi(V(Y))\bigr)$.
\end{definition}

The problem is vertex-determined, so Lemma~\ref{lem:vd} applies.
Constraints are encoded by the value $+\infty$: for example,
$\Psi(x,s,y)=x$ if $s=k$ and $+\infty$ otherwise gives $k$-MST.

\begin{theorem}\label{thm:spt}
Assume Hypothesis~\ref{hyp:time} and let $0<\delta<1$. The size--profit tree problem with
$\log\bigl((W+1)(P+1)\bigr)\le n^{1-\delta}$ can be solved by a deterministic algorithm in time
\[
2^{\,O\left(e\,n\log(2/e)\,+\,n^{1-\gamma_\delta}\log n\right)},\qquad e=\bar e_\delta(n),
\]
where the constant in the $O$ depends only on $\delta$ and on the constants of the hypothesis.
With the algorithm of~\cite{Ant26} (Fact~\ref{fact:ant-time}), this is
$2^{O_\delta(n\log\log n/\sqrt{\log n})}$.
\end{theorem}

\begin{proof}
For $n$ below a constant, enumerate vertex sets. Trees with one vertex are
checked directly. Compute $\tilde e\in[e,2e]$, let
$L=\max\{2,\min\{\lceil1/\tilde e\rceil,\lceil n^{\gamma_\delta}\rceil\}\}$, and enumerate the
cover of Theorem~\ref{thm:cover}. For every host $H$ and, if $R=\emptyset$, every
root $r\in V$ (with $R$ replaced by $\{r\}$), compute the counts of
Theorem~\ref{thm:ct-restated} on $H$ with $\gamma=w$. The value of the host
is the minimum of $\Psi(x,s,y)$ over the triples with a nonzero count. As in
the proof of Theorem~\ref{thm:ctp}, Lemma~\ref{lem:vd} and the cover show
that the minimum over hosts is the optimum.

A host has $n$ vertices and $m'\le nL^3+3nL$ edges, so $\log(2+m'/n)=O(\log L)$, and by
Theorem~\ref{thm:ct-restated} one call takes time $2^{O(e\,n\log L+n^{1-\gamma_\delta}\log n)}$.
There are $2^{O(n\log L/L)}$ hosts and at most $n$ roots. If $L=\lceil1/\tilde e\rceil$, then
$\log L=O(\log(2/e))$ and $n\log L/L=O(e\,n\log(2/e))$. Otherwise $L\le\lceil n^{\gamma_\delta}\rceil$
with $1/\tilde e\ge n^{\gamma_\delta}$, so $e\le n^{-\gamma_\delta}$ and both $e\,n\log L$ and
$n\log L/L$ are $O(n^{1-\gamma_\delta}\log n)$; the case $L=2$ occurs only for $e$ bounded below
by a constant, where the bound is trivial. The tables have at most
$n\cdot(nW+1)(nP+1)=2^{O(n^{1-\delta})}$ entries, each with $O(n\log n)$ bits, and $\Psi$ is
evaluated on arguments of $O(n^{1-\delta})$ bits. With Fact~\ref{fact:ant-time},
$e=O_\delta((\log n)^{-1/2})$, which gives the last claim.

\emph{Recovering a tree.} Let $H$ be a host of optimal value. Process its edges
in a fixed order; delete an edge if the remaining graph still has a tree of
optimal value, as certified by one more round of counting. Each refused
deletion concerns an edge that lies in every optimal tree of the current
graph, and remains so after later deletions. At the end, the remaining graph
contains an optimal tree and every remaining edge lies in it, so its edges
form an optimal tree. This takes $|E(H)|\cdot n$ further calls.
\end{proof}

%% file: sections/applications.tex
\section{Applications}\label{sec:applications}

This section derives the algorithms of Table~\ref{tab:results} from
Theorems~\ref{thm:ctp} and~\ref{thm:spt}, and, for vertex-weighted and
induced-subgraph problems, from the polynomial-space solver directly. Throughout, $G=(V,E)$ has $n$
vertices and any number of edges, $w:E\to\N$ are edge costs, and all
algorithms are deterministic and output an optimal solution. We say that
costs have length $b$ if all of them have absolute value below $2^b$. We
refer to the bounds
\[
\tau_{\mathrm{ps}}(n)=2^{O(n(\log\log n)^{3/2}/(\log n)^{1/8})}
\qquad\text{and}\qquad
\tau_{\mathrm{ct}}(n)=2^{O(n\log\log n/\sqrt{\log n})},
\]
both for costs of length $n^{1-\delta}$, the first with polynomial space. Here $0<\delta<1$ is
an arbitrary constant, fixed throughout, and the constants in these and the following bounds
depend only on $\delta$. Polynomial factors in the input length are suppressed. The bounds
below are those obtained with the clique algorithm of~\cite{Ant26}; Section~\ref{sec:app-general}
states them for an arbitrary clique algorithm. Where a reduction adds $O(\log n)$ bits to the
costs, or packs several quantities into one, we apply the general theorems with $\delta/2$ in
place of $\delta$; since $\delta$ is arbitrary, this does not change the statements.

\subsection{Steiner Tree}\label{sec:app-steiner}

In \prob{Steiner Tree} we are given $G$, edge costs $w$, vertex costs
$c:V\to\N$, and terminals $\emptyset\ne T\subseteq V$, and we seek a tree
$Y$ in $G$ with $T\subseteq V(Y)$ minimizing $w(E(Y))+c(V(Y))$. The usual
edge-weighted problem is the case $c\equiv0$.

\begin{theorem}\label{thm:steiner}
\prob{Steiner Tree} on $n$-vertex graphs can be solved deterministically
\begin{enumerate}[label=(\arabic*)]
\item in time $\tau_{\mathrm{ct}}(n)$, for costs of length $n^{1-\delta}$; and
\item in polynomial space and time $\tau_{\mathrm{ps}}(n)$, for costs of length
 $n^{1-\delta}$.
\end{enumerate}
\end{theorem}

\begin{proof}
Part~(1) is Theorem~\ref{thm:spt}, with the algorithm of~\cite{Ant26}, applied with $\delta/2$
in place of $\delta$, $R=T$, profits $\pi=c$, and $\Psi(x,s,y)=x+y$; costs of length $n^{1-\delta}$
give $\log((W+1)(W'+1))\le2n^{1-\delta}+2\le n^{1-\delta/2}$ for large $n$. Part~(2) is Theorem~\ref{thm:ctp} with $\Phi\equiv1$, so
$m_3=0$.
\end{proof}

Theorem~\ref{thm:steiner} allows vertex costs of either sign in part~(2),
since Theorem~\ref{thm:ctp} does; this is used next. For comparison, the best
previous bound in terms of $n$ for arbitrary edge costs is $O(1.59^n)$ in
polynomial space~\cite{FGKLS13}. With exponential space, enumerating the
$2^{n-k}$ sets of non-terminals for small $k$ and running the
$(2+\varepsilon)^k$ algorithm~\cite{MolleRichterRossmanith06,Fuchs07} for
large $k$ gives $O(1.42^n)$~\cite{FGKLS13}.

\subsection{Prize-collecting problems}\label{sec:app-pcst}

In \prob{Prize-Collecting Steiner Tree} each vertex $v$ has a penalty
$\pi(v)\in\N$, and the cost of a tree $Y$ is
$w(E(Y))+\pi(V\setminus V(Y))$. In the rooted version, $Y$ must contain a given
root $r$; in the unrooted version, $Y$ is any tree. Writing
$\pi(V\setminus V(Y))=\pi(V)-\pi(V(Y))$, the problem becomes a
clause-constrained tree problem with $\Phi\equiv1$, $T=\{r\}$ (or
$T=\emptyset$), and vertex costs $c(v)=-\pi(v)$, plus the constant
$\pi(V)$. The \prob{Net Worth} problem, which maximizes
$\pi(V(Y))-w(E(Y))$, and the \prob{Maximum-Weight Connected Subgraph}
problem with edge costs are the same optimization up to sign. In the
counting regime, Theorem~\ref{thm:spt} applies with profits $\pi$ and
$\Psi(x,s,y)=x-y$.

\begin{corollary}\label{cor:pcst}
Rooted and unrooted \prob{Prize-Collecting Steiner Tree} and
\prob{Net Worth} with edge costs can be solved deterministically in
polynomial space and time $\tau_{\mathrm{ps}}(n)$ for costs and penalties of
length $n^{1-\delta}$, and in time $\tau_{\mathrm{ct}}(n)$ for costs and penalties
of length $n^{1-\delta}$.
\end{corollary}

We know of no algorithm for these problems faster than the $2^n\poly(n)$
enumeration of Section~\ref{sec:prelim}. The dynamic program of Rehfeldt
and Koch~\cite{RehfeldtKoch22}, which extends the Dreyfus--Wagner recursion,
runs in time $3^s\poly(n)$, where $s$ is the number of vertices with a
positive penalty; in the worst case $s=n$.

\subsection{Cardinality, quota and budget}\label{sec:app-kmst}

In \prob{$k$-MST}, we seek a minimum-cost tree with exactly $k$ vertices; in
the rooted version, it must contain a given root. For nonnegative costs,
\emph{at least} $k$ vertices gives the same optimum, by deleting leaves. With
vertex profits $\pi$, \prob{Quota Tree} asks for a minimum-cost tree $Y$ with
$\pi(V(Y))\ge Q$, and \prob{Budget Prize-Collecting Tree} for a tree
maximizing $\pi(V(Y))$ subject to $w(E(Y))\le D$. All three are size--profit
tree problems, with
\[
\Psi_{k}(x,s,y)=\begin{cases}x&s=k\\+\infty&\text{else,}\end{cases}\qquad
\Psi_{Q}(x,s,y)=\begin{cases}x&y\ge Q\\+\infty&\text{else,}\end{cases}\qquad
\Psi_{D}(x,s,y)=\begin{cases}-y&x\le D\\+\infty&\text{else,}\end{cases}
\]
each nondecreasing in $x$.

\begin{corollary}\label{cor:kmst}
\prob{$k$-MST} (rooted or unrooted, for every $k$), \prob{Quota Tree} and
\prob{Budget Prize-Collecting Tree} can be solved deterministically in
time $\tau_{\mathrm{ct}}(n)$ for costs and profits of length $n^{1-\delta}$.
For \prob{$k$-MST}, the tree may also carry vertex costs of length
$n^{1-\delta}$; with $w\equiv0$ this is the vertex-weighted problem of finding a
cheapest connected induced subgraph with exactly $k$ vertices.
\end{corollary}

The vertex-weighted case uses the cover with $w\equiv0$: the counting solver
needs a sparse graph even when there are no edge costs, because its running
time grows with $\log$ of the average degree.

For \prob{$k$-MST}, enumerating the $\binom nk$ vertex sets of size $k$ and
taking minimum spanning trees takes time $\binom nk\poly(n)$, and color
coding~\cite{AYZ95} gives $2^{O(k)}\poly(n,\log W)$. The first bound is
$2^{n-O(\log n)}$ for $k=n/2$, and the minimum of the two is $c^n$ for some
constant $c<2$, maximized at some $k=\Theta(n)$; both are exponential in $n$
whenever $k=\Theta(n)$. Corollary~\ref{cor:kmst} is subexponential uniformly
in $k$. For \prob{Quota Tree} and \prob{Budget Prize-Collecting Tree}, we
know of nothing faster than $2^n\poly(n)$.

\subsection{Constraints on the vertex set}\label{sec:app-clauses}

The clause formula of Theorem~\ref{thm:ctp} expresses covering and
domination requirements. Three standard edge-weighted problems arise.

\paragraph{Group Steiner Tree.} Given groups $g_1,\dots,g_\ell\subseteq V$,
find a minimum-cost tree meeting every group. Each group is the clause
$\bigvee_{v\in g_i}x_v$.

\paragraph{Dominating Tree.} Find a minimum-cost tree $Y$ such that every
vertex of $G$ lies in $V(Y)$ or has a neighbour in it. Each vertex $v$ gives
the clause $\bigvee_{u\in N[v]}x_u$. This is the edge-weighted analogue of
\prob{Connected Dominating Set}, studied as the dominating tree
problem~\cite{ShinShenThai10}.

\paragraph{Tree Cover.} Find a minimum-cost tree $Y$ such that every edge of
$G$ has an endpoint in $V(Y)$~\cite{AHH93}. Each edge $uv$ gives the clause
$x_u\vee x_v$. This is the edge-weighted analogue of \prob{Connected
Vertex Cover}.

In all three problems the domination or covering requirement refers to
$G$, not to the host: the formula $\Phi$ is built once from $G$ and passed
unchanged to every host, which only has to contain the edges of the solution.

\begin{corollary}\label{cor:clauses}
\prob{Dominating Tree} and \prob{Tree Cover} can be solved
deterministically in polynomial space and time $\tau_{\mathrm{ps}}(n)$ for
costs of length $n^{1-\delta}$. \prob{Group Steiner Tree} with $\ell\le n^{O(1)}$
groups can be solved in polynomial space and time
\[
2^{O\left(n(\log\log n)^{3/2}/(\log n)^{1/8}+\ell(\log\log n)^3/\sqrt{\log n}\right)},
\]
which is $\tau_{\mathrm{ps}}(n)$ when $\ell=O(n)$.
\end{corollary}

\begin{proof}
For \prob{Dominating Tree}, $m_3\le n$; for \prob{Tree Cover}, $m_3=0$, and
the formula has $|E|$ clauses of width two; for \prob{Group Steiner Tree},
$m_3\le\ell$. Apply Theorem~\ref{thm:ctp} with $T=\emptyset$.
\end{proof}

With $\ell$ groups, \prob{Group Steiner Tree} is solvable in time
$3^\ell\poly(n,\log W)$ by the Dreyfus--Wagner recursion over sets of
groups~\cite{DreyfusWagner71,Ding07}. For integer costs at most $W$, attaching
a new terminal to each group through edges of a large common cost reduces
it to \prob{Steiner Tree} with $\ell$ terminals, solvable in time
$2^\ell\poly(n,W)$~\cite{BHKK07}. With enumeration, the best previous bound is
therefore $\min\{2^n,3^\ell,2^\ell W\}\poly(n)$, which is exponential for
$\ell=\Theta(n)$. For \prob{Dominating Tree} and \prob{Tree Cover} with edge
costs, we know of no algorithm faster than $2^n\poly(n)$. Parameterized by the
number $k$ of vertices of the solution, \prob{Tree Cover} is solvable in time
$O^*(3.2361^k)$~\cite{MolleRichterRossmanith08}, which is exponential in $n$
when $k=\Theta(n)$.

The bound of Corollary~\ref{cor:clauses} stays subexponential in $n$ for up
to $\ell=o\bigl(n\sqrt{\log n}/(\log\log n)^3\bigr)$ groups, and the clauses of
Theorem~\ref{thm:ctp} may have any width and contain negative literals.
Senge~\cite{Senge26} lists both as open, namely more than linearly many
clauses of unbounded width, with \prob{Group Steiner Tree} with
$n\cdot\omega(1)$ groups as the example, and long clauses with negative
literals. Theorems~\ref{thm:ctp} and~\ref{thm:ps-restated} answer both
questions for optimization, deterministically and with costs, for up to
$n\cdot o\bigl(\sqrt{\log n}/(\log\log n)^3\bigr)$ wide clauses of any signs;
this includes $n\cdot\omega(1)$ groups for every $\omega(1)$ growing more
slowly than $\sqrt{\log n}/(\log\log n)^3$.

Three further problems fit Theorem~\ref{thm:ctp} directly.

\paragraph{Generalized Minimum Spanning Tree.} The vertex set is partitioned
into clusters $V_1,\dots,V_q$, and we seek a minimum-cost tree that contains
exactly one vertex of every cluster~\cite{MyungLeeTcha95}. Cluster $V_i$ gives
the clause $\bigvee_{v\in V_i}x_v$ and the clauses $\neg x_u\vee\neg x_v$ for
distinct $u,v\in V_i$, so $m_3\le q\le n$. Choosing one vertex per cluster in
all possible ways takes $\prod_i|V_i|\le3^{n/3}$ steps, and we know of
nothing faster in terms of $n$.

\paragraph{Prize-Collecting Group Steiner Tree.} Each group $g_j$ carries a
penalty $\pi_j\ge0$, paid if the tree misses $g_j$, and the tree must contain
a root $r$. Add a vertex $y_j$ adjacent only to $r$, with an edge of cost
$0$, vertex cost $\pi_j$, and the clause $x_{y_j}\vee\bigvee_{v\in g_j}x_v$.
Some optimal tree contains $y_j$ exactly when it misses $g_j$, since $y_j$
is a leaf of nonnegative cost. This generalizes both \prob{Prize-Collecting Steiner Tree} (singleton
groups) and \prob{Group Steiner Tree} (infinite penalties). The graph has
$n+\ell$ vertices and $m_3\le\ell$; the unrooted version tries every root.

\paragraph{Conflicts.} In \prob{Steiner Tree with Conflicts}, some pairs of
vertices may not both lie in the tree; deciding whether a feasible tree exists
is NP-complete~\cite{CornetLaforest17}. Each conflict is a clause of width
two, so any number of conflicts is free. The same applies to conflicts in
every problem of this section.

\begin{corollary}\label{cor:clauses2}
\prob{Generalized Minimum Spanning Tree}, \prob{Prize-Collecting Group
Steiner Tree} with $\ell=O(n)$ groups, and \prob{Steiner Tree with
Conflicts} can be solved deterministically in polynomial space and time
$\tau_{\mathrm{ps}}(n)$ for costs and penalties of length $n^{1-\delta}$.
\end{corollary}

\begin{proof}
Apply Theorem~\ref{thm:ctp} with the formulas above. For the
prize-collecting problem, the graph has $n+\ell=O(n)$ vertices.
\end{proof}

\subsection{Forests with few trees}\label{sec:app-forests}

The replacement lemma applies to every tree of a forest separately, so a
forest is determined by the vertex sets of its trees. When there are at most
$k$ trees, we can solve such problems by Theorem~\ref{thm:ctp} on a graph made
of $k$ copies of $G$.

In \prob{Steiner Forest}, we are given a set $D$ of demand pairs of vertices,
and we seek vertex-disjoint trees $Y_1,\dots,Y_j$ in $G$ such that both
vertices of every pair lie in the same tree, minimizing
$\sum_i\bigl(w(E(Y_i))+c(V(Y_i))\bigr)$ for vertex costs $c\ge0$. We call
such a family a \emph{$j$-forest}. If the demands come from $k$ nets
$T_1,\dots,T_k$, that is, $D$ consists of the pairs inside each net, then some
optimal solution is a $j$-forest with $j\le k$: trees without terminals can be
deleted, and every other tree contains a whole net. In \prob{Vertex-Disjoint
Steiner Trees}, we are given disjoint nonempty sets $T_1,\dots,T_k$ and seek
vertex-disjoint trees $Y_i\supseteq T_i$ of minimum total cost, with the
same costs $w,c\ge0$. With
$w\equiv0$ and $c\equiv0$, this is the decision problem \prob{$k$-Disjoint
Connected Subgraphs}~\cite{TelleVillanger13,KMPSL22}. With $|T_i|=2$ and
$c\equiv0$, it is \prob{Min-Sum Vertex-Disjoint Paths}: since $w\ge0$, a tree
containing $s_i$ and $t_i$ contains an $s_i$--$t_i$ path of no larger cost,
and paths inside disjoint trees are disjoint.

\begin{theorem}\label{thm:forests}
Let $1\le k\le n$. \prob{Steiner Forest} restricted to $j$-forests with
$j\le k$, in particular \prob{Steiner Forest} with $k$ nets, and
\prob{Vertex-Disjoint Steiner Trees} with $k$ terminal sets can be solved by a
deterministic algorithm in polynomial space and time
\[
\poly(|I|)\cdot2^{\,O\left(kn(\log\log n)^{3/2}/(\log n)^{1/8}\right)}
\]
for costs of length $n^{1-\delta}$. This is $2^{o(n)}$ for
$k=o\bigl((\log n)^{1/8}/(\log\log n)^{3/2}\bigr)$, and $\tau_{\mathrm{ps}}(n)$
for every fixed $k$.
\end{theorem}

\begin{proof}
For $n$ below a constant, use enumeration. Put $M=1+w(E)+c(V)$, so that every
forest costs less than $M$. The graph $G_k$ has a root $r$, ports
$p_1,\dots,p_k$, a copy $v^{(i)}$ of every $v\in V$ for every $i\le k$, and $n$
isolated vertices. Its edges are $u^{(i)}v^{(i)}$ with cost $w(uv)$ for
$uv\in E$, $rp_i$ with cost $0$, and $p_iv^{(i)}$ with cost $M$ for all $v$
and $i$. Vertex costs are $c(v^{(i)})=c(v)$, $c(p_i)=-M$ and $c(r)=0$. The
formula $\Phi$ contains
\begin{enumerate}[label=(\roman*)]
\item $\neg x_{v^{(i)}}\vee\neg x_{v^{(i')}}$ for all $v\in V$ and $i<i'$;
\item $\neg x_{p_i}\vee\bigvee_{v\in V}x_{v^{(i)}}$ for all $i$;
\end{enumerate}
and, for \prob{Steiner Forest},
\begin{enumerate}[label=(\roman*),start=3]
\item $\neg x_{s^{(i)}}\vee x_{t^{(i)}}$ and $x_{s^{(i)}}\vee\neg x_{t^{(i)}}$ for
 every pair $\{s,t\}\in D$ and every $i$;
\item for every connected component $C$ of the graph $(V,D)$ with $|C|\ge2$,
 the clause $\bigvee_{i\le k}x_{u_C^{(i)}}$ for a fixed $u_C\in C$.
\end{enumerate}
The terminal set is $\{r\}$ for \prob{Steiner Forest} and
$\{r\}\cup\{t^{(i)}:t\in T_i,\ i\le k\}$ for \prob{Vertex-Disjoint Steiner
Trees}. There are at most $k+n/2$ clauses of width at least three.

\emph{From forests to trees.} Let $Y_1,\dots,Y_j$ be a feasible $j$-forest
with $j\le k$ (for disjoint trees, $j=k$). Place $Y_i$ in copy $i$ and add
$r$, the ports $p_1,\dots,p_j$, the edges $rp_i$, and one edge from $p_i$ to a
vertex of $Y_i$. The result is a tree in $G_k$ of the same cost, since each
used port contributes $-M+M=0$. It satisfies (i) because the $Y_i$ are
disjoint, (ii) because they are nonempty, (iii) because each pair lies in a
single $Y_i$, and (iv) because $u_C$ lies in a demand pair. It contains the
terminals.

\emph{From trees to forests.} Let $Y$ be a feasible tree in $G_k$. Let $Y_i$
be the subgraph of $Y$ induced by the vertices of copy $i$, and let $a_i$ be
the number of edges of $Y$ between $p_i$ and copy $i$. Removing $r$ separates
the copies, and copy $i$ is joined to $r$ only through $p_i$. Hence, if
$p_i\notin Y$, then $Y_i$ is empty, and if $p_i\in Y$, then
$a_i$ is at least the number of trees of $Y_i$, which is at least one by (ii).
The cost of $Y$ is
$\sum_i\bigl(w(E(Y_i))+c(V(Y_i))\bigr)+M\sum_{i:\,p_i\in Y}(a_i-1)$. If
some $Y_i$ has two or more trees, this is at least $M$. Otherwise, by (i), the
nonempty $Y_i$ are disjoint trees of $G$ (after dropping the superscripts)
of total cost at most that of $Y$. They form a feasible solution: for
disjoint trees, $T_i\subseteq V(Y_i)$; for \prob{Steiner Forest}, if
$\{s,t\}\in D$ lies in the component $C$, then $u_C^{(i)}\in Y$ for some $i$
by (iv), and (iii), applied along a path from $u_C$ to $s$ and $t$ in
$(V,D)$, puts $s^{(i)}$ and $t^{(i)}$ in the tree $Y_i$.

So a feasible solution exists if and only if the optimum on $G_k$ is below
$M$, and then the two optima coincide and an optimal solution is read off
from an optimal tree of $G_k$. Solve $G_k$ with Theorem~\ref{thm:ctp}. It has
$n'=1+k+kn+n$ vertices, with $2n\le n'\le3n^2$; the isolated vertices ensure
that the costs, of length at most $n^{1-\delta}+2\log n+2$, have length at most
$n'^{1-\delta/2}$ for large $n$, and we apply Theorem~\ref{thm:ctp} with $\delta/2$. Since $m_3\le k+n/2\le2n$, $\log n'\ge\log n$ and
$\log\log n'=O(\log\log n)$, Theorem~\ref{thm:ctp} gives the bound.
\end{proof}

The cover is applied to $G_k$ rather than to $G$, so a single host of $G_k$
may restrict to different subgraphs of $G$ in different copies. This is what
the $k$ trees need, since each must lie in a host for its own vertex set.

With $t$ terminals, \prob{Steiner Forest} can be solved in time
$3^t\poly(n)$ by computing optimal Steiner trees for all sets of
terminals~\cite{DreyfusWagner71} and combining them over partitions of the
terminals; with $k$ nets, assigning every vertex to a net or to none takes
$(k+1)^n\poly(n)$ time. Both are exponential in $n$ for $t=\Theta(n)$,
already with two nets. For \prob{Vertex-Disjoint Steiner Trees}, assigning every vertex to
one of the trees or to none takes $(k+1)^n\poly(n)$ time. The decision problem
\prob{$k$-Disjoint Connected Subgraphs} is solvable in time $O^*(1.7804^n)$
for $k=2$~\cite{TelleVillanger13}, $O^*(1.88^n)$ for $k=3$~\cite{AFLST20}, and
$O(3^nkm)$ in general~\cite{KMPSL22}, where an algorithm in time $(3-\varepsilon)^n$ is asked
for; we know of no algorithm for the version with edge costs. For
\prob{Min-Sum Vertex-Disjoint Paths}, Bj\"orklund and
Husfeldt~\cite{BjorklundHusfeldt19} gave a randomized polynomial-time
algorithm for two pairs on unweighted graphs, which extends to
polynomially bounded positive integer lengths, and no polynomial-time
algorithm is known for any fixed number $k\ge3$ of pairs, even on planar
graphs~\cite{PSW25}.
Theorem~\ref{thm:forests} solves it deterministically for every fixed $k$
and costs of up to $n^{1-\delta}$ bits, in time subexponential in $n$.

\subsection{Vertex-weighted problems}\label{sec:vertex-weighted}

When all costs sit on vertices there is nothing to sparsify:
Theorem~\ref{thm:ps-restated} applies to the input graph itself, with
$N=n$. This gives deterministic polynomial-space algorithms on graphs of
any density, at the faster rate
\[
\tau_{\mathrm{vw}}(n,b)=2^{O\left(n(\log\log n)^3/\sqrt{\log(2+n/(b+\log n))}\right)},
\]
for vertex costs of length $b\le n/(\log n)^{901}$, for which the hypothesis
of Theorem~\ref{thm:ps-restated} holds when $n$ is large.

\begin{corollary}\label{cor:vw}
The following problems can be solved deterministically in polynomial space
and time $\tau_{\mathrm{vw}}(n,b)$ on $n$-vertex graphs with vertex costs
of length $b$: \prob{Node-Weighted Steiner Tree}; \prob{Connected
Dominating Set}; \prob{Connected $r$-Dominating Set} for every $r\ge2$;
\prob{Weakly Connected Dominating Set}; \prob{Connected Vertex Cover};
\prob{Maximum-Weight Connected Subgraph} with costs of either sign;
\prob{Group Steiner Tree} with $\ell=O(n)$ groups, which includes
\prob{Tropical Connected Set}; and \prob{Colorful Graph Motif}. Any number
of conflicts between pairs of vertices may be added to each of them. With
unit costs, this includes \prob{Steiner Tree} minimizing the number of
vertices, and \prob{Maximum Leaf Spanning Tree}.
\end{corollary}

Here a set $S$ is \emph{$r$-dominating} if every vertex is at distance at
most $r$ from $S$. A dominating set $S$ is \emph{weakly connected} if the
graph on $V$ formed by the edges with at least one endpoint in $S$ is
connected. In \prob{Tropical Connected Set}, the vertices are colored and we
seek a smallest connected set containing every color~\cite{CCKLL17}. In
\prob{Colorful Graph Motif}, the vertices are colored and we are given a set
$\mathcal M$ of colors; we seek a connected set containing exactly one vertex
of each color in $\mathcal M$ and no other vertex.

\begin{proof}
Each problem asks for a set $A$ with $H[A]$ connected, for a graph $H$ on
the $n$ vertices of $G$, containing a terminal set or a root, and satisfying
a CNF formula. Unrooted problems try every root. For most problems $H=G$, and
the formula has domination clauses $\bigvee_{u\in N[v]}x_u$ or
$\bigvee_{u:\,\mathrm{dist}(u,v)\le r}x_u$ ($m_3\le n$), edge clauses of width
two ($m_3=0$), no clauses, or one clause per group ($m_3\le\ell$; the color
classes for \prob{Tropical Connected Set}). For \prob{Colorful Graph Motif},
the formula has the unit clauses $\neg x_v$ for the vertices whose color is not
in $\mathcal M$, and, for each color in $\mathcal M$, the clause requiring
some vertex of that color and the clauses $\neg x_u\vee\neg x_v$ for distinct
vertices of that color; so $m_3\le|\mathcal M|\le n$. Conflicts are
clauses of width two. For \prob{Maximum Leaf Spanning Tree}, a connected graph
with $n\ge3$ vertices has a spanning tree with $n-k$ leaves if and only if it
has a connected dominating set of size $k$~\cite{DouglasMaxLeaf92}.

For \prob{Weakly Connected Dominating Set}, let $H$ be the graph on $V$ in
which $u\ne v$ are adjacent if they are adjacent in $G$ or have a common
neighbour in $G$, and use the domination clauses of $G$. We claim that a
dominating set $S$ is weakly connected if and only if $H[S]$ is connected.
Let $G_S$ be the graph formed by the edges of $G$ with an endpoint in $S$. If
$u,v\in S$ are adjacent in $H$, they are joined in $G_S$ by an edge or by a
path $u\,x\,v$ whose two edges meet $S$; every vertex outside $S$ has a
neighbour in $S$ and hence an edge of $G_S$ to it. So $G_S$ is connected if
$H[S]$ is. Conversely, along a path of $G_S$ between two vertices of $S$, no
two consecutive vertices lie outside $S$, since their edge would not meet
$S$. Hence consecutive vertices of $S$ on the path are adjacent in $H$, and
$H[S]$ is connected if $G_S$ is.
\end{proof}

For \prob{Node-Weighted Steiner Tree} and \prob{Maximum-Weight Connected
Subgraph}, the counting solver is faster when costs are short.

\begin{corollary}\label{cor:vw-ct}
\prob{Node-Weighted Steiner Tree}, and \prob{Maximum-Weight Connected
Subgraph} with weights of either sign, can be solved deterministically in time
$\tau_{\mathrm{ct}}(n)$ for vertex costs of length $n^{1-\delta}$.
\end{corollary}

\begin{proof}
For \prob{Node-Weighted Steiner Tree}, apply part~(1) of
Theorem~\ref{thm:steiner} with $w\equiv0$. For \prob{Maximum-Weight
Connected Subgraph} with weights $p:V\to\Z$, $|p(v)|<2^b$, take
$w\equiv0$, $R=\emptyset$, profits $\pi(v)=p(v)+2^b\in\{1,\dots,2^{b+1}\}$, and
$\Psi(x,s,y)=2^bs-y$, which equals $-p(S)$ for a tree with vertex set $S$
and does not depend on $x$. Theorem~\ref{thm:spt} applies with $\delta/2$ in place of
$\delta$, since $\log(2^{b+1}+1)\le n^{1-\delta/2}$ for $b\le n^{1-\delta}$ and large $n$.
\end{proof}

For unit or polynomially bounded costs, randomized algorithms with running
times subexponential in $n$ for several of these problems follow from
counting frameworks developed after~\cite{Ant26,Ope26}: unweighted
\prob{Steiner Tree}, \prob{Connected Dominating Set} and
\prob{Connected Vertex Cover}~\cite{KPSXZ27}, and \prob{Connected
Dominating Set} with polynomially bounded vertex costs, through the
monomial-weighted counting of~\cite{PrincipalIdeal26}. Their
connectivity tests are randomized, through isolation and parity. The
algorithms of Corollary~\ref{cor:vw} are deterministic, use polynomial space,
and allow costs of length up to $n/(\log n)^{C}$. Without the new
satisfiability algorithms, the best deterministic bounds are exponential:
$O(1.7361^n)$ for \prob{Connected Dominating Set}, also with polynomially
bounded vertex costs~\cite{Gaspers26}, $O(1.6444^n)$ (randomized) for
weighted \prob{Connected Vertex Cover}~\cite{Gaspers26}, and $O(1.7361^n)$
for \prob{Connected $r$-Dominating Set} and \prob{Weakly Connected
Dominating Set}~\cite[Theorems~12.2 and~12.4]{Gaspers26}. \prob{Tropical
Connected Set} is solvable in time $O^*(1.5359^n)$~\cite{CCKLL17}, and
\prob{Colorful Graph Motif} in randomized time
$O^*(2^{n/2})$~\cite[Section~11.4]{Gaspers26}. For \prob{Node-Weighted
Steiner Tree} with $k$ terminals, the Dreyfus--Wagner recursion extends to
vertex costs and runs in time $3^k\poly(n)$; combined with the enumeration of
the $2^{n-k}$ sets of non-terminals, this gives $O(1.53^n)$. For
\prob{Maximum-Weight Connected Subgraph} we know of nothing faster than
$2^n\poly(n)$ in the worst case.

\subsection{Induced forests and induced cycles}\label{sec:app-induced}

Theorem~\ref{thm:tame} applies to every vertex set that induces a sparse
subgraph, not only to vertex sets of trees in a host. Together with the
polynomial-space solver, it gives algorithms for problems that ask for a set
$S$ such that $G[S]$ is a forest or a cycle. Here all edges of $G[S]$ count,
so no cover is needed; the enumeration alone makes the instance sparse.

\begin{definition}[Clause-constrained induced forest problem]\label{def:cif}
An instance consists of a graph $G=(V,E)$, vertex costs $c:V\to\Z$ of length
$b$, and a CNF formula $\Phi$ over $\{x_v:v\in V\}$ with $m_3$ clauses of
width at least three. We seek $S\subseteq V$ minimizing $c(S)$ subject to
$G[S]$ being a forest and $\Phi(\mathbf 1_S)=1$. In the \emph{co-connected}
version, $V\setminus S$ must in addition be nonempty and induce a connected
subgraph.
\end{definition}

\begin{theorem}\label{thm:cif}
Both versions of the clause-constrained induced forest problem with
$b\le n^{1-\delta}$ and $m_3\le n^{O(1)}$ can be solved by a deterministic
algorithm in polynomial space and time
\[
\poly(|I|)\cdot2^{\,O\left(n(\log\log n)^{5/3}/(\log n)^{1/6}\;+\;m_3(\log\log n)^3/\sqrt{\log n}\right)}.
\]
\end{theorem}

\begin{proof}
For $n$ below a constant, enumerate all sets. Let
$t=\lceil(\log n)^{1/6}(\log\log n)^{-2/3}\rceil$, $d=t^2$ and
$h=g=\lfloor2n/t\rfloor$; then $\eta=4\log(et)/t\le1$ for large $n$. If $G[S]$ is
a forest, then fewer than $2|S|/t$ vertices have degree greater than $t$ in
$G[S]$, and they span a forest, so $S$ is $(h,g)$-tame in $G$. Run the
enumeration of Theorem~\ref{thm:tame} on $H_0=G$. It lists
$2^{2\eta n}(d/t)^h=2^{O(n\log t/t)}$ sets $U$, one of which contains an
optimal $S$, and each $H=G[U]$ has at most $dn+g\le2t^2n$ edges. Since $H$ is
an induced subgraph, $H[S]=G[S]$ for $S\subseteq U$.

For each $U$, substitute $x_v=0$ for $v\notin U$ in $\Phi$, and skip $U$ if
a clause becomes empty. Put $M=1+2\sum_v|c(v)|$. The graph $\Gamma_U$ has a
root $r$, the vertices of $U$, a vertex $z_e$ for every edge $e$ of $H$,
adjacent to both endpoints of $e$, and a vertex $y_v$ adjacent to $r$ and $v$
for every $v\in U$. Its costs are $c(v)-M$ on $v\in U$, $M$ on every $z_e$
and $y_v$, and $0$ on $r$. Its formula is the substituted $\Phi$ together
with $\neg x_{z_e}\vee x_u$, $\neg x_{z_e}\vee x_v$ and
$x_{z_e}\vee\neg x_u\vee\neg x_v$ for every edge $e=uv$ of $H$, and its
terminal set is $\{r\}$.

Let $A$ be a feasible set for Theorem~\ref{thm:ps-restated} on $\Gamma_U$
and put $S=A\cap U$. The clauses force $z_e\in A$ exactly for the edges $e$
of $H[S]$, so the vertices of $S$ and these $z_e$ form one component for each
component of $H[S]$, and each component reaches $r$ only through some
$y_v$. Hence $A$ contains at least $\kappa(S)$ vertices $y_v$, where
$\kappa(S)$ is the number of components of $H[S]$, and
\[
c(A)\ \ge\ c(S)+M\bigl(|E(H[S])|+\kappa(S)-|S|\bigr).
\]
The bracket is the number of independent cycles of $H[S]$: it is nonnegative
and vanishes if and only if $H[S]$ is a forest. Equality holds for
$A=\{r\}\cup S\cup\{z_e:e\in E(H[S])\}\cup Y$ with one vertex of $Y$ for
each component, and this $A$ is feasible whenever $S\subseteq U$ satisfies
$\Phi$. A forest has value at most $\sum_v|c(v)|$, and any other set has value
at least $M-\sum_v|c(v)|$, which is larger. So if some $S\subseteq U$
satisfying $\Phi$ induces a forest, then every optimal $A$ gives such an $S$
of minimum cost. The algorithm returns the best set $A\cap U$, over all $U$,
that induces a forest (and, in the co-connected version below, whose
complement is nonempty and induces a connected subgraph), and the set containing an optimal $S$ guarantees that
this is optimal.

For the co-connected version, add to $\Gamma_U$ a copy $v'$ of every $v\in V$,
with all edges $u'v'$ for $uv\in E$, cost $0$, and a vertex $y'_v$ of cost $M$
adjacent to $r$ and $v'$. Add the clauses $x_{v'}\vee x_v$ and
$\neg x_{v'}\vee\neg x_v$ for $v\in U$, the unit clause $x_{v'}$ for
$v\notin U$, and the clause $\bigvee_{v\in V}x_{v'}$. Then $A\cap V'$ is the
copy of $X=V\setminus S$, which is nonempty, and the argument above gives
$c(A)\ge c(S)+M\bigl(|E(H[S])|+\kappa(S)-|S|\bigr)+M\kappa'(X)$, where
$\kappa'(X)\ge1$ is the number of components of $G[X]$, with equality for a
suitable $A$. A feasible solution has value at most $M+\sum_v|c(v)|$, and
every other set has value at least $2M-\sum_v|c(v)|$, so the same
argument applies. The copy $V'$ may contain all edges of $G$: the solver of
Theorem~\ref{thm:ps-restated} depends on the number of vertices only.

\emph{Running time.} Add to $\Gamma_U$ $n$ isolated vertices of cost $0$ that occur in no
clause; a connected set containing the terminal never uses them, so the optimum is unchanged.
The graph $\Gamma_U$ then has $n\le N\le6n+2t^2n$ vertices, and
its formula has at most $2t^2n+m_3+1$ clauses of width at least three, so
$N^*=O(t^2n+m_3)$. Costs have length $b+O(\log n)\le2n^{1-\delta}\le N^{*\,1-\delta/2}$. As in the
proof of Theorem~\ref{thm:ctp}, the hypothesis of
Theorem~\ref{thm:ps-restated} holds for large $n$, and one call costs
$\poly(|I|)\cdot2^{O((t^2n+m_3)(\log\log n)^3/\sqrt{\log n})}$. With our
choice of $t$, both $n\log t/t$ and $t^2n(\log\log n)^3/\sqrt{\log n}$ are
$O(n(\log\log n)^{5/3}/(\log n)^{1/6})$. The enumeration and the solver both
run in polynomial space.
\end{proof}

We write $\tau_{\mathrm{if}}(n)=2^{O(n(\log\log n)^{5/3}/(\log n)^{1/6})}$.
In \prob{Weighted Feedback Vertex Set}, we seek a set $X$ of minimum weight
such that $G-X$ is a forest; in \prob{Independent Feedback Vertex Set}, $X$
must in addition be independent, and in \prob{Connected Feedback Vertex Set},
$G[X]$ must be connected.

\begin{corollary}\label{cor:fvs}
\prob{Weighted Feedback Vertex Set}, \prob{Independent Feedback Vertex Set}
and \prob{Connected Feedback Vertex Set}, with vertex weights of length
$n^{1-\delta}$, can be solved deterministically in polynomial space and time
$\tau_{\mathrm{if}}(n)$.
\end{corollary}

\begin{proof}
Take $S=V\setminus X$ and $c=-\mathrm{weight}$, so that minimizing $c(S)$
minimizes the weight of $X$. Independence of $X$ is the set of clauses
$x_u\vee x_v$ for $uv\in E$, of width two. Connectivity of $X$ is the
co-connected version; the case $X=\emptyset$, where $G$ is a forest, is checked
separately.
\end{proof}

For induced cycles, the hubs disappear: every vertex of a cycle has degree
two.

\begin{theorem}\label{thm:hole}
Given a graph with vertex weights $\omega:V\to\N$ of length $n^{1-\delta}$, an
induced cycle of maximum weight, in particular a longest induced cycle, can
be found deterministically in polynomial space and time
$\tau_{\mathrm{ps}}(n)$.
\end{theorem}

\begin{proof}
For $n$ below a constant, enumerate all sets. Take $t=2$, $h=g=0$ and
$d=\lceil(\log n)^{1/8}(\log\log n)^{-1/2}\rceil$, so that
$\eta=8\log(ed/2)/d\le1$ for large $n$. The vertex set $S$ of an induced cycle
has no vertex of degree greater than $2$ in $G[S]$, so it is $(0,0)$-tame.
Theorem~\ref{sp:main} with $h=0$ lists $(1+\eta)^n=2^{O(n\log d/d)}$ sets $U$
with empty $X_j$, so that every vertex has degree at most $d$ in $H=G[U]$, and
one of them contains $S$.

For each $U$ and each $\rho\in U$, let $\Gamma$ be the subdivision of $H$,
with $z_e$ adjacent to the endpoints of $e$. Put $M=1+\omega(V)$, give
$v\in U$ cost $M-\omega(v)$ and every $z_e$ cost $-M$, take the terminal set
$\{\rho\}$, and use the clauses $\neg x_{z_e}\vee x_u$ and
$\neg x_{z_e}\vee x_v$ for $e=uv$, and $\neg x_v\vee\neg x_a\vee\neg x_b\vee\neg x_c$
for every $v\in U$ and distinct $a,b,c\in N_H(v)$. For a feasible $A$, the set
$S=A\cap U$ induces a connected subgraph of $H$ of maximum degree at most
two, so $H[S]$ is a path or a cycle, and $c(A)\ge M(|S|-|E(H[S])|)-\omega(S)$,
with equality when $A$ contains $z_e$ for all $e\in E(H[S])$. This is
$-\omega(S)\le0$ if $H[S]$ is a cycle and at least $M-\omega(V)>0$ if it is a
path. Hence, if $H$ has an induced cycle through $\rho$, an optimal $A$ gives
one of maximum weight. Over all $U$ and $\rho$, this finds a maximum-weight
induced cycle of $G$, since induced cycles of $H$ are induced cycles of $G$.

Add to $\Gamma$ $n$ isolated vertices of cost $0$ that occur in no clause, which does not change
the optimum, as feasible sets are connected and contain $\rho$. Then $\Gamma$ has between $n$
and $2n+dn/2$ vertices and the formula has at most
$nd^3$ clauses of width four, so $N^*=O(nd^3)$, and one call costs
$\poly(|I|)\cdot2^{O(nd^3(\log\log n)^3/\sqrt{\log n})}$. With our choice of
$d$, both $n\log d/d$ and $nd^3(\log\log n)^3/\sqrt{\log n}$ are
$O(n(\log\log n)^{3/2}/(\log n)^{1/8})$.
\end{proof}

For comparison, previous algorithms for \prob{Weighted Feedback Vertex Set}
with large weights and for the longest induced cycle are exponential in $n$;
enumerating potential maximal cliques solves both in time
$O(1.7347^n)$~\cite{FTV15}.
\prob{Independent Feedback Vertex Set} is solvable in time
$O^*(1.5981^n)$~\cite{AGSS16}, and Kundu et al.~\cite{KPSXZ27} name it as a
natural next target for their methods. \prob{Connected Feedback Vertex Set} is
solvable in randomized time $O^*(1.8^n)$, also with polynomially bounded
weights~\cite[Theorems~11.8 and~11.17]{Gaspers26}. For unweighted
\prob{Feedback Vertex Set}, subexponential algorithms are
known~\cite{WuWang26,KPSXZ27}; Wu and Wang~\cite{WuWang26} count the
feedback vertex sets of every size, and also count induced paths and trees.

\subsection{Further consequences of the counting solver}\label{sec:app-remarks}

The proof of Theorem~\ref{thm:spt} computes, on every host, the number of
trees for every combination of size, cost and profit. Three consequences
follow at no extra cost.

\paragraph{All sizes at once.} One run gives the optimal value of
\prob{$k$-MST} for every $k=1,\dots,n$ simultaneously, in time
$\tau_{\mathrm{ct}}(n)$.

\paragraph{Ratio objectives.} The proofs of Lemma~\ref{lem:vd} and
Theorem~\ref{thm:spt} only compare values of $\Psi$, so both hold verbatim
for $\Psi$ with rational values. For instance,
the \prob{Fractional Prize-Collecting Steiner Tree}
problem~\cite{KLMPW03}, which maximizes $\pi(V(Y))/(c_0+w(E(Y)))$ over trees
containing a root, for a constant $c_0>0$, takes $\Psi(x,s,y)=-y/(c_0+x)$,
which is nondecreasing in $x$ because $y\ge0$.

\paragraph{Several profits.} Profits $\pi_1,\pi_2:V\to\{0,\dots,P\}$ can be
packed into $\pi=\pi_1+(nP+1)\pi_2$, from whose total $y$ the totals
$y_1=y\bmod(nP+1)$ and $y_2=\lfloor y/(nP+1)\rfloor$ are recovered. So
$\Psi$ may depend on the cost, the size and any constant number of profits,
as long as the packed profits satisfy the length condition of
Theorem~\ref{thm:spt}. This gives, for example, minimum-cost trees under
several quota or budget constraints at once.

\subsection{Faster clique algorithms}\label{sec:app-general}

Every result of this section uses the clique algorithm of~\cite{Ant26} only through
Theorems~\ref{thm:ctp}, \ref{thm:spt}, \ref{thm:ps-restated}, \ref{thm:cif}
and~\ref{thm:hole}, and these use it only through Hypotheses~\ref{hyp:time}
and~\ref{hyp:space}. So every result holds for an arbitrary clique algorithm, with the
savings factor in place of $1/\sqrt{\log n}$. Put $\delta'=\delta/2$,
\[
e=\bar e_{\delta'}(n),\qquad\Lambda_e=\log(2/e)+\log\log n,\qquad\gamma=\gamma_{\delta'},\qquad
\gamma'=\gamma_{\delta'}/40,
\]
with the notation of Section~\ref{sec:ant}.

\begin{theorem}[Reduction to clique contraction]\label{thm:general-apps}
Assume Hypothesis~\ref{hyp:time} and let $0<\delta<1$. With costs, penalties and profits of
length $n^{1-\delta}$, the following problems can be solved deterministically within the stated
times, up to polynomial factors and with constants depending only on $\delta$, on the
constants of the hypothesis, and on $k$ where it occurs.
\begin{enumerate}[label=(\arabic*)]
\item In time $2^{O(e\,n\log(2/e)+n^{1-\gamma}\log n)}$: \prob{Steiner Tree} with edge and
  vertex costs, \prob{Prize-Collecting Steiner Tree} and \prob{Net Worth},
  \prob{$k$-MST}, \prob{Quota Tree} and \prob{Budget Prize-Collecting Tree}
  (Corollaries~\ref{cor:pcst} and~\ref{cor:kmst}), \prob{Node-Weighted Steiner Tree} and
  \prob{Maximum-Weight Connected Subgraph} (Corollary~\ref{cor:vw-ct}), and the problems of
  Section~\ref{sec:app-remarks}.
\item In time $2^{O(e^{1/4}n\Lambda_e^3+n^{1-\gamma'/5})}$: the problems of
  Corollaries~\ref{cor:clauses} and~\ref{cor:clauses2} and Theorem~\ref{thm:forests}, among
  them \prob{Group Steiner Tree} with $\ell=O(n)$ groups, \prob{Steiner Forest} with $k=O(1)$
  nets and \prob{Min-Sum Vertex-Disjoint Paths} with $k=O(1)$ pairs, and the problem of
  Theorem~\ref{thm:hole}.
\item In time $2^{O(e\,n\Lambda_e^3+n^{1-\gamma'})}$: the vertex-weighted problems of
  Corollary~\ref{cor:vw}.
\item In time $2^{O(e^{1/3}n\Lambda_e^3+n^{1-\gamma'/4})}$: the problems of
  Theorem~\ref{thm:cif} with $m_3=O(n)$ and of Corollary~\ref{cor:fvs}.
\end{enumerate}
If Hypothesis~\ref{hyp:space} holds, the algorithms for~(2)--(4) also run in polynomial space;
this needs only Hypothesis~\ref{hyp:space}, with $e$ and $\gamma$ defined from its sequences.
The second term in each bound does not depend on the clique algorithm; it is the cost of the
reductions themselves.
\end{theorem}

\begin{proof}
In each case we repeat the proof of the result listed, with the general theorem in place of the
concrete one, applied with $\delta'$ in place of $\delta$ (which is how the proofs above handle
the extra $O(\log n)$ bits). The input to the solver always has $N^*\ge n$ (in the proofs of
Theorems~\ref{thm:cif} and~\ref{thm:hole} because of the padding vertices added there) and, as
$\bar e_{\delta'}$ is nonincreasing, savings factor at most $e$. For $\alpha\in\{1,1/3,1/4\}$ the
function $x\mapsto x^\alpha(\log(2/x)+c)^3$ increases on $(0,1]$ whenever $c\ge12/\ln2$, which holds
for $c=\log\log n$ and large $n$; with $\log\log N^*\le\log\log n+O(1)$ this lets us compare the
bounds for inputs of size $N^*=O(n)$ with those stated.

(1) The listed results follow from Theorem~\ref{thm:spt}, whose general form gives the bound.

(2) The results listed are derived from Theorem~\ref{thm:ctp} with $m_3=O(n)$ (for
Theorem~\ref{thm:forests} on a graph with $O(n)$ vertices, for fixed $k$), so
Theorem~\ref{thm:ctp-general} gives the bound, as $e\le e^{1/4}$. For Theorem~\ref{thm:hole},
take $d=\max\{d_0,\min\{\lceil\tilde e^{-1/4}\rceil,\lceil n^{\gamma'/4}\rceil\}\}$ for a
suitable constant $d_0$ and a computed $\tilde e\in[e,2e]$, in place of the value used there,
and Theorem~\ref{ps:general} in place of Theorem~\ref{thm:ps-restated}. There are
$2^{O(n\log d/d)}$ sets $U$, and one call has $N^*=O(nd^3)$ and costs
$2^{O(e\,nd^3\Lambda_e^3+(nd^3)^{1-\gamma'})}$. As in the proof of
Theorem~\ref{thm:ctp-general}, this gives the bound.

(3) Corollary~\ref{cor:vw} applies Theorem~\ref{thm:ps-restated} to a graph with $O(n)$
vertices and $m_3=O(n)$; Theorem~\ref{ps:general} gives the bound.

(4) In the proof of Theorem~\ref{thm:cif}, take
$t=\max\{t_0,\min\{\lceil\tilde e^{-1/3}\rceil,\lceil n^{\gamma'/3}\rceil\}\}$ for a suitable
constant $t_0$, with $d=t^2$ and $h=g=\lfloor2n/t\rfloor$ as there, and
Theorem~\ref{ps:general} in place of Theorem~\ref{thm:ps-restated}. There are
$2^{O(n\log t/t)}$ sets $U$, and one call has $N^*=O(t^2n)$ and costs
$2^{O(e\,t^2n\Lambda_e^3+(t^2n)^{1-\gamma'})}$. If $t=\lceil\tilde e^{-1/3}\rceil$, then
$et^2=O(e^{1/3})$ and $n\log t/t=O(e^{1/3}n\log(2/e))$. If $t=\lceil n^{\gamma'/3}\rceil$, then
$e\le2n^{-\gamma'}$, and all terms are $O(n^{1-\gamma'/3}\log^4n)\le n^{1-\gamma'/4}$ for large
$n$. Corollary~\ref{cor:fvs} is derived from Theorem~\ref{thm:cif} with $m_3=O(n)$.

Under Hypothesis~\ref{hyp:space}, Theorems~\ref{thm:ctp-general} and~\ref{ps:general} give
polynomial space, and the enumerations of hosts and of the sets $U$ use polynomial space, as
in the proofs above.
\end{proof}

With the algorithm of~\cite{Ant26}, $e=O_\delta((\log n)^{-1/2})$, and
Theorem~\ref{thm:general-apps} gives the bounds of this section up to factors of
$(\log\log n)^{O(1)}$ in the exponent; the sharper factors stated earlier come from the
specific parameters of~\cite{Ant26}. For every known clique algorithm the first term in each
bound dominates. The analysis of these reductions does not give anything better than their second terms, for
any clique algorithm with the given clique sizes; for the size--profit problems this limit is
$2^{O(n^{1-\gamma}\log n)}$.

%% file: sections/counting.tex
% Counting subtrees by size, cost and profit
\providecommand{\ctcode}{\operatorname{code}}
\providecommand{\ctm}{\mathsf m}

\section{Counting subtrees by size, cost and profit}\label{sec:counting}

This section proves Theorem~\ref{thm:ct-restated}, the solver behind Theorem~\ref{thm:spt} and part~1 of Theorem~\ref{thm:main}. We restate it in the notation used throughout the section.

\begin{theorem}[Theorem~\ref{thm:ct-restated}, restated]\label{ct:main}
Assume Hypothesis~\ref{hyp:time}, and let $0<\delta<1$. Let $\theta_\delta$, $\gamma_\delta$ and
$\bar e_\delta$ be as in Section~\ref{sec:ant}, and write $\theta=\theta_\delta$ and
$e(n)=\bar e_\delta(n)$. There are a constant $C$, depending only on
$\delta$ and on the constants of the hypothesis, and a deterministic algorithm with the following
behaviour.
Its input is a simple undirected graph $G=(V,E)$ with $n\ge2$ vertices and $m$ edges, a nonempty
set $R\subseteq V$, edge costs $\gamma:E\to\{0,1,\dots,W\}$ and vertex profits
$\pi:V\to\{0,1,\dots,P\}$, where $\log\bigl((W+1)(P+1)\bigr)\le n^{1-\delta}$. A \emph{subtree} of $G$
is a connected acyclic subgraph $T$ with at least one edge. For $2\le s\le n$,
$0\le c\le(n-1)W$ and $0\le q\le nP$ let $N_{s,c,q}$ be the number of subtrees $T$ with
$R\subseteq V(T)$, $|V(T)|=s$, $\sum_{e\in E(T)}\gamma(e)=c$ and $\sum_{v\in V(T)}\pi(v)=q$. The
algorithm outputs all numbers $N_{s,c,q}$ within
\[
2^{C\,(e(n)\,n\log(2+m/n)\,+\,n^{1-\gamma_\delta}\log n)}
\]
bit operations, and its space is bounded by its time. With the clique algorithm
of~\cite{Ant26} (Fact~\ref{fact:ant-time}), this is $2^{C'n\log(2+m/n)/\sqrt{\log n}}$ for a
constant $C'$ depending only on $\delta$.
\end{theorem}

In this section $\gamma$ denotes edge costs, and $\gamma_\delta$ is the exponent of
Section~\ref{sec:ant}. The second term in the bound is the cost of the reduction itself; it
depends on the clique algorithm only through the growth exponent $C_{\rm g}$ of its clique sizes.

\paragraph{Approach.} We describe a subtree, rooted at a terminal $r$, by the parent of
each of its other vertices, and an unused vertex by the absence of a parent. This uses about
$\log$ of the degree bits per vertex, not one bit per edge, which is the source of the factor
$\log(2+m/n)$. A choice of parents is a functional digraph and may contain cycles; giving each
cycle the factor $1-\alpha(C)$ with $\alpha\equiv1$ removes them, and in-degree tables at the
vertices enforce the remaining tree conditions (Proposition~\ref{ct:steiner-sum}). Expanding the
cycle factors gives a signed sum over permutations, whose sign we compute block by block
(Lemma~\ref{ct:sign}) so that it splits across the nodes of the clique of~\cite{Ant26}. The
vertices are placed into groups, one per node, and the arcs between two groups are sent as
compressed subsets. Vertices of large in-degree are guessed, and the others are balanced
across the groups; the clique algorithm is extended to allow a separate budget at each node
(Theorem~\ref{ct:spread}). Finally, a Kronecker substitution packs the size, the edge cost and
the profit of a tree into the exponent of one integer weight, so that a single weighted sum
yields all the counts $N_{s,c,q}$.

\paragraph{Roadmap.} Section~\ref{ct:sec-external} quotes the
statements of the manuscript of Claude (Anthropic)~\cite{Ant26} that we use: its cost model,
the definition of the $(K,\lambda)$-clique (Definition~3), and, through Fact~\ref{fact:ant-time}, the fact that its clique
algorithm satisfies Hypothesis~\ref{hyp:time} (Theorem~D(b)). The latter is used only for the
last sentence of Theorem~\ref{ct:main}; everything else uses the clique algorithm only
through Hypothesis~\ref{hyp:time}. Section~\ref{ct:sec-clique} turns the clique algorithm into an algorithm for sums over
string families whose total length at each node is bounded, without any balance between the
nodes (Theorem~\ref{ct:spread}). Section~\ref{ct:sec-tools} collects elementary counting
and coding lemmas. Section~\ref{ct:sec-digraph} uses this to evaluate weighted sums
over functional digraphs with arbitrary in-degree weights at the rate
$e(n)\,n\log(2+m/n)$ (Theorem~\ref{ct:digraph}); cycles are cancelled by a signed
permutation expansion whose sign is computed block by block (Lemma~\ref{ct:sign}).
Section~\ref{ct:sec-steiner} specializes the sum to rooted subtrees and extracts the counts by
a Kronecker substitution. All logarithms are base $2$ and $\ln$ is natural. $[\cdot]$ is the
Iverson bracket, $[K]=\{1,\dots,K\}$, $\binom{[K]}2$ is the set of unordered pairs of $[K]$, and
the pair $\{u,v\}$ is written $uv$. For strings, $|s|$ is the length and $s\|s'$ the
concatenation. A \emph{digraph} has no loops and no parallel arcs; antiparallel arcs are
allowed. $N^+(v)$ and $N^-(v)$ are the out- and in-neighbourhoods, $\deg(v)=|N^+(v)|+|N^-(v)|$,
and $d^+_F(v),d^-_F(v)$ are out- and in-degrees in an arc set $F$. The symbol $\bot$ means ``no
arc''. Time is measured in bit operations unless stated otherwise.

\subsection{Statements used from~\texorpdfstring{\cite{Ant26}}{[Ant26]}}\label{ct:sec-external}

\begin{fact}[Cost model; {\cite[\S3, Conventions]{Ant26}}]\label{ct:fact-cost}
``Time is counted in operations: operations on words, which need only be long enough to hold an
address, and table queries (Definition~3).''
\end{fact}

\begin{fact}[{\cite[Definition~3]{Ant26}}]\label{ct:fact-def3}
``Let $K\ge 2$ and $\lambda,B\ge 1$ be integers. The $(K,\lambda)$-clique with tables
$W_1,\dots,W_K$ is the following network on $[K]$. A setting $z_w$ of node $w$ is a
$(K-1)$-tuple of strings $z_w(w')\in\{0,1\}^\lambda$, one for each $w'\in[K]\setminus\{w\}$, and
$S_w=(\{0,1\}^\lambda)^{K-1}$ is the set of all such tuples. [\dots] The $W_w:S_w\to\Z$ are
arbitrary functions with $|W_w|<2^B$. [\dots] The tables are not written out: an algorithm
queries them by naming $w$ and $z_w\in S_w$, and receives $W_w(z_w)$ at the cost of one
operation. The pairs $\{w,w'\}$ of distinct nodes are the edges of the clique, and $z_w(w')$
and $z_{w'}(w)$ are the two copies of the string on the edge $\{w,w'\}$, held at $w$ and at
$w'$; the factor $\Psi_{w,w'}$ of the edge checks that they agree. So only the terms in which the
two copies on every edge agree contribute, and the value is the sum, over all choices of one
string in $\{0,1\}^\lambda$ per edge, of $\prod_{w\in[K]}W_w$ evaluated at the strings on the
edges at $w$.''
\end{fact}

\paragraph{Operations and bit operations.} In the cost model of Fact~\ref{ct:fact-cost},
arithmetic on integers longer than a word is carried out word by word, and each word operation
is counted. If the clique algorithm performs $T\le2^{\poly(n)}$ operations, it touches at most
$T$ memory cells, so its addresses, and hence its words, have $O(\log T)=\poly(n)$ bits, and
each operation costs $\poly(n)$ bit operations. Our own procedures (answering queries,
branching, set-up) are counted directly in bit operations. So $T$ operations of the clique
algorithm together with $T'$ bit operations of our own cost $T\poly(n)+T'$ bit operations.

\begin{fact}[Cayley's formula~\cite{Cayley1889}]\label{ct:fact-cayley}
For $k\ge1$, the number of trees with vertex set a given $k$-element set is $k^{k-2}$.
\end{fact}

\begin{fact}[Combinatorial number system~\cite{Knuth4A}]\label{ct:fact-colex}
Let $0\le k\le c$ be integers. The map sending a $k$-subset $\{a_1<\dots<a_k\}$ of
$\{0,\dots,c-1\}$ to $\sum_{t=1}^k\binom{a_t}{t}$ is a bijection onto
$\{0,\dots,\binom ck-1\}$; it is the rank in colexicographic order. It and its inverse (by the
greedy choice of $a_k,a_{k-1},\dots$) are computable in $\poly(c)$ bit operations.
\end{fact}

\begin{fact}[Log-sum inequality~\cite{CoverThomas06}]\label{ct:fact-logsum}
For reals $a_1,\dots,a_r>0$ and $b_1,\dots,b_r>0$,
$\sum_ja_j\log(a_j/b_j)\ge\bigl(\sum_ja_j\bigr)\log\bigl(\sum_ja_j/\sum_jb_j\bigr)$.
\end{fact}

\subsection{The clique with per-node budgets}\label{ct:sec-clique}

\begin{lemma}[Clique bound]\label{ct:clique}
Assume Hypothesis~\ref{hyp:time}. Let $\ell\ge0$ and $\lambda,B\ge1$, and suppose each query
$W_w(z_w)$ is answered by a procedure taking at most $\tau$ operations. Then the value of the
$(K_\ell,\lambda)$-clique is computed deterministically within
\[
2^{e_\ell K_\ell^2\lambda}\,(K_\ell(\lambda+B))^{C_0K_\ell^2}\,(\tau+1)
\]
operations.
\end{lemma}
\begin{proof}
Run the algorithm of Hypothesis~\ref{hyp:time}, answering each query by the procedure. A
query counts one operation there and is replaced by at most $\tau$ operations.
\end{proof}

\begin{lemma}[Choice of $K$]\label{ct:K}
Let $0<\theta\le1/18$, let $n\ge K_0^{1/\theta}$, and let $\ell$ be the largest index with
$K_\ell\le n^\theta$. Then $n^{\theta/C_{\rm g}}<K_\ell\le n^\theta$.
\end{lemma}
\begin{proof}
The index $\ell$ exists since $K_0\le n^\theta$ and $K_\ell\to\infty$. By maximality
$K_{\ell+1}>n^\theta$, and $K_{\ell+1}\le K_\ell^{C_{\rm g}}$ by Hypothesis~\ref{hyp:time}. So
$K_\ell>n^{\theta/C_{\rm g}}$. Computing $K_0,\dots,K_{\ell+1}$ to find $\ell$ takes time
$\poly(n)$, since $\ell<K_\ell\le n^\theta$ and $K_{\ell+1}\le n^{\theta C_{\rm g}}$.
\end{proof}

\begin{definition}[Budgeted value]\label{ct:budget}
Let $K\ge3$ and $\beta\ge1$ be integers. A \emph{string family} is
$\mathbf s=(s_P)_{P\in\binom{[K]}2}$ with $s_P\in\{0,1\}^*$. Its \emph{load} at $u\in[K]$ is
$\sum_{v\ne u}|s_{uv}|$, and $\Omega_\beta$ is the finite set of string families whose load is
at most $\beta$ at every node. The \emph{view} of $u$ is
$\mathbf s_u=(s_{uv})_{v\in[K]\setminus\{u\}}$. Given functions $F_u$ from views of load at most
$\beta$ to $\Z$, the \emph{budgeted value} is
\[
V=\sum_{\mathbf s\in\Omega_\beta}\ \prod_{u\in[K]}F_u(\mathbf s_u).
\]
\end{definition}

The point of the next theorem is that the loads may be very unequal across edges: a node may
put its whole budget $\beta$ on one edge. Each string is therefore cut into $K$ pieces, and each
piece is routed through a third node, so that every clique edge carries only about $2\beta/K$
bits of payload.

\begin{theorem}[Two-hop spreading]\label{ct:spread}
Assume Hypothesis~\ref{hyp:time}. Let $\ell\ge0$ with $K=K_\ell\ge3$, and $\beta,B\ge1$. Let $F_1,\dots,F_K$ satisfy $|F_u|<2^B$, and let
each value $F_u(\mathbf s_u)$ be computable in at most $\tau$ operations. Put
$a=\lceil\log(\beta+1)\rceil$ and
\[
\lambda=a\binom K2+2\lceil\beta/K\rceil+2K .
\]
Then $V$ is computed deterministically within
\[
2^{e_\ell K^2\lambda}\,(K(\lambda+B))^{C_0K^2}\,(\tau+c_1K^2\lambda+1)
\]
operations, for an absolute constant $c_1$, and
\begin{equation}\label{ct:eq-lambda}
K^2\lambda\le 2K\beta+\tfrac12K^4\log(2\beta+2)+4K^3.
\end{equation}
\end{theorem}
\begin{proof}
\emph{Bound~\eqref{ct:eq-lambda}.} $K^2a\binom K2\le K^4a/2$ and $a\le\log(2\beta+2)$;
$K^2\cdot2\lceil\beta/K\rceil\le2K\beta+2K^2$; and $2K^2+2K^3\le4K^3$.

\emph{Encoding.} Fix $\mathbf s\in\Omega_\beta$. Its \emph{header} $\eta(\mathbf s)$ is the list
$(b_P)_P$ of the lengths $b_P=|s_P|\le\beta$, in a fixed order of pairs, each written in $a$
bits; so $|\eta|=a\binom K2$. For a pair $P$ put $q_P=\lceil b_P/K\rceil$, let $\bar s_P$ be
$s_P$ followed by $Kq_P-b_P$ zeros, and cut $\bar s_P$ into $K$ consecutive \emph{pieces}
$s_P^{(1)},\dots,s_P^{(K)}$ of length $q_P$. For an edge $uv$ with $u<v$, its \emph{payload} is
the concatenation of
\begin{itemize}
\item for each $w\in[K]\setminus\{u,v\}$, in order: $s_{uw}^{(v)}$ then $s_{vw}^{(u)}$;
\item then $s_{uv}^{(u)}$ and $s_{uv}^{(v)}$.
\end{itemize}
Thus a piece $s_{ij}^{(h)}$ with $h\notin\{i,j\}$ appears on the two edges $ih$ and $jh$, and the
pieces $s_{ij}^{(i)},s_{ij}^{(j)}$ appear on the edge $ij$. Since $q_P\le b_P/K+1$ and the loads
at $u$ and $v$ are at most $\beta$, the payload of $uv$ has length
\[
\sum_{w\ne u}q_{uw}+\sum_{w\ne v}q_{vw}\le2\Big(\frac\beta K+K-1\Big)\le2\lceil\beta/K\rceil+2K-2 .
\]
The string $z_{uv}(\mathbf s)\in\{0,1\}^\lambda$ is $\eta(\mathbf s)\|\text{payload}$ followed by
zeros up to length $\lambda$. This assigns one $\lambda$-bit string to each edge of the clique.

\emph{Tables.} Given a setting $z_x$ of node $x$, compute $W_x(z_x)$ as follows; if any check
fails, $W_x(z_x)=0$.
\begin{enumerate}[label=(C\arabic*)]
\item The first $a\binom K2$ bits of all $z_x(y)$ are equal; read as a list $(b_P)$, every
$b_P\le\beta$, and every node $u\in[K]$ satisfies $\sum_{v\ne u}b_{uv}\le\beta$.
\item With the layout determined by $(b_P)$, the bits of each $z_x(y)$ after header and payload
are zero.
\item For every pair $yz$ with $x\notin\{y,z\}$, the piece $s_{yz}^{(x)}$ read from $z_x(y)$
equals the piece $s_{yz}^{(x)}$ read from $z_x(z)$.
\item For every $y\ne x$, let $\bar s_{xy}$ be the concatenation over $h=1,\dots,K$ of the piece
$s_{xy}^{(h)}$, read from $z_x(h)$ if $h\notin\{x,y\}$ and from $z_x(y)$ if $h\in\{x,y\}$. Its
last $Kq_{xy}-b_{xy}$ bits are zero. Let $s_{xy}$ be its first $b_{xy}$ bits.
\end{enumerate}
If all checks pass, $W_x(z_x)=F_x((s_{xy})_{y\ne x})$. This view has load
$\sum_yb_{xy}\le\beta$ by (C1), so $F_x$ is defined on it. The checks read each of the $K-1$
strings a bounded number of times and compare $O(K^2)$ pieces, so a query takes at most
$\tau+c_1K^2\lambda$ operations, and $|W_x|<2^B$.

\emph{The clique value equals $V$.} By Fact~\ref{ct:fact-def3} the clique value is
$\sum_z\prod_xW_x(z_x)$ over all assignments $z$ of one $\lambda$-bit string per edge, with
$z_x(y)=z_{xy}$.

(i) For $\mathbf s\in\Omega_\beta$, the assignment $z(\mathbf s)$ passes all checks at every
node, and node $x$ reconstructs each $s_{xy}$ exactly: (C1) and (C2) hold by construction, in
(C3) both copies are the piece $s_{yz}^{(x)}$ of $\mathbf s$, and in (C4) every piece is read
from an edge on which it was placed. Hence $\prod_xW_x(z(\mathbf s)_x)=\prod_xF_x(\mathbf s_x)$.

(ii) Conversely, let $z$ pass all checks at every node. Since $K\ge3$, two disjoint edges $xy$
and $zw$ are both adjacent to the edge $xz$, so by (C1) all edges carry the same header
$(b_P)$, and it satisfies the load bound at every node. For a pair $xy$, node $x$ reconstructs
$\bar s_{xy}$ from the pieces on the edges $xh$ ($h\notin\{x,y\}$) and $xy$, and node $y$
reconstructs $\bar s_{yx}$ from the pieces on the edges $yh$ and $xy$. Pieces $x$ and $y$ are
read by both from the same string $z_{xy}$. For $h\notin\{x,y\}$, node $h$ checked in (C3) that
the piece $s_{xy}^{(h)}$ on $z_{hx}$ equals the one on $z_{hy}$. So $x$ and $y$ reconstruct the
same string; let $s_{xy}$ be its first $b_{xy}$ bits. Then $\mathbf s=(s_P)$ has $|s_P|=b_P$,
lies in $\Omega_\beta$, and $z=z(\mathbf s)$: every header is $\eta(\mathbf s)$, every payload
field is a piece of $\mathbf s$ by the same argument, the padding of each $\bar s_P$ is zero by
(C4), and the tails are zero by (C2).

By (i) and (ii), $\mathbf s\mapsto z(\mathbf s)$ is a bijection from $\Omega_\beta$ onto the
assignments passing all checks, and all other assignments contribute $0$. So the clique value
is $V$. Lemma~\ref{ct:clique} with query time $\tau+c_1K^2\lambda$ gives the bound.
\end{proof}

\subsection{Elementary tools}\label{ct:sec-tools}

\begin{lemma}[Subset codes]\label{ct:code}
Let $\Gamma$ be an ordered finite set with $c=|\Gamma|$. For $M\subseteq\Gamma$ with $|M|=k$,
let $\ctcode_\Gamma(M)$ be $k$ written in $\lceil\log(c+1)\rceil$ bits, followed by the
colexicographic rank of $M$ among the $k$-subsets of $\Gamma$, written in
$\lceil\log\binom ck\rceil$ bits. Then $\ctcode_\Gamma$ is injective; a string is in its image
if and only if its first field encodes some $k\le c$, it has total length
$\lceil\log(c+1)\rceil+\lceil\log\binom ck\rceil$, and its rank field is less than $\binom ck$;
encoding and decoding take $\poly(c)$ bit operations; and
\[
|\ctcode_\Gamma(M)|\le\log(c+1)+2+k\log(\mathrm ec/k)\qquad(\text{with }k\log(\mathrm ec/k):=0\text{ for }k=0).
\]
\end{lemma}
\begin{proof}
Everything except the length bound is Fact~\ref{ct:fact-colex}. For the length, use
$\lceil x\rceil\le x+1$, and $\binom ck\le c^k/k!\le(ec/k)^k$ because
$k^k/k!\le\sum_{t\ge0}k^t/t!=e^k$.
\end{proof}

\begin{lemma}[Entropy of a block]\label{ct:entropy}
Let $k_1,\dots,k_r\ge0$ and $c_1,\dots,c_r\ge0$ be integers with $k_j\le c_j$,
$\sum_jk_j\le p$ and $\sum_jc_j\le C$, where $p\ge1$. Then
\[
\sum_{j=1}^rk_j\log\frac{\mathrm ec_j}{k_j}\le p\log\Big(\mathrm e\max\Big\{1,\frac Cp\Big\}\Big).
\]
\end{lemma}
\begin{proof}
Drop the terms with $k_j=0$ (if none remain, the left side is $0$), and put $k=\sum_jk_j\ge1$
and $c=\sum_jc_j\le C$. By Fact~\ref{ct:fact-logsum}, $\sum_jk_j\log(c_j/k_j)\le k\log(c/k)$,
so the left side is at most $k\log(\mathrm eC/k)$. The function $x\mapsto x\log(\mathrm eC/x)$ has derivative
$\log(C/x)$, so it increases on $(0,C]$ and decreases on $[C,\infty)$. If $p\le C$, then $k\le p$
bounds the value by $p\log(\mathrm eC/p)$. If $p>C$, the value is at most the maximum
$C\log\mathrm e\le p\log\mathrm e$.
\end{proof}

\begin{lemma}[Round-robin partition]\label{ct:rr}
Let $d_1\ge d_2\ge\dots\ge d_N\ge0$ be reals and $K\ge1$. Put item $r$ into block
$1+((r-1)\bmod K)$. Every block has at most $\lceil N/K\rceil$ items and total weight at most
$d_1+\frac1K\sum_rd_r$.
\end{lemma}
\begin{proof}
The $j$-th item of block $i$ is $r=i+(j-1)K$. For $j\ge2$, $d_r\le d_{r'}$ for each of the $K$
indices $r'\in\{(j-2)K+1,\dots,(j-1)K\}$, so $d_r$ is at most the average of $d$ over that
window. These windows are disjoint for different $j$, so the items with $j\ge2$ weigh at most
$\frac1K\sum_rd_r$, and the item with $j=1$ weighs at most $d_1$.
\end{proof}

\subsection{Degree-weighted functional digraphs}\label{ct:sec-digraph}

\begin{definition}\label{ct:phi}
Let $G=(V,A)$ be a digraph with $n$ vertices. Let $\mathcal F$ be the set of $F\subseteq A$ with
$d^+_F(v)\le1$ for all $v$. For $F\in\mathcal F$ let $f_F(v)$ be the head of the arc of $F$
leaving $v$, and $f_F(v)=\bot$ if $d^+_F(v)=0$. A \emph{cycle} of $F$ is a set $C\subseteq V$
with $|C|\ge2$ on which $f_F$ acts as a cyclic permutation; $\mathcal C(F)$ is the set of
cycles, which are pairwise disjoint. Given arc weights $\omega:A\to\Z$ (with
$\omega(F)=\prod_{e\in F}\omega(e)$), vertex weights $\alpha:V\to\Z$ (with
$\alpha(C)=\prod_{v\in C}\alpha(v)$) and degree tables
$g_v:\{0,\dots,n-1\}\times\{0,1\}\to\Z$, put
\[
\Phi=\sum_{F\in\mathcal F}\omega(F)\prod_{v\in V}g_v\big(d^-_F(v),d^+_F(v)\big)\prod_{C\in\mathcal C(F)}\big(1-\alpha(C)\big).
\]
\end{definition}

\begin{lemma}[Cycle expansion]\label{ct:cycles}
Let $F\in\mathcal F$, and let $\mathcal S(F)$ be the set of permutations $\sigma$ of $V$ with
$(v,\sigma(v))\in F$ whenever $\sigma(v)\ne v$. Then
\[
\sum_{\sigma\in\mathcal S(F)}\sgn(\sigma)\prod_{v\in\supp\sigma}(-\alpha(v))=\prod_{C\in\mathcal C(F)}\big(1-\alpha(C)\big).
\]
\end{lemma}
\begin{proof}
Write $f=f_F$, let $\sigma\in\mathcal S(F)$ and $M=\supp\sigma$. For $v\in M$,
$(v,\sigma(v))\in F$, so $\sigma(v)=f(v)$. Also $\sigma(M)=M$: if $v\in M$ and
$w=\sigma(v)\notin M$, then $\sigma(w)=w=\sigma(v)$ with $w\ne v$, which is impossible. So $f$
restricts to a permutation of $M$ whose orbits are cycles of $F$. Hence $M$ is the union of a
set $\mathcal X\subseteq\mathcal C(F)$, and $\sigma$ is $f$ on $M$ and the identity elsewhere.
Conversely every $\mathcal X\subseteq\mathcal C(F)$ defines such a $\sigma$, so
$\sigma\leftrightarrow\mathcal X$ is a bijection. A cycle $C$ contributes $(-1)^{|C|-1}$ to
$\sgn(\sigma)$ and $(-1)^{|C|}\alpha(C)$ to the product, so the term of $\sigma$ is
$\prod_{C\in\mathcal X}(-\alpha(C))$. Summing over $\mathcal X$ gives the right side.
\end{proof}

Consequently
\begin{equation}\label{ct:eq-pairs}
\Phi=\sum_{(F,\sigma)}\sgn(\sigma)\,\omega(F)\prod_{v\in V}g_v\big(d^-_F(v),d^+_F(v)\big)\prod_{v\in\supp\sigma}(-\alpha(v)),
\end{equation}
the sum over \emph{pairs} $(F,\sigma)$ with $F\in\mathcal F$ and $\sigma\in\mathcal S(F)$.

The sign of $\sigma$ is a global quantity. The next lemma splits it into terms that a block of
vertices can compute from its own data, plus one $K$-bit register passed from block to block.

\begin{lemma}[Block-local sign]\label{ct:sign}
Let $V=V_1\sqcup\dots\sqcup V_K$ (blocks may be empty), and let $\nu(x)$ be the index of the
block containing $x$. Let $\prec$ be a total order on $V$ with $x\prec y$ whenever
$\nu(x)<\nu(y)$. For a permutation $\pi$ of $V$, put
\begin{itemize}
\item $I_i=|\{(x,y)\in V_i^2:x\prec y,\ \pi(y)\prec\pi(x)\}|$;
\item $J_k=|\{(u,u')\in V_k^2:u'\prec u,\ \nu(\pi^{-1}(u))<\nu(\pi^{-1}(u'))\}|$;
\item $p_{ik}=|\{x\in V_i:\pi(x)\in V_k\}|\bmod2$;
\item $R_i\in\mathbb F_2^K$ with $R_i(k')=\sum_{k>k'}p_{ik}$, and $D_j=\sum_{i<j}R_i\in\mathbb F_2^K$
(so $D_1=0$).
\end{itemize}
Then $\sgn(\pi)=\prod_{j=1}^K(-1)^{I_j+J_j+\sum_{k'=1}^Kp_{jk'}D_j(k')}$.
\end{lemma}
\begin{proof}
Let $\iota:V\to\{1,\dots,|V|\}$ be the order isomorphism for $\prec$. Then
$\sgn(\pi)=\sgn(\iota\pi\iota^{-1})=(-1)^{\mathrm{inv}}$, where $\mathrm{inv}$ is the number of
pairs $x\prec y$ with $\pi(y)\prec\pi(x)$. Since $x\prec y$ implies $\nu(x)\le\nu(y)$, each such
pair is of exactly one of three kinds.
\begin{enumerate}
\item $\nu(x)=\nu(y)$: these are counted by $\sum_iI_i$.
\item $\nu(x)<\nu(y)$ and $\nu(\pi(x))=\nu(\pi(y))=k$: the map $(x,y)\mapsto(\pi(x),\pi(y))$ is
a bijection onto the pairs counted by $J_k$, so these are counted by $\sum_kJ_k$.
\item $\nu(x)=i<j=\nu(y)$ and $\nu(\pi(x))=k\ne k'=\nu(\pi(y))$: then $\pi(y)\prec\pi(x)$ if and
only if $k>k'$. With $N_{ik}=|\{x\in V_i:\pi(x)\in V_k\}|$, their number is
$\sum_{i<j}\sum_{k>k'}N_{ik}N_{jk'}\equiv\sum_j\sum_{k'}p_{jk'}\sum_{i<j}R_i(k')=\sum_j\sum_{k'}p_{jk'}D_j(k')\pmod2$.\qedhere
\end{enumerate}
\end{proof}

\begin{theorem}[Degree-weighted functional digraphs]\label{ct:digraph}
Assume Hypothesis~\ref{hyp:time}, let $0<\delta<1$, and let $\theta$, $\gamma_\delta$ and $e(n)$
be as in Theorem~\ref{ct:main}. There are a constant $C_1$, depending only on $\delta$ and on the
constants of the hypothesis, and a deterministic algorithm that, given a digraph $G$ with
$n\ge2$ vertices and $m$ arcs and weights $\omega,\alpha,(g_v)$ as in
Definition~\ref{ct:phi}, all of absolute value below $2^w$ where $1\le w\le2^{2n^{1-\delta}}$,
outputs $\Phi$ within $2^{C_1(e(n)\,n\log(2+m/n)+n^{1-\gamma_\delta}\log n)}$ bit operations.
\end{theorem}

\paragraph{Idea.} We place the vertices into $K$ groups and let each clique node sum over the
local choices $(f(x),[\sigma(x)\ne x])$ of the vertices in its group. Arcs between groups are
communicated as subsets of the arc class between the two groups, written as subset codes; the
in-degree of a vertex is then known to its own group. The communication at a node is controlled
by the number of chosen arcs at that node, which can be large only at vertices of large
in-degree. Such vertices are guessed (the \emph{hubs}), and the remaining vertices are balanced
across groups by guessing the dyadic size class of the total in-degree of each of $K^3$ tiny
blocks. Theorem~\ref{ct:spread} absorbs the remaining imbalance between edges.

\begin{proof}
Write $\Lambda=\log(2+m/n)$; then $1\le\Lambda\le\log(n+1)$, since $m\le n(n-1)$. Let
$n_1\ge K_0^{1/\theta}$ be a constant, depending only on $\delta$ and on the constants of the
hypothesis, such that the finitely many inequalities marked ``($n\ge n_1$)'' below hold. After
dividing both sides by a common factor, each of them compares a polylogarithm of $n$ times $K^a$
with a constant times $K^b$, or $n^a$ times a polylogarithm of $n$ with $n^b$, for some $a<b$, or reduces to one of these using the range
of $K$;
recall that $n^{\gamma_\delta}<K\le n^\theta\le n^{1/18}$ and $\gamma_\delta\le\theta\le\delta/10$.

\emph{Small $n$.} If $n<n_1$, enumerate the at most $(n+1)^n$ sets $F\in\mathcal F$, find their
cycles, and evaluate Definition~\ref{ct:phi}. Each term is a product of at most $3n$ integers of
at most $w\le2^{2n_1^{1-\delta}}$ bits, so this takes $O(1)$ bit operations. From now on, $n\ge n_1$.
Let $K=K_\ell$ be given by Lemma~\ref{ct:K}, and put $L_n=\lceil\log(n+1)\rceil$ and $N=K^3$.

\emph{Step 1: static hubs.} Put $h=\lceil(2m+1)/K\rceil$ and $\Gamma=\{v:\deg(v)>h\}$. Since
$\sum_v\deg(v)=2m$, we have $|\Gamma|h<2m$, so $|\Gamma|<K$.

\emph{Step 2: branches.} A \emph{branch} $S$ consists of:
\begin{enumerate}[label=(\alph*)]
\item a set $H\subseteq V\setminus\Gamma$ with $|H|\le n/K^2$; put $Q=\Gamma\cup H$ (the
\emph{hubs}) and $P=V\setminus Q$ (the \emph{plain} vertices), so $|Q|<K+n/K^2$;
\item for each $q\in Q$: $o_q\in\{q\}\cup N^+(q)$, $\iota_q\in\{q\}\cup N^-(q)$ and
$\varphi_q\in\{\bot\}\cup N^+(q)$;
\item a vector $(c_U)_U$ with $c_U\in\{0,1,\dots,L_n\}$ for each \emph{tiny block} $U$, where
the tiny blocks $U_1,\dots,U_N$ are obtained by sorting $P$ by decreasing $\deg$ (ties by label)
and dealing it round-robin into $N$ blocks.
\end{enumerate}
The tiny blocks depend only on $H$. Every $x\in P$ has $\deg(x)\le h$, so by
Lemma~\ref{ct:rr}, $|U|\le\lceil n/N\rceil\le n/K^3+1$ and
$\deg(U):=\sum_{x\in U}\deg(x)\le h+2m/K^3$.

The \emph{branch of a pair} $(F,\sigma)$ is: $H=\{v\in V\setminus\Gamma:d^-_F(v)\ge K^2\}$;
$o_q=\sigma(q)$, $\iota_q=\sigma^{-1}(q)$ and $\varphi_q=f_F(q)$ for $q\in Q$; and
$c_U=\lceil\log(1+t_U)\rceil$ with $t_U=\sum_{x\in U}d^-_F(x)$. This is a branch:
$\sum_vd^-_F(v)=|F|\le n$ gives $|H|K^2\le n$, and $t_U\le n$ gives $c_U\le L_n$. Write
$\Phi_S$ for the part of~\eqref{ct:eq-pairs} over pairs with branch $S$, so $\Phi=\sum_S\Phi_S$.

Call $S$ \emph{consistent} if for all $q,q'\in Q$: (B1) $o_q=q$ if and only if $\iota_q=q$;
(B2) $o_q=q'$ if and only if $\iota_{q'}=q$; (B3) if $o_q\ne q$ then $\varphi_q=o_q$. The branch
of every pair is consistent, since $\sigma$ is a permutation and $\sigma(v)=f_F(v)$ whenever
$\sigma(v)\ne v$. Inconsistent branches are skipped. There are at most
$(n+1)^{n/K^2+1}(n+1)^{3(K+n/K^2)}(L_n+1)^{K^3}$ branches.

\emph{Step 3: groups.} Fix a consistent branch $S$. Give each tiny block the real weight
\[
w_U=\frac{2^{c_U}}{n}+\frac{\deg(U)}{m+n}.
\]
Sort the tiny blocks by decreasing $w_U$ (ties by index) and deal them round-robin into groups
$1,\dots,K$. Let $P_i$ be the union of the tiny blocks of group $i$, put $V_i=P_i$ for $i<K$ and
$V_K=P_K\cup Q$, and let $\nu(x)$ be the $i$ with $x\in V_i$. Let $\prec$ order $V$ by
$(\nu(x),x)$ lexicographically, so that Lemma~\ref{ct:sign} applies. Put
$C_i=\sum_{x\in P_i}\deg(x)$.

\begin{lemma}[Balance]\label{ct:balance}
Let $(F,\sigma)$ have branch $S$ and put $T_i=\sum_{x\in P_i}d^-_F(x)$. Then for every $i$ (and
$n\ge n_1$)
\[
|P_i|\le\frac nK+K^2,\qquad C_i\le\frac{10(m+n)}K,\qquad T_i\le\frac{10n}K .
\]
\end{lemma}
\begin{proof}
A group holds at most $\lceil N/K\rceil=K^2$ tiny blocks of at most $n/K^3+1$ vertices each,
which gives the first bound. Every $x\in P$ lies outside $\Gamma\cup H$, so $d^-_F(x)<K^2$ and
$t_U\le|U|(K^2-1)<n/K+K^2$. Since $c_U=\lceil\log(1+t_U)\rceil$, we have
$t_U<2^{c_U}\le2t_U+1$. Also $\sum_Ut_U\le|F|\le n$, so $\sum_U2^{c_U}\le2n+N$;
$\sum_U\deg(U)\le2m$; and $\deg(U)\le h+2m/K^3\le3m/K+2$. Hence
\begin{gather*}
\max_Uw_U\le\frac{2n/K+2K^2+1}{n}+\frac{3m/K+2}{m+n}\le\frac5K+\frac{2K^2+3}n,\\
\sum_Uw_U\le\frac{2n+K^3}n+\frac{2m}{m+n}\le4+\frac{K^3}n.
\end{gather*}
By Lemma~\ref{ct:rr}, every group weighs at most $\frac9K+\frac{3K^2+3}n\le\frac{10}K$
($n\ge n_1$). Since $\deg(U)\le(m+n)w_U$, we get $C_i\le10(m+n)/K$; since
$t_U<2^{c_U}\le nw_U$, we get $T_i\le10n/K$.
\end{proof}

\emph{Arc classes.} For $i\ne j$, let $A_{ij}=A_{ji}$ be the set of arcs with one end in $P_i$ and
the other in $P_j$, in a fixed order, and $c_{ij}=|A_{ij}|$. Each arc of $A_{ij}$ has exactly one
end in $P_i$, so $\sum_{j\ne i}c_{ij}\le C_i$. Every other arc has a hub end or both ends in one
$P_i$.

\emph{Pair strings.} For $i<j$, a string $s$ is \emph{valid for $ij$} if
$s=\ctcode_{A_{ij}}(X)\,\|\,\mu\,\|\,y$, where $X\subseteq A_{ij}$; $\mu\in\{0,1\}^{|X|}$ gives
one \emph{mark} bit to each arc of $X$ in order; $y=z\|(\kappa_{i+1}(q))_{q\in Q}$ with
$z\in\{0,1\}^K$ and each $\kappa_{i+1}(q)$ written in $L_n$ bits (in a fixed order of $Q$) if
$j=i+1$; and $y$ is empty otherwise. By Lemma~\ref{ct:code} the first field fixes $|X|$ and
hence the total length, so a valid string determines its data $(X,\mu,y)$, and validity is
checked in $\poly(n)$ bit operations. Write $X_{ij}=X_{ji}=X$, let $Y_{ij}=Y_{ji}\subseteq X_{ij}$
be the set of marked arcs, and for $j=i+1$ write $\hat D_{i+1}=z\in\mathbb F_2^K$.

\emph{Tables.} Put $\beta=\lceil\frac{13n}{K}(\Lambda+3)\rceil$. Let
$\mathbf s_i=(s_{ij})_{j\ne i}$ be a view of load at most $\beta$. Put $F_i(\mathbf s_i)=0$
unless every $s_{ij}$ is valid. Otherwise, let $X_i=\bigcup_{j\ne i}X_{ij}$ and
$Y_i=\bigcup_{j\ne i}Y_{ij}$; put $\hat D_1=0$ and $\kappa_1\equiv0$; for $i\ge2$ read
$\hat D_i,\kappa_i(\cdot)$ from $s_{i-1,i}$, and for $i<K$ read $\hat D_{i+1},\kappa_{i+1}(\cdot)$
from $s_{i,i+1}$. A \emph{local choice} is $\chi=(f(x),\ctm_x)_{x\in P_i}$ with
$f(x)\in\{\bot\}\cup N^+(x)$ and $\ctm_x\in\{0,1\}$, such that $\ctm_x=1$ implies $f(x)\ne\bot$.
Then $F_i(\mathbf s_i)=\sum_\chi\epsilon_i(\chi)$, over the local choices satisfying
(T0)--(T5) below.

For hubs, put $f(q)=\varphi_q$ and $\ctm_q=[o_q\ne q]$. For $y\in P_i$ define
\begin{align*}
R(y)&=\{x\in P_i:f(x)=y\}\cup\{x:(x,y)\in X_i\}\cup\{q\in Q:\varphi_q=y\},\\
R^\sigma(y)&=\{x\in P_i:f(x)=y,\ \ctm_x=1\}\cup\{x:(x,y)\in Y_i\}\cup\{q\in Q:o_q=y\},
\end{align*}
and $d(y)=|R(y)|$.
\begin{enumerate}[label=(T\arabic*),start=0]
\item For $x\in P_i$ and $j\ne i$, the arcs of $X_{ij}$ with tail $x$ are exactly the arc
$(x,f(x))$ if $f(x)\in P_j$, and none otherwise; such an arc is marked if and only if
$\ctm_x=1$.
\item For $x\in P_i$ and $q\in Q$: $\iota_q=x$ if and only if ($f(x)=q$ and $\ctm_x=1$).
\item For $y\in P_i$: $|R^\sigma(y)|=\ctm_y$.
\item For $y\in P_i$: $d(y)<K^2$; and for every tiny block $U\subseteq P_i$:
$c_U=\lceil\log(1+\sum_{y\in U}d(y))\rceil$.
\end{enumerate}
Define $\pi_i,\psi_i$ on $V_i$: for $x\in P_i$, $\pi_i(x)=f(x)$ if $\ctm_x=1$ and $\pi_i(x)=x$
otherwise; for $y\in P_i$, $\psi_i(y)$ is the unique element of $R^\sigma(y)$ if $\ctm_y=1$ (by
(T2)), and $\psi_i(y)=y$ otherwise; for $q\in Q$ (when $i=K$), $\pi_K(q)=o_q$ and
$\psi_K(q)=\iota_q$. Let $p^{(i)}_k=|\{x\in V_i:\pi_i(x)\in V_k\}|\bmod2$,
$R_i(k')=\sum_{k>k'}p^{(i)}_k$, and for a hub $q$ let $\Delta_i(q)=|\{x\in P_i:f(x)=q\}|$.
\begin{enumerate}[label=(T\arabic*),start=4]
\item If $i<K$: $\hat D_{i+1}=\hat D_i+R_i$, and $\kappa_{i+1}(q)=\kappa_i(q)+\Delta_i(q)$ for
every $q\in Q$ (as integers).
\item If $i=K$: for $q\in Q$ put
$d(q)=\kappa_K(q)+\Delta_K(q)+|\{q'\in Q:\varphi_{q'}=q\}|$. Then $d(q)\le n-1$ for all $q\in Q$,
and $d(q)\ge K^2$ for $q\in H$.
\end{enumerate}
Let $I^{(i)}=|\{(x,y)\in V_i^2:x\prec y,\ \pi_i(y)\prec\pi_i(x)\}|$ and
$J^{(i)}=|\{(u,u')\in V_i^2:u'\prec u,\ \nu(\psi_i(u))<\nu(\psi_i(u'))\}|$. For a vertex $v$ with
known $f(v)$, $\ctm_v$ and $d(v)$, its \emph{factor} is
\[
\vartheta_v=\big(\omega(v,f(v))\text{ if }f(v)\ne\bot,\text{ else }1\big)\cdot g_v\big(d(v),[f(v)\ne\bot]\big)\cdot(-\alpha(v))^{\ctm_v},
\]
and
\[
\epsilon_i(\chi)=(-1)^{I^{(i)}+J^{(i)}+\sum_{k'}p^{(i)}_{k'}\hat D_i(k')}\prod_{x\in P_i}\vartheta_x\cdot\eta_i,\qquad\eta_K=\prod_{q\in Q}\theta_q,\quad\eta_i=1\ (i<K).
\]
Everything here is computed from $S$, $\mathbf s_i$ and $\chi$: the tail and head of each arc of
$X_i$ are known from its position in $A_{ij}$, and $\nu(\cdot)$ is known from $S$.

\begin{claim}\label{ct:claim}
For a consistent branch $S$, the budgeted value $V=\sum_{\mathbf s\in\Omega_\beta}\prod_iF_i(\mathbf s_i)$ equals $\Phi_S$.
\end{claim}
\begin{proof}
If some $s_{ij}$ is invalid then $F_i=0$, since $s_{ij}$ is in the views of both $i$ and $j$.
Expanding the products, $V$ is the sum of $\prod_i\epsilon_i(\chi_i)$ over \emph{tuples}
$(\mathbf s,(\chi_i)_i)$ in which $\mathbf s\in\Omega_\beta$ has only valid strings and each
$\chi_i$ is a local choice satisfying (T0)--(T5) for $\mathbf s_i$.

\emph{From tuples to pairs.} A tuple defines $f(v)$ and $\ctm_v$ for every $v$: on $P_i$ by
$\chi_i$, and on $Q$ by $S$. Put $F=\{(v,f(v)):f(v)\ne\bot\}$ and $M=\{v:\ctm_v=1\}$. Then
$F\in\mathcal F$, $f=f_F$, and $f(v)\ne\bot$ for $v\in M$ (by the definition of local choices,
and by (B3) for hubs). Call the arcs $(x,f(x))$ with $x\in M$ \emph{$\sigma$-arcs}. We show
that for every $y$, $d(y)=d^-_F(y)$ and exactly $\ctm_y$ $\sigma$-arcs enter $y$.
\begin{itemize}
\item $y\in P_i$. Let $(x,y)\in F$. If $x\in P_i$, then $x$ is in the first set of $R(y)$. If
$x\in P_j$ with $j\ne i$, then $(x,y)\in X_{ij}$ by (T0) at node $j$; conversely each arc of
$X_{ij}$ with head $y$ has tail $x\in P_j$ with $f(x)=y$, by (T0) at $j$. If $x=q\in Q$, then
$\varphi_q=y$. So $R(y)$ is the set of tails of arcs of $F$ entering $y$, and
$d(y)=d^-_F(y)$. Likewise, by the marking rule in (T0), $R^\sigma(y)$ is the set of tails of
$\sigma$-arcs entering $y$; for a hub $q$, being such a tail means $q\in M$ and $\varphi_q=y$,
which by (B3) is equivalent to $o_q=y$ (note that $o_q\ne q$ is automatic since $y$ is plain).
By (T2), there are exactly $\ctm_y$ of them.
\item $y=q\in Q$. Arcs of $F$ entering $q$ come from plain $x$ with $f(x)=q$, counted by
$\sum_i\Delta_i(q)$, and from hubs $q'$ with $\varphi_{q'}=q$. By (T4) and $\kappa_1\equiv0$,
$\kappa_K(q)=\sum_{i<K}\Delta_i(q)$, so $d(q)=d^-_F(q)$. The $\sigma$-arcs entering $q$ from
plain vertices are, by (T1), the arc from $\iota_q$ if $\iota_q$ is plain and none otherwise.
Those from hubs $q'$ are the arcs with $q'\in M$ and $\varphi_{q'}=q$, that is, by (B3),
$o_{q'}=q$, that is, by (B2), $\iota_q=q'$. So exactly one $\sigma$-arc enters $q$ if
$\iota_q\ne q$ and none otherwise; by (B1) this number is $\ctm_q$.
\end{itemize}

Let $\sigma(v)=f(v)$ for $v\in M$ and $\sigma(v)=v$ otherwise. For $v\in M$, the vertex
$w=\sigma(v)$ receives a $\sigma$-arc, so $\ctm_w=1$ and $w\in M$; and each vertex of $M$
receives exactly one $\sigma$-arc. So $\sigma$ maps $M$ injectively into $M$, hence is a
permutation of $V$ with $\supp\sigma=M$ (there are no loops), and $\sigma\in\mathcal S(F)$.
Moreover $\sigma^{-1}(y)$ is the tail of the $\sigma$-arc entering $y$, or $y$; so
$\pi_i=\sigma|_{V_i}$ and $\psi_i=\sigma^{-1}|_{V_i}$.

The branch of $(F,\sigma)$ is $S$: plain $y$ have $d^-_F(y)<K^2$ by (T3) and $q\in H$ have
$d^-_F(q)\ge K^2$ by (T5), so $\{v\notin\Gamma:d^-_F(v)\ge K^2\}=H$; $\sigma(q)=o_q$ by (B1) and
(B3); $\sigma^{-1}(q)=\iota_q$ as shown; $f_F(q)=\varphi_q$; and the classes are the $c_U$ by
(T3).

The weights agree. Each vertex lies in exactly one $V_i$ and its factor $\vartheta_v$ is taken
once; it equals $\omega(v,f_F(v))g_v(d^-_F(v),d^+_F(v))(-\alpha(v))^{[v\in\supp\sigma]}$ (with
the $\omega$ factor omitted when $f_F(v)=\bot$), and every arc of $F$ has a unique tail. The
numbers $p^{(i)}_k,I^{(i)},J^{(i)}$ are the $p_{ik},I_i,J_i$ of Lemma~\ref{ct:sign} for
$\pi=\sigma$, and by (T4) and $\hat D_1=0$ we have $\hat D_i=D_i$; so the signs multiply to
$\sgn(\sigma)$. Thus $\prod_i\epsilon_i(\chi_i)$ is the term of $(F,\sigma)$
in~\eqref{ct:eq-pairs}.

\emph{From pairs to tuples.} Let $(F,\sigma)$ have branch $S$. For plain $x$, put $f(x)=f_F(x)$
and $\ctm_x=[\sigma(x)\ne x]$. Put $X_{ij}=F\cap A_{ij}$ and mark the arcs $(x,\sigma(x))$ with
$\sigma(x)\ne x$. On $s_{i,i+1}$, put $z=D_{i+1}$ (for $\sigma$) and
$\kappa_{i+1}(q)=\sum_{i'\le i}\Delta_{i'}(q)\le n-1<2^{L_n}$. Then (T0) and (T4) hold by
construction, (T1) holds since $\iota_q=\sigma^{-1}(q)$, (T2) holds since $\sigma$ is a
permutation whose moved arcs are the $\sigma$-arcs, and (T3) and (T5) hold since the branch of
$(F,\sigma)$ is $S$ and $d(\cdot)=d^-_F(\cdot)\le n-1$. The resulting tuple maps back to
$(F,\sigma)$. The two maps are mutually inverse: valid strings correspond bijectively to their
data, a tuple is determined by $(f,\ctm)$ on $P$ together with its strings, and the strings
are forced by (T0), (T4), $\hat D_1=0$ and $\kappa_1\equiv0$.

It remains to show that this family lies in $\Omega_\beta$. Let $k_{ij}=|X_{ij}|\le c_{ij}$.
Each arc of $X_{ij}$ leaves a vertex of $P_i$ (at most one per vertex) or enters one, so by
Lemma~\ref{ct:balance}
\[
\sum_{j\ne i}k_{ij}\le|P_i|+T_i\le\frac{11n}K+K^2\le p:=\Big\lceil\frac{12n}K\Big\rceil\qquad(n\ge n_1),
\]
and $\sum_jc_{ij}\le C_i\le10(m+n)/K\le p(1+m/n)$. By Lemmas~\ref{ct:code}
and~\ref{ct:entropy}, using $c_{ij}\le m\le n^2$ so that $\log(c_{ij}+1)\le2L_n$, the load at
$i$ is at most
\begin{multline*}
\sum_{j\ne i}\Big(\log(c_{ij}+1)+2+k_{ij}\log\frac{\mathrm ec_{ij}}{k_{ij}}+k_{ij}\Big)+2(K+|Q|L_n)\\
\le p\log\big(\mathrm e(1+\tfrac mn)\big)+p+K(2L_n+2)+2K+2\Big(K+\frac n{K^2}\Big)L_n .
\end{multline*}
Since $\log\mathrm e+1<3$, $\log(1+m/n)\le\Lambda$ and $p\le12n/K+1$, this is at most
$\frac{12n}K(\Lambda+3)+(\Lambda+3)+4KL_n+4K+\frac{2nL_n}{K^2}\le\frac{13n}K(\Lambda+3)\le\beta$,
because $\frac nK(\Lambda+3)\ge\frac{3n}K\ge(\Lambda+3)+4KL_n+4K+\frac{2nL_n}{K^2}$
($n\ge n_1$). Summing over the pairs with branch $S$ proves the claim.
\end{proof}

\emph{Parameters for Theorem~\ref{ct:spread}.}
\begin{itemize}
\item $\tau$: a node has at most
$\prod_{x\in P_i}2(\deg(x)+1)\le(2h+2)^{n/K+K^2}\le2^{(n/K+K^2)(2L_n+2)}$ local choices (here
$h\le2n^2$). Each is checked and weighted in $\poly(n,w)$ bit operations: decoding at most
$K-1$ strings (Lemma~\ref{ct:code}), computing $R,R^\sigma,d$, the sign counts and parities,
and multiplying at most $3n$ table entries. So $\tau\le2^{(n/K+K^2)(2L_n+2)}\poly(n,w)$.
\item $B$: a term is $\pm$ a product of at most $3n$ factors of absolute value below $2^w$, and
there are at most $2^{(n/K+K^2)(2L_n+2)}\le2^n$ terms ($n\ge n_1$). So $B=3nw+n$ works, and
$\log B\le2n^{1-\delta}+\log(4n)$.
\item $K^2\lambda$: by~\eqref{ct:eq-lambda},
$K^2\lambda\le2K\beta+\frac12K^4\log(2\beta+2)+4K^3\le26n(\Lambda+3)+n\le105n\Lambda$
($n\ge n_1$), using $\Lambda\ge1$.
\end{itemize}

\emph{Time.} Write $e=e(n)=e_\ell$. The main factor of Theorem~\ref{ct:spread} is at most
$2^{105e\,n\Lambda}$. Since $\lambda\le\poly(n)$ and $\log B\le2n^{1-\delta}+\log(4n)$, we have
$\log(K(\lambda+B))\le3n^{1-\delta}$, so the overhead factor is at most
$2^{3C_0n^{2\theta+1-\delta}}\le2^{3C_0n^{1-4\delta/5}}\le2^{n^{1-\gamma_\delta}}$ ($n\ge n_1$),
using $2\theta\le\delta/5$ and $\gamma_\delta<\delta/2$. Each step of a query costs
$\poly(n,w)\le2^{O(n^{1-\delta})}$ bit operations, so the query factor is at most
$2^{(n/K+K^2)(2L_n+2)+O(n^{1-\delta})}\le2^{5n^{1-\gamma_\delta}\log n}$ ($n\ge n_1$), as
$K>n^{\gamma_\delta}$, $K^2\le n^{1/9}$ and $\gamma_\delta<\delta$. The number of branches is
at most
\[
2^{(4n/K^2+3K+1)(L_n+1)+K^3\log(L_n+1)}\le2^{n^{1-\gamma_\delta}\log n}\qquad(n\ge n_1).
\]
For each branch, the consistency check and the set-up (tiny blocks, weights, groups, arc
classes) take $\poly(n)$ bit operations, and the final sum adds that many integers of
$\poly(n)2^{O(n^{1-\delta})}$ bits. By the paragraph on operations in
Section~\ref{ct:sec-external}, the total is at most
$2^{105e\,n\Lambda+8n^{1-\gamma_\delta}\log n}$ bit operations for $n\ge n_1$, which gives the
claim with $C_1=105$ for $n\ge n_1$ and a suitable $C_1$ for all $n$.
\end{proof}

\subsection{Subtrees by size, cost and profit}\label{ct:sec-steiner}

In this subsection, $G=(V,E)$ is a simple undirected graph with $n\ge2$ vertices and $m$ edges.

\begin{proposition}[Weighted Steiner sum]\label{ct:steiner-sum}
Assume Hypothesis~\ref{hyp:time}, let $0<\delta<1$, and let $\gamma_\delta$ and $e(n)$ be as in
Theorem~\ref{ct:main}. Let $\emptyset\ne R\subseteq V$, $\omega:E\to\Z$ and $y:V\to\Z$, all of
absolute value below $2^w$ with $1\le w\le2^{2n^{1-\delta}}$. Then
\[
\Sigma_R(\omega,y)=\sum_{T:\ R\subseteq V(T)}\ \prod_{e\in E(T)}\omega(e)\prod_{v\in V(T)}y(v),
\]
the sum over subtrees $T$ of $G$, is computed deterministically within
$2^{2C_1(e(n)\,n\log(2+m/n)+n^{1-\gamma_\delta}\log n)}$ bit operations, with $C_1$ from
Theorem~\ref{ct:digraph}.
\end{proposition}
\begin{proof}
Let $\vec G$ have the arcs $(u,v)$ and $(v,u)$ for every edge $uv$, with
$\omega(u,v)=\omega(v,u)=\omega(uv)$; it is a digraph with $2m$ arcs. Fix $r\in R$ and put
$\alpha\equiv1$. For $v\ne r$ let $g_v(d,1)=y(v)$ for all $d$, $g_v(0,0)=[v\notin R]$, and
$g_v(d,0)=0$ for $d\ge1$. Let $g_r(d,0)=y(r)$ for $d\ge1$ and $g_r(0,0)=g_r(d,1)=0$ for all
$d$. All values have absolute value below $2^w$.

Since $\alpha\equiv1$, every $F$ with a cycle contributes $0$ to $\Phi$. Let $F\in\mathcal F$
be acyclic with nonzero weight. Then (i) a vertex $v\ne r$ of out-degree $0$ has in-degree $0$
and $v\notin R$, and (ii) $r$ has out-degree $0$ and in-degree at least $1$. Let $V(F)$ be the
set of vertices incident to $F$. Starting at any $v\in V(F)$, follow arcs of $F$. By
acyclicity the walk ends at a vertex of out-degree $0$, which lies in $V(F)$ and so, by (i),
is $r$. Hence $F$ is an in-arborescence on $V(F)\ni r$ rooted at $r$, with at least one arc by
(ii), and $R\subseteq V(F)$ by (i). Its underlying edge set is a subtree $T$ with $V(T)=V(F)$
and $|E(T)|=|F|$, because $F$ contains no $2$-cycle. Its weight is
$\prod_{e\in E(T)}\omega(e)\prod_{v\in V(T)}y(v)$: every vertex of $V(F)$ contributes $y(v)$
(vertices other than $r$ have out-degree $1$, and $r$ has in-degree at least $1$), and every
other vertex contributes $[v\notin R]=1$.

Conversely, every subtree $T$ with $R\subseteq V(T)$ has exactly one orientation towards $r$,
and it is such an $F$. So $\Phi=\Sigma_R(\omega,y)$. Theorem~\ref{ct:digraph} on $\vec G$
computes it within $2^{C_1(e(n)\,n\log(2+2m/n)+n^{1-\gamma_\delta}\log n)}$ bit operations,
and $\log(2+2m/n)\le2\log(2+m/n)$.
\end{proof}

\begin{proof}[Proof of Theorem~\ref{ct:main}]
Let $M=\lceil n\log n\rceil+1$. By Fact~\ref{ct:fact-cayley}, the number of subtrees of $G$ is at
most $\sum_{k=2}^n\binom nkk^{k-2}\le n^{-2}\sum_k\binom nkn^k=(n+1)^n/n^2$, and
$(n+1)^n/n^2=2^{n\log n+n\log(1+1/n)-2\log n}<2^{n\log n}<2^M$ since
$n\log(1+1/n)\le\log\mathrm e<2\le2\log n$. Hence $0\le N_{s,c,q}<2^M$.

Put $Q_1=n+1$ and $Q_2=(n+1)\bigl((n-1)W+1\bigr)$, and for $0\le s\le n$, $0\le c\le(n-1)W$ and
$0\le q\le nP$ let $E(s,c,q)=s+Q_1c+Q_2q$. This is the mixed-radix number with digits $s$,
$c$, $q$ in radices $n+1$ and $(n-1)W+1$, so distinct triples have distinct exponents. Put
\[
\omega(e)=2^{MQ_1\gamma(e)},\qquad y(v)=2^{M(1+Q_2\pi(v))}.
\]
A subtree $T$ with $|V(T)|=s$, edge cost $c$ and profit $q$ has weight
$\prod_e\omega(e)\prod_vy(v)=2^{M(s+Q_1c+Q_2q)}=2^{ME(s,c,q)}$, so
\[
\Sigma_R(\omega,y)=\sum_{s=2}^n\sum_{c=0}^{(n-1)W}\sum_{q=0}^{nP}N_{s,c,q}\,2^{ME(s,c,q)}.
\]
As every $N_{s,c,q}<2^M$, $N_{s,c,q}$ is the block of $M$ bits of $\Sigma_R(\omega,y)$ starting
at bit position $ME(s,c,q)$. Every $\omega(e)$ is at most $2^{MQ_1W}$ and every $y(v)$ at most
$2^{M(1+Q_2P)}$, so all weights are below $2^w$ with
\[
w=M(1+Q_1W+Q_2P)+1\le(n\log n+2)(n+1)^2(W+1)(P+1)+1\le(n\log n+2)(n+1)^2\,2^{n^{1-\delta}}+1 ,
\]
using $Q_1W\le(n+1)W$ and $Q_2P\le(n+1)(nW+1)P\le(n+1)^2(W+1)P$.

Let $n_2$ be a constant, depending only on $\delta$, such that
$(n\log n+2)(n+1)^2\,2^{n^{1-\delta}}+1\le2^{2n^{1-\delta}}$ for $n\ge n_2$. If $n\ge n_2$,
compute $\Sigma_R(\omega,y)$ by Proposition~\ref{ct:steiner-sum} and read off the $N_{s,c,q}$.
The sum is nonnegative and below $2^{M(E_{\max}+1)}$ with
$E_{\max}=E(n,(n-1)W,nP)<(n+1)^3(W+1)(P+1)$, so it has $2^{O(n^{1-\delta})}$ bits, and reading
off all blocks takes $2^{O(n^{1-\delta})}$ bit operations. If $n<n_2$, then $m<n_2^2$, and
$W,P<2^{n_2^{1-\delta}}$ are bounded by constants depending only on $\delta$; enumerate all edge
subsets, test each for being a subtree containing $R$, and tally size, cost and profit, in
$O_\delta(1)$ bit operations. Since $\log(2+m/n)\ge1$ and $n^{1-\delta}\le
n^{1-\gamma_\delta}$, the total is at most $2^{C(e(n)\,n\log(2+m/n)+n^{1-\gamma_\delta}\log n)}$
for a suitable $C$ depending only on $\delta$ and on the constants of the hypothesis. The
space is at most the time.

With Fact~\ref{fact:ant-time}, Lemma~\ref{ct:K} gives $\log K_\ell>(\theta/10)\log n$ and hence
$e(n)\le c_D\sqrt{10/(\theta\log n)}$ for $n\ge K_0^{1/\theta}$; and
$n^{1-\gamma_\delta}\log n\le n/\sqrt{\log n}$ for large $n$. This gives the last sentence of
the theorem.
\end{proof}

\begin{remark}\label{ct:rem-uses}
Two uses of Theorem~\ref{ct:main} in Section~\ref{sec:applications} deserve comment. First, signed vertex costs
$c:V\to\{-P',\dots,P'\}$ are handled by the profits $\pi(v)=c(v)+P'\in\{0,\dots,2P'\}$: a tree
with $s$ vertices and profit $q$ has vertex cost $q-sP'$. Second, a vertex set $X$ can be
excluded, and an edge set deleted, by passing to a spanning subgraph on the same vertex set
(delete the edges at $X$ and keep $X$ isolated); the result is again a simple graph on $n$
vertices with at most $m$ edges, so the same time bound applies.
\end{remark}

%% file: sections/app_polyspace.tex
\section{Connected sets under clause constraints in polynomial space}\label{app:polyspace}
\begingroup\emergencystretch=3em

\providecommand{\psZ}{\mathbb{Z}}
\providecommand{\psN}{\mathbb{N}}
\providecommand{\psFq}{\mathbb{F}_q}
\providecommand{\psmult}{\mathrm{mult}}
\providecommand{\psenc}{\mathrm{enc}}
\providecommand{\psload}{\mathrm{load}}
\providecommand{\pssgn}{\operatorname{sgn}}
\providecommand{\pssupp}{\operatorname{supp}}
\providecommand{\psblk}{\operatorname{blk}}
\providecommand{\psCost}{\operatorname{cost}}
\providecommand{\psOut}{\operatorname{Out}}
\providecommand{\psIn}{\operatorname{In}}

This appendix proves the solver for vertex-weighted connectivity problems that all of our polynomial-space results rely on. A clause constraint is imposed on the selected vertex set, and the solution must induce a connected subgraph that contains a prescribed terminal set. We identify a vertex $v$ with a Boolean variable $x_v$, and a set $A\subseteq V$ with its indicator assignment $\mathbf 1_A$ ($x_v=1$ iff $v\in A$).

\begin{theorem}[Connected sets under clause constraints]\label{ps:main}
There is an absolute constant $C\ge1$ with the following property. Let $G=(V,E)$ be a simple graph on $N\ge2$ vertices, given by its adjacency matrix, let $\emptyset\ne T\subseteq V$, let $c:V\to\psZ$ be vertex costs with $|c(v)|\le 2^B-1$ for all $v$, where $B\ge1$, and let $\Phi$ be a CNF formula over the variables $\{x_v:v\in V\}$. Clauses of $\Phi$ may have any width; let $m_3$ be the number of clauses of width at least $3$, and put $N_\ast=N+m_3$. Assume
\begin{equation}\label{ps:eq-hyp}
B+\lceil\log N_\ast\rceil+2\le\frac{N_\ast}{(\log N_\ast)^{900}},
\end{equation}
or alternatively $B\le B_0$ for a fixed constant $B_0$ (the constant $C$ then depends on $B_0$). Then a deterministic algorithm either reports that there is no $A\subseteq V$ with $T\subseteq A$, $G[A]$ connected and $\Phi(\mathbf 1_A)=1$, or outputs such a set $A$ minimizing $c(A)=\sum_{v\in A}c(v)$. It uses at most $(N_\ast+B+\|\Phi\|)^{C}$ bits of work space and at most
\[
(N_\ast+B+\|\Phi\|)^{C}\,2^{\,C\,N_\ast(\log\log N_\ast)^3/\sqrt{\log(2+N_\ast/(B+\log N_\ast))}}
\]
bit operations.
\end{theorem}

Clauses of width at most two are free: their number does not enter $N_\ast$. With $\Phi$ empty, Theorem~\ref{ps:main} is node-weighted Steiner Tree with signed costs.

\paragraph{The external input.}
The proof is complete except for the statements collected in Definition~\ref{ps:def-ant} and Facts~\ref{ps:fact-group}, \ref{ps:fact-level} and~\ref{ps:fact-heis}. These are the network, grouping, piece-contraction and Heisenberg vertex-operator statements of the 3-SAT algorithm of Anthropic~\cite{Ant26}, quoted with references to their places in~\cite{Ant26}. The only other external input is the classical prime-number estimate of Fact~\ref{ps:fact-primes}~\cite{RosserSchoenfeld1962,Erdos1932}.

\paragraph{Roadmap.}
We describe the proof of Theorem~\ref{ps:main}; the parameters below are those of the standard choice of Section~\ref{ps:sec-dec}, and Section~\ref{ps:sec-gen} varies them. The algorithm decides whether some feasible set has cost at most a threshold $\theta$; binary search and self-reduction then give Theorem~\ref{ps:main} (Section~\ref{ps:sec-proof}). The decision procedure proceeds in four stages.
\begin{enumerate}
\item \emph{Connectivity} (Section~\ref{ps:sec-conn}). Connectivity of $G[A]$ is written as a nonnegative weighted sum over spanning arborescences, after a branching that makes the relevant graph have maximum degree $O(\log^2N_\ast)$. High-degree vertices are replaced by ``virtual stars'', which cost one clause each.
\item \emph{Clause sparsification} (Section~\ref{ps:sec-dec}). Branching on literals that occur in many $2$-clauses, and then on long clauses, leaves $O(N_\ast\log^2N_\ast)$ clauses of width $O(\log N_\ast)$ over at most $2N$ free variables. The number of branches is $2^{O(N_\ast\log\log N_\ast/\log N_\ast)}$.
\item \emph{Parity filters} (Sections~\ref{ps:sec-check} and~\ref{ps:sec-dec}). Two rounds of deterministic parity certification replace the clause constraint by sums over few ``activation'' and ``mark'' bits. Each bit interacts with $O(\log^6N_\ast)$ others, and the sums are correct modulo a power of two that exceeds the quantity we want.
\item \emph{Contraction} (Sections~\ref{ps:sec-clq}, \ref{ps:sec-net} and~\ref{ps:sec-cx}). The resulting sum is the value of a network in the sense of~\cite{Ant26} whose total is $O(N_\ast(\log\log N_\ast)^3)$, evaluated modulo primes in polynomial space by a space-bounded version of the Heisenberg clique recursion of~\cite{Ant26}.
\end{enumerate}

\subsection{Conventions and computational model}\label{ps:sec-conv}

Throughout, $\log$ is $\log_2$, $\ln$ is the natural logarithm, $[K]=\{1,\dots,K\}$ ($[0]=\emptyset$), and $[P]\in\{0,1\}$ is the Iverson bracket. Binomial coefficients $\binom{a}{s}$ are $0$ when $s<0$, when $a<0$ or when $s>a\ge0$. Graphs are finite and simple. For a graph $H$ and $A\subseteq V(H)$, $H[A]$ is the induced subgraph; it is \emph{connected} if $A\ne\emptyset$ and it has one component. For a finite set $\mathcal S$ of bits and $z\in\{0,1\}^{\mathcal S}$, we write $|z|=\sum_{o\in\mathcal S}z_o$. A \emph{literal} is a Boolean variable or its negation; a \emph{clause} is a disjunction of literals on distinct variables.

Space is measured in cells (bits, over a binary work alphabet with endmarkers) on the read-write work tapes of a deterministic multitape Turing machine with a two-way read-only input tape. Running times count bit operations. For a syntactic object $X$, $\|X\|\ge2$ is the bit length of its standard binary encoding. An instance of Theorem~\ref{ps:main} is encoded by the adjacency matrix, the list of terminals, the costs written with $B+1$ bits each, the clauses of $\Phi$, and $1^B$; its length is at least $N^2+B$.

\begin{lemma}[Halting space-to-time]\label{ps:halt}
Let $\mathcal A$ be a fixed deterministic $k_0$-tape Turing machine that reads an input string $X$ of bit length $L_{\rm in}\ge2$ from a tape it never modifies, and suppose $\mathcal A$ halts on $X$ after visiting at most $S\ge1$ cells on each work tape. Then $\mathcal A$ runs for at most $(L_{\rm in}+2)2^{C_{\rm TM}S}$ steps, where $C_{\rm TM}\ge1$ depends only on the state set and tape alphabet of $\mathcal A$.
\end{lemma}
\begin{proof}
A configuration before halting is determined by the control state, the input-head position ($L_{\rm in}+2$ choices), and on each work tape the contents of at most $S$ visited cells and the head position. This gives at most $|Q_{\mathcal A}|(L_{\rm in}+2)((S+2)|\Gamma_{\mathcal A}|^S)^{k_0}\le(L_{\rm in}+2)2^{C_{\rm TM}S}$ configurations for a suitable $C_{\rm TM}$. A halting deterministic computation never repeats a configuration.
\end{proof}

\paragraph{Stack-of-records discipline.}
Recursive procedures keep an explicit stack of activation records on work tape~1 and use further work tapes for arithmetic. Given a prime $q$ and $K\ge2$, an \emph{oracle} for tables $W_1,\dots,W_K$ modulo $q$ reads $u\in[K]$ and a setting $z_u$ written in its caller's record, returns $W_u(z_u)\bmod q$, and pops its own records on return. The \emph{own space} of a procedure using an oracle is the maximum over time of the total length of the records above its caller's record, excluding the records of oracle calls in progress. If a procedure of own space $s$ calls an oracle of own space $s'$, their combined own space is at most $s+s'$. Record headers are absorbed into a register budget of $c_r$ registers of $w$ bits per record.

\begin{lemma}[Elementary estimates]\label{ps:elem}
\begin{enumerate}[label=(\alph*)]
\item For integers $Q\ge0$ and $B_*\ge1$, $\sum_{s=0}^{B_*}\binom{Q}{s}\le\bigl(e(1+Q/B_*)\bigr)^{B_*}$.
\item Let $(t_i,\mu_i)_{i\in I}$ be finitely many pairs of integers with $0\le\mu_i\le t_i$, let $T\ge\sum_i t_i$ and $M_*\ge\sum_i\mu_i$ with $M_*\ge1$. Then
$\sum_{i}\bigl\lceil\log\binom{t_i}{\mu_i}\bigr\rceil\le|I|+M_*\log\bigl(e\max\{1,T/M_*\}\bigr)$.
\item For every integer $q_0\ge0$, $[q_0\text{ even}]=\sum_{s=0}^{q_0}\sigma_s\binom{q_0}{s}$, where $\sigma_0=1$ and $\sigma_s=(-1)^s2^{s-1}$ for $s\ge1$.
\item For a finite totally ordered set $\Gamma$ of size $t$ and $0\le\mu\le t$, ranking $\mu$-subsets of $\Gamma$ in colexicographic order is a bijection onto $\{0,\dots,\binom t\mu-1\}$; it and its inverse are computable in time $(t+2)^{O(1)}$ and space $O(t\log(t+2))$.
\end{enumerate}
\end{lemma}
\begin{proof}
(a) By Vandermonde, $\sum_{s\le B_*}\binom Qs\le\sum_s\binom Qs\binom{B_*}{B_*-s}=\binom{Q+B_*}{B_*}\le(e(Q+B_*)/B_*)^{B_*}$.
(b) Terms with $\mu_i=0$ vanish. For $\mu\ge1$, $\log\binom t\mu\le\phi(\mu,t):=\mu\log(et/\mu)$. The function $\phi$ is concave and positively homogeneous on $\{0<\mu\le t\}$, hence superadditive: $\phi(x)+\phi(y)=2\cdot\frac12(\phi(x)+\phi(y))\le2\phi(\frac{x+y}2)=\phi(x+y)$. So $\sum_{\mu_i\ge1}\phi(\mu_i,t_i)\le\phi(M,T')$ with $M=\sum\mu_i$ and $T'=\sum_{\mu_i\ge1}t_i\le T$. Since $\phi$ increases in $t$, and in $\mu$ on $\mu\le t$ (derivative $\log(t/\mu)\ge0$), we get $\phi(M,T')\le\phi(\min\{M_*,T\},T)\le M_*\log(e\max\{1,T/M_*\})$. Each ceiling adds at most $1$.
(c) $\sum_s\binom{q_0}{s}(-2)^s=(-1)^{q_0}$, so $[q_0\text{ even}]=\frac12(1+\sum_s\binom{q_0}s(-2)^s)=1+\sum_{s\ge1}\binom{q_0}{s}(-1)^s2^{s-1}$.
(d) The colexicographic rank of $\{\gamma_{i_1},\dots,\gamma_{i_\mu}\}$ ($i_1<\dots<i_\mu$) is $\sum_{r=1}^\mu\binom{i_r-1}{r}$; it is inverted greedily from $r=\mu$ down to $1$ using binomial coefficients of at most $t$ bits.
\end{proof}

\subsection{Statements quoted from~\texorpdfstring{\cite{Ant26}}{[Ant26]} and prime bounds}\label{ps:sec-ext}

Definition~\ref{ps:def-ant} and Facts~\ref{ps:fact-group}--\ref{ps:fact-heis} are quoted from~\cite{Ant26}, with notation adapted; each carries the location of its source. Two parts of~\cite{Ant26} are not used: the time bounds of its Definition~2 and Definition~7(c), which we replace by the space-bounded evaluation of Lemma~\ref{ps:pspace}, and its Lemma~13, which we reprove as Lemma~\ref{ps:checkfam} in the form we need.

\begin{definition}[Factorizations, networks, cliques, and pieces; {\cite[Definitions 1--3 and 7]{Ant26}}]\label{ps:def-ant}
\begin{enumerate}
\item[(a)] A function $F : X \times X' \to \psZ$ \emph{factors through $c \ge 0$ bits} if there exist $f : X \times \{0,1\}^c \to \psZ$ and $f' : X' \times \{0,1\}^c \to \psZ$ such that $F(z, z') = \sum_{\theta \in \{0,1\}^c} f(z, \theta) f'(z', \theta)$ for all $(z, z') \in X \times X'$. If $F_1, F_2$ factor through $c_1, c_2$ bits, their product $F_1 F_2$ factors through $c_1 + c_2$ bits by concatenating $\theta = (\theta_1, \theta_2)$. For any $\pi : X \to \{0,1\}^c$ and $\pi' : X' \to \{0,1\}^c$, the equality indicator $[\pi(z) = \pi'(z')]$ factors through $c$ bits via $f(z, \theta) = [\pi(z) = \theta]$ and $f'(z', \theta) = [\pi'(z') = \theta]$; any $F : \{0,1\}^{2\lambda} \times X' \to \psZ$ factors through $2\lambda$ bits via $f(z, \theta) = [z = \theta]$ and $f'(z', \theta) = F(\theta, z')$.
\item[(b)] A \emph{network} on a finite node set $J$ with parameter $P \ge 1$ consists of setting sets $S_a \subseteq \{0,1\}^{P_a}$ ($P_a \le P$) and node weights $W_a : S_a \to \psZ$ for each $a \in J$, together with an edge function $\Psi_{a,b} : S_a \times S_b \to \psZ$, a symmetric nonnegative integer capacity $c_{a,b} = c_{b,a} \ge 0$, and a factorization $(f_{a,b}, f_{b,a})$ of $\Psi_{a,b}$ through $c_{a,b}$ bits for each unordered pair $\{a, b\} \subseteq J$, satisfying $\sum_{b \in J \setminus \{a\}} c_{a,b} \le P$ for every $a \in J$. (The auxiliary bounds $B, \tau$ of~\cite[Definition~2]{Ant26} concern running time there and are unused here.) The \emph{value} of the network is
\[
Z = \sum_{(z_a)_{a \in J} \in \prod_{a \in J} S_a} \prod_{a \in J} W_a(z_a) \prod_{\{a,b\} \subseteq J} \Psi_{a,b}(z_a, z_b),
\]
and its \emph{total} is $U = \sum_{a \ne b} c_{a,b}$ (summed over ordered pairs $(a,b)$ with $a \ne b$), so $U \le |J| P$.
\item[(c)] For integers $K \ge 2$ and $\lambda \ge 1$, the \emph{$(K, \lambda)$-clique} with tables $W_1, \dots, W_K : (\{0,1\}^\lambda)^{K-1} \to \psZ$ is the network on $[K]$ with $S_u = (\{0,1\}^\lambda)^{K-1}$ (writing $z_u = (z_u(u'))_{u' \ne u}$) and $\Psi_{u, u'}(z_u, z_{u'}) = [z_u(u') = z_{u'}(u)]$ ($c_{u,u'} = \lambda$). Its value equals the sum, over all edge assignments $(s_{\{u,u'\}})_{\{u,u'\} \subseteq [K]} \in (\{0,1\}^\lambda)^{\binom{K}{2}}$, of $\prod_{u=1}^K W_u\bigl((s_{\{u,u'\}})_{u' \ne u}\bigr)$.
\item[(d)] For $\frac{1}{2} \le \rho < 1$ and an integer $c \ge 1$, \emph{pieces with parameters $(\rho, c)$} assign to every integer $\lambda \ge 1$ an integer $d \ge 1$, a finite integer index set $I$, and functions $A_s : (\{0,1\}^\lambda)^4 \to \psZ$ ($s \in I$) such that:
\begin{enumerate}
\item[(i)] $\sum_{s \in I} A_s(x, y, u, v) = d \, [x = v][y = u]$ for all $x, y, u, v \in \{0,1\}^\lambda$;
\item[(ii)] each $A_s$ factors row-wise (as a function of $(x, y)$ and $(u, v)$) through $c^{\mathrm{row}}_s$ bits and column-wise (as a function of $(x, u)$ and $(y, v)$) through $c^{\mathrm{col}}_s$ bits, with $c^{\mathrm{row}}_s + c^{\mathrm{col}}_s \le 4\rho\lambda + c\log(2\lambda)$.
\end{enumerate}
(Part~(c) of~\cite[Definition~7]{Ant26} concerns evaluation time and is replaced here by Lemma~\ref{ps:pspace}.)
\end{enumerate}
\end{definition}

For a network on $[g]$ and $K \ge 2$, a \emph{grouping} is a map $\chi : [g] \to [K]$ with groups $G_\gamma = \chi^{-1}(\gamma)$ and cut capacities $Y_{\gamma, \gamma'} = \sum_{a \in G_\gamma, b \in G_{\gamma'}} c_{a,b}$ for $\gamma \ne \gamma'$.

\begin{fact}[Groupings and clique equivalence; {\cite[Lemma~1 and Lemma~8(ii), eq.~(26)]{Ant26}}]\label{ps:fact-group}
\begin{enumerate}
\item[(a)] If $g = 3 K^8$, every network on $[g]$ (in the sense of Definition~\ref{ps:def-ant}(b)) admits a grouping $\chi : [g] \to [K]$ satisfying $|G_\gamma| \le 2g/K$ for all $\gamma \in [K]$ and $Y_{\gamma, \gamma'} \le (U + gP/K)/K^2$ for all $\gamma \ne \gamma'$.
\item[(b)] If $K, g \ge 2$, $K \mid g$, $c_{a,b} \le P/g$ for all $a \ne b$, $0 < \zeta \le 1$, and $2\zeta^2 g \ge K \ln(2gK)$, then every network on $[g]$ admits a grouping $\chi : [g] \to [K]$ satisfying $|G_\gamma| \le 2g/K$ for all $\gamma \in [K]$ and $Y_{\gamma, \gamma'} \le \lceil (U + 2\zeta g P)/K^2 \rceil$ for all $\gamma \ne \gamma'$.
\item[(c)] Given a network on $[g]$, a grouping $\chi : [g] \to [K]$, and an integer $L \ge 1$ with $Y_{\gamma, \gamma'} \le L$ for all $\gamma \ne \gamma'$, fix for each pair $\{\gamma, \gamma'\}$ an ordering of the pairs $\{a, b\}$ ($a \in G_\gamma, b \in G_{\gamma'}$), packing their $c_{a,b}$-bit blocks consecutively into $\{1,\dots,L\}$ and calling the remaining $L - Y_{\gamma,\gamma'}$ positions \emph{appended}. For $\Theta : [K] \setminus \{\gamma\} \to \{0,1\}^L$, write $\theta_{a,b}$ for the block of $\{a, b\}$ inside $\Theta(\chi(b))$ and define
\begin{equation}\label{ps:eq-clique-table}
\widetilde W_\gamma(\Theta) = [\text{all appended bits are } 0]
\sum_{(z_a)_{a \in G_\gamma}} \prod_{a \in G_\gamma} W_a(z_a)
\prod_{\{a,b\} \subseteq G_\gamma} \Psi_{a,b}(z_a, z_b)
\prod_{\substack{a \in G_\gamma \\ b \notin G_\gamma}} f_{a,b}(z_a, \theta_{a,b}).
\end{equation}
Then the value of the $(K, L)$-clique with tables $\widetilde W_1, \dots, \widetilde W_K$ equals the value $Z$ of the network.
\end{enumerate}
\end{fact}

\begin{fact}[One level of piece contraction; {\cite[Proposition~3, eqs.~(34)--(36), and proof of Theorem~A(b) up to eq.~(41)]{Ant26}}]\label{ps:fact-level}
Given pieces with parameters $(\rho, c)$ satisfying $c^{\mathrm{row}}_s, c^{\mathrm{col}}_s \le 2\lambda$, let $g \ge 2$ and consider a $(g^2, \lambda)$-clique with value $Z$ and node set identified with $[g]^2$. Let $\mathcal{R}$ be the set of rectangles $\{a < a'\} \times \{j < j'\} \subseteq \binom{[g]}{2}^2$ ($|\mathcal{R}| = \binom{g}{2}^2 \le g^4/4$), with diagonal edge strings $x_q = z_{(a,j)}((a',j'))$, $y_q = z_{(a,j')}((a',j))$, $u_q = z_{(a',j)}((a,j'))$, $v_q = z_{(a',j')}((a,j))$ on $q \in \mathcal{R}$, and put $N = g^4 \lambda$. Then:
\begin{enumerate}
\item[(a)] $d^{|\mathcal{R}|} Z = \sum_{\iota : \mathcal{R} \to I} Z_\iota$, where $Z_\iota$ is obtained from the clique sum by replacing the two diagonal edge indicators of every rectangle $q \in \mathcal{R}$ with $A_{\iota(q)}(x_q, y_q, u_q, v_q)$ and keeping all straight edges (within a row or within a column).
\item[(b)] For each $\iota : \mathcal{R} \to I$, $Z_\iota$ equals the value of the \emph{row network} on $[g]$ (node $a$ holds $(z_{(a,j)})_{j \in [g]}$ of $g(g^2-1)\lambda$ bits; $W_a$ is the product of row $a$'s table values and intra-row straight-edge indicators; $\Psi_{a,a'}$ is the product of the $g$ inter-row straight-edge indicators and the factors $A_{\iota(q)}$ over the $\binom{g}{2}$ rectangles with rows $\{a, a'\}$, factored row-wise through $c_{a,a'} = g\lambda + \sum_{q \text{ on rows } \{a,a'\}} c^{\mathrm{row}}_{\iota(q)} \le g^2 \lambda$ bits) and likewise equals the value of the \emph{column network} on $[g]$ (with $c^{\mathrm{col}}$). Both satisfy Definition~\ref{ps:def-ant}(b) with $P = g^3 \lambda$, so $g P = N$ and $c_{a,a'} \le P/g$.
\item[(c)] The totals $U^{\mathrm{row}}, U^{\mathrm{col}}$ of the row and column networks satisfy $\min\{U^{\mathrm{row}}, U^{\mathrm{col}}\} \le N(\rho + 1/g) + \frac{c}{4} g^4 \log(2\lambda)$.
\end{enumerate}
\end{fact}

\paragraph{Heisenberg vertex-operator pieces (\cite[Appendix~B]{Ant26}).}
Let $V = \mathbb{Q}[t_1, t_2, \dots]$. A \emph{partition} $\mu$ of weight $E = |\mu| \ge 0$ is a finite multiset of positive integers summing to $E$, with multiplicity $\psmult_k(\mu)$ of part $k$, monomial $t^\mu = \prod_i t_{\mu_i}$, coefficient functional $[t^\mu] f$, graded piece $V_E = \mathrm{span}\{t^\mu : |\mu| = E\}$, and partition count $p(E) = \dim V_E$ ($p(0) = 1$, $p(E) = 0$ for $E < 0$). For $k \ge 1$, set $\nabla_{-k} f = t_k f$ and $\nabla_k f = k \, \partial f / \partial t_k$. For $k \in \psZ$ and $j \ge 0$, write $\binom{k}{j} = k(k-1)\cdots(k-j+1)/j!$ (and $\binom{k}{j} = 0$ for $j < 0$). For a monomial $a = t^\nu$ with parts $\nu_1, \dots, \nu_\ell$ (equal parts distinguished by index) and $r \in \psZ$, define~\cite[eq.~(47)]{Ant26}:
\begin{equation}\label{ps:eq-ant47}
a[r] = \sum_{\substack{(k_1,\dots,k_\ell) \in (\psZ \setminus \{0\})^\ell \\ \sum_{i=1}^\ell k_i = -r}} \prod_{i=1}^\ell \binom{-k_i - 1}{\nu_i - 1} \cdot \prod_{i : k_i < 0} \nabla_{k_i} \cdot \prod_{i : k_i > 0} \nabla_{k_i},
\end{equation}
where the differentiations ($k_i > 0$) act before the multiplications ($k_i < 0$), extended $\mathbb{Q}$-linearly to $V$. For $h \ge 1$, $b \in V_h$, and $a = \sum_{h'=0}^h \bar a_{h'}$ ($\bar a_{h'} \in V_{h'}$), define $a\langle i \rangle = \sum_{h'=0}^h \binom{h'+h}{i} \bar a_{h'}$ and $Q_s(a, b) = \sum_{i=0}^{2h} (-1)^i a\langle i \rangle[s - h + i] \, b[h - s - i]$~\cite[eq.~(48)]{Ant26}. Put $y_n = \sum_{j=1}^n \binom{n}{j} t_j$, and for a partition $\mu$ of $h$ set $a_\mu = \prod_i (-1)^{\mu_i - 1} y_{\mu_i}$ and $b_\mu = (h! / z_\mu) t^\mu$, where $z_\mu = \prod_{k \ge 1} k^{\psmult_k(\mu)} \psmult_k(\mu)!$ divides $h!$~\cite[Lemma~10]{Ant26}.

\begin{fact}[Heisenberg pieces; {\cite[(O1), Lemma~9(b,c), Lemma~10, Theorem~B and eqs.~(53)--(56)]{Ant26}}]\label{ps:fact-heis}
Let $\lambda \ge 1$, let $h \ge 2$ be an integer with $p(h) \ge 2^\lambda$, and let $x \mapsto \mu(x)$ be any injective map from $\{0,1\}^\lambda$ into the partitions of $h$. (The source numbers the partitions of $h$ lexicographically; the identities below use only that $\mu$ is injective.) Set $I = \{-2h, \dots, 2h\}$, $d = h!$, and $A_s(x, y, u, v) = [t^{\mu(u)}] \, Q_s\bigl(a_{\mu(x)}, b_{\mu(v)}\bigr) t^{\mu(y)}$. Then:
\begin{enumerate}
\item[(a)] $a[r]$ maps $V_E$ into $V_{E+r}$ and preserves $\psZ[t_1, t_2, \dots]$; moreover $\sum_{s \in I} A_s(x, y, u, v) = h! \, [x = v][y = u]$.
\item[(b)] Writing $a = a_{\mu(x)}$ and $b = b_{\mu(v)}$,
\begin{align}
A_s(x, y, u, v) &= \sum_{i=0}^{2h} \sum_{|\sigma| = s + i} (-1)^i \, \bigl([t^\sigma] \, a\langle i \rangle[s - h + i] t^{\mu(y)}\bigr) \cdot \bigl([t^{\mu(u)}] \, b[h - s - i] t^\sigma\bigr),\label{ps:eq-ant54}\\
A_s(x, y, u, v) &= \sum_{i=0}^{2h} \sum_{|\sigma| = 2h - s - i} (-1)^i \, \bigl([t^{\mu(u)}] \, a\langle i \rangle[s - h + i] t^\sigma\bigr) \cdot \bigl([t^\sigma] \, b[h - s - i] t^{\mu(y)}\bigr),\label{ps:eq-ant55}
\end{align}
with all matrix entries integers and term counts $R^{\mathrm{row}}_s = \sum_{i=0}^{2h} p(s + i)$ and $R^{\mathrm{col}}_s = \sum_{i=0}^{2h} p(2h - s - i)$.
\item[(c)] If $h$ is the least integer $\ge 2$ with $p(h) \ge 2^\lambda$, there is an absolute integer constant $c_B \ge 1$ such that $\lceil \log R^{\mathrm{row}}_s \rceil + \lceil \log R^{\mathrm{col}}_s \rceil \le 2\sqrt{2} \, \lambda + c_B \log(2\lambda)$ for all $s \in I$.
\end{enumerate}
\end{fact}

\begin{fact}[Primes in dyadic intervals; {\cite[eq.~(3.16)]{RosserSchoenfeld1962}} and {\cite{Erdos1932}}]\label{ps:fact-primes}
Chebyshev's function $\vartheta(x) = \sum_{p \le x \text{ prime}} \ln p$ satisfies $\vartheta(x) > x(1 - 1/\ln x)$ for all $x \ge 41$~\cite[eq.~(3.16)]{RosserSchoenfeld1962} and $\vartheta(x) < x \ln 4$ for all $x \ge 1$~\cite{Erdos1932}. Consequently, for every real $Y \ge 123$,
\[
\sum_{p \in (Y, 2Y] \text{ prime}} \ln p = \vartheta(2Y) - \vartheta(Y) > Y\!\left(2 - \ln 4 - \frac{2}{\ln(2Y)}\right) \ge Y\!\left(2 - \ln 4 - \frac{2}{\ln 246}\right) > \frac{Y}{4},
\]
since $\ln 4 < 1.3863$ and $\ln 246 > 5.505$; thus $\prod_{p \in (Y, 2Y] \text{ prime}} p > e^{Y/4}$.
\end{fact}

\subsection{Space-bounded evaluation of networks}\label{ps:sec-clq}

The algorithm of~\cite[Theorem~A]{Ant26} evaluates $(K,\lambda)$-cliques in time $2^{e_\ell K_\ell^2\lambda}$ up to lower-order factors, but it stores tables. We need the same exponent as a \emph{space} bound, so that the whole algorithm runs in polynomial space by Lemma~\ref{ps:halt}. This subsection gives such an evaluator. Only Definition~\ref{ps:def-ant} and Facts~\ref{ps:fact-group}--\ref{ps:fact-heis} are assumed.

\paragraph{Partition codes.}
For an integer $z\ge1$, the Elias gamma code $\gamma(z)$ is $\lfloor\log z\rfloor$ zeros followed by the binary expansion of $z$; it has length $2\lfloor\log z\rfloor+1$, and concatenations parse uniquely. A partition $\sigma$ of weight $E$ with distinct parts $d_1<\dots<d_K$ of multiplicities $m_j\ge1$ is encoded by $\psenc(\sigma)=\gamma(K+1)\gamma(d_1)\gamma(m_1)\gamma(d_2-d_1)\gamma(m_2)\cdots\gamma(d_K-d_{K-1})\gamma(m_K)$.

\begin{lemma}[Partition codes]\label{ps:partcodes}
\begin{enumerate}[label=(\alph*)]
\item For every partition $\sigma$ of $E\ge1$, $|\psenc(\sigma)|\le18\sqrt E+1$ and $\sum_{j=1}^K\lceil\log(m_j+1)\rceil\le6\sqrt E$.
\item Order $\{0,1\}^*$ by length and then lexicographically ($\prec$), and let $N_E(\sigma)=\#\{\sigma'\vdash E:\psenc(\sigma')\prec\psenc(\sigma)\}$. There are an absolute constant $C_0$ and halting deterministic procedures computing $p(E)$, computing $N_E(\sigma)$ from $(E,\psenc(\sigma))$, and computing $\psenc(\sigma)$ from $(E,N_E(\sigma))$, each in work space $C_0(\sqrt E+\log(E+2))$.
\end{enumerate}
\end{lemma}
\begin{proof}
(a) Distinctness gives $K(K+1)/2\le E$, so $K\le\sqrt{2E}$. If reals $x_1,\dots,x_K\ge1$ satisfy $\sum_r rx_r\le E$, then concavity of $\ln$ at $\sqrt E/r$ gives $\ln x_r\le\ln(\sqrt E/r)+rx_r/\sqrt E-1$. Summing and using $K!\ge(K/e)^K$ gives $\sum_r\ln x_r\le K\ln(e\sqrt E/K)+\sqrt E-K\le2\sqrt E$, because $y\mapsto y\ln(e\sqrt E/y)$ is at most $\sqrt E$. Apply this to $x_j=m_j$ (as $\sum_jjm_j\le E$) and to $x_r=d_{K-r+1}-d_{K-r}$ (as $\sum_{j}(K-j+1)(d_j-d_{j-1})=\sum_jd_j\le E$). Hence $|\psenc(\sigma)|\le2\log(K+1)+1+\sum_j(2\log(d_j-d_{j-1})+2\log m_j+2)\le8(\log e)\sqrt E+4K+1<18\sqrt E+1$, and similarly $\sum_j\lceil\log(m_j+1)\rceil\le(2\log e+2\sqrt2)\sqrt E<6\sqrt E$.
(b) Enumerate all strings of length at most $18\sqrt E+1$ in $\prec$-order, test each for being a valid code of a partition of $E$ by one left-to-right scan with $O(1)$ counters of $O(\log(E+2))$ bits, and count.
\end{proof}

\paragraph{Explicit matrix entries.}
Fix a commutative ring $\mathcal A$. For $\varphi:\psZ_{\ge1}\times(\psZ\setminus\{0\})\to\mathcal A$, a partition $\nu$ with parts $\nu_1,\dots,\nu_\ell$ ($\ell\ge1$), and $r\in\psZ$, define on $\mathcal A[t_1,t_2,\dots]$
\[
\nu^\varphi[r]=\sum_{\substack{(k_1,\dots,k_\ell)\in(\psZ\setminus\{0\})^\ell\\ \sum_ik_i=-r}}\prod_{i=1}^\ell\varphi(\nu_i,k_i)\cdot\prod_{i:k_i<0}\nabla_{k_i}\cdot\prod_{i:k_i>0}\nabla_{k_i}.
\]
For $\varphi_b(n,k)=\binom{-k-1}{n-1}$, $\nu^{\varphi_b}[r]=(t^\nu)[r]$ by~\eqref{ps:eq-ant47}. Multiset operations $\subseteq,\cap,-,\uplus$ act on multiplicities, and $-\beta$ negates every element of $\beta$. Let $\Theta^\varphi_\nu(\kappa)=\sum\prod_{i=1}^\ell\varphi(\nu_i,k_i)$, summed over all sequences in $(\psZ\setminus\{0\})^\ell$ whose multiset of entries is $\kappa$ ($0$ if $|\kappa|\ne\ell$). For $\alpha\subseteq\sigma$, put $D(\alpha,\sigma)=\prod_{k\ge1}k^{\psmult_k(\alpha)}\psmult_k(\sigma)!/(\psmult_k(\sigma)-\psmult_k(\alpha))!$.

\begin{lemma}[Explicit vertex-operator entries]\label{ps:entries}
\begin{enumerate}[label=(\alph*)]
\item For partitions $\sigma,\pi$: $[t^\pi]\,\nu^\varphi[r]t^\sigma=0$ if $|\pi|\ne|\sigma|+r$, and otherwise it equals $\sum_{\gamma\subseteq\sigma\cap\pi}D(\sigma-\gamma,\sigma)\,\Theta^\varphi_\nu\bigl((\sigma-\gamma)\uplus-(\pi-\gamma)\bigr)$.
\item If $\kappa$ has $\ell$ elements with distinct values $c\in C$ of multiplicities $m_c\ge1$, and $\prod_cm_c!$ is a unit of $\mathcal A$, then
\[
\Theta^\varphi_\nu(\kappa)=\Bigl(\prod_{c\in C}m_c!\Bigr)^{-1}\sum_{(s_c)\in\prod_c\{0,\dots,m_c\}}\prod_{c\in C}(-1)^{m_c-s_c}\binom{m_c}{s_c}\prod_{n:\psmult_n(\nu)\ge1}\Bigl(\sum_{c\in C}\varphi(n,c)s_c\Bigr)^{\psmult_n(\nu)}.
\]
\item For a partition $\mu$ of $h\ge1$ let $\varepsilon_\mu=\prod_i(-1)^{\mu_i-1}$ and $\varphi_u(n,k)=\sum_{j=1}^n\binom nj\binom{-k-1}{j-1}(1+u)^j\in\psZ[u]$. Then $[t^\pi]\,a_\mu\langle i\rangle[r]t^\sigma=[u^i]G(u)$ with $G(u):=\varepsilon_\mu(1+u)^h[t^\pi]\,\mu^{\varphi_u}[r]t^\sigma\in\psZ[u]$ of degree at most $2h$. For every prime $q$ with $q-1>\max\{\deg G,i\}$, $[u^i]G\equiv-\sum_{u_0\in\psFq^*}G(u_0)u_0^{-i}\pmod q$.
\end{enumerate}
\end{lemma}
\begin{proof}
(a) Let a sequence $(k_i)$ have multiset $\alpha$ of positive entries and multiset $\beta$ of absolute values of negative entries. Then $\prod_{k_i<0}\nabla_{k_i}\prod_{k_i>0}\nabla_{k_i}t^\sigma=[\alpha\subseteq\sigma]D(\alpha,\sigma)t^{(\sigma-\alpha)\uplus\beta}$. This is a multiple of $t^\pi$ iff $\gamma:=\sigma-\alpha\subseteq\sigma\cap\pi$ and $\beta=\pi-\gamma$; then $\sum_ik_i=|\sigma|-|\pi|$ and the multiset of the sequence is $(\sigma-\gamma)\uplus-(\pi-\gamma)$. Group the sequences by $\gamma$.
(b) $\Theta^\varphi_\nu(\kappa)$ is the coefficient of $\prod_cY_c^{m_c}$ in $\prod_{i=1}^\ell\sum_{c\in C}\varphi(\nu_i,c)Y_c$. For a monomial $\prod_cY_c^{e_c}$ of total degree $\ell$, $\sum_{s_c=0}^{m_c}(-1)^{m_c-s_c}\binom{m_c}{s_c}s_c^{e_c}$ is $0$ if $e_c<m_c$ and $m_c!$ if $e_c=m_c$; a monomial of degree $\ell=\sum m_c$ with some $e_c>m_c$ has another $e_{c'}<m_{c'}$.
(c) Expand $a_\mu=\varepsilon_\mu\sum_{(j_p)}\prod_p\binom{\mu_p}{j_p}t^{(j_p)}$ ($1\le j_p\le\mu_p$) and use $\binom{h+\sum_pj_p}{i}=[u^i](1+u)^h\prod_p(1+u)^{j_p}$. Exchanging finite sums, the $(j_p)$-sum factors into $\prod_p\varphi_u(\mu_p,k_p)$, and $\deg G\le h+\sum_p\mu_p=2h$. Over $\psFq$, $\sum_{u_0\in\psFq^*}u_0^{m-i}$ is $q-1\equiv-1$ if $m=i$ and $0$ for $0\le m\le\deg G<q-1$, $m\ne i$.
\end{proof}

\paragraph{The pieces used.}
For $\lambda\ge1$, let $h=h(\lambda)$ be the least integer $\ge2$ with $p(h)\ge2^\lambda$. Then $h\le4\lambda^2$, because the subsets of $\{2,\dots,\lambda+1\}$ padded with parts $1$ give $2^\lambda$ distinct partitions of $4\lambda^2$. Map $x\in\{0,1\}^\lambda$ (read as an integer) to the partition $\mu(x)\vdash h$ with $N_h(\mu(x))=x$. Every partition in~\eqref{ps:eq-ant54}--\eqref{ps:eq-ant55} has weight at most $4h\le16\lambda^2$, and $|I|=4h+1$. Put $c^{\rm row}_s=\min\{2\lambda,\lceil\log R^{\rm row}_s\rceil\}$ and $c^{\rm col}_s=\min\{2\lambda,\lceil\log R^{\rm col}_s\rceil\}$. Factorize $A_s$ row-wise via~\eqref{ps:eq-ant54}, indexing $(i,\sigma)$ by $\theta=\sum_{i'<i}p(s+i')+N_{s+i}(\sigma)$ and setting both factors to $0$ for $R^{\rm row}_s\le\theta<2^{c^{\rm row}_s}$, when $\lceil\log R^{\rm row}_s\rceil\le2\lambda$; otherwise use the trivial $2\lambda$-bit factorization of Definition~\ref{ps:def-ant}(a). Do the same column-wise via~\eqref{ps:eq-ant55}. By Fact~\ref{ps:fact-heis} these are pieces with parameters $(1/\sqrt2,c_B)$ and $d=h!$.

\begin{lemma}[Space-bounded piece evaluator]\label{ps:pspace}
There is an absolute constant $C_P\ge1$ such that for all $\lambda\ge1$, primes $q\ge2h(\lambda)+3$ and $w\ge\max\{\lceil\log q\rceil,2\lceil\log(\lambda+1)\rceil+8\}$, halting deterministic procedures compute $h(\lambda)$, $c^{\rm row}_s$, $c^{\rm col}_s$, $d\bmod q$, and every value of $A_s$ and of its four factorization functions modulo $q$, in work space $C_P(\lambda+w)$.
\end{lemma}
\begin{proof}
All partitions involved have weight $E\le16\lambda^2$, so Lemma~\ref{ps:partcodes} ranks and unranks them, and computes $h(\lambda)$, $R^{\rm row}_s$, $R^{\rm col}_s$, the capped widths and $h!\bmod q$, in $O(\lambda+w)$ bits. Since $q>h$, all integers in $[1,h]$ are invertible modulo $q$. To evaluate $[t^\pi]\,b_\nu[r]t^\sigma=(h!z_\nu^{-1})[t^\pi]\,\nu^{\varphi_b}[r]t^\sigma\bmod q$, loop over $\gamma\subseteq\sigma\cap\pi$, stored with one field of $\lceil\log(\psmult_k(\sigma)+1)\rceil$ bits per distinct part (at most $24\lambda$ bits by Lemma~\ref{ps:partcodes}(a)), and evaluate $\Theta^{\varphi_b}_\nu$ by Lemma~\ref{ps:entries}(b) with an $s$-vector of at most $48\lambda$ bits (all $m_c\le h<q$). To evaluate $[t^\pi]\,a_\mu\langle i\rangle[r]t^\sigma\bmod q$, loop over $u_0\in\psFq^*$ and apply Lemma~\ref{ps:entries}(c), noting $\deg G\le2h<q-1$ and $i\le2h$. Finally, $A_s\bmod q$ is evaluated directly from~\eqref{ps:eq-ant54}, looping over $i$ and the ranked partitions of $s+i$.
\end{proof}

\paragraph{Parameters.}
Fix an integer $x_0\ge18$ with $2^{x_0}\ge C_P+c_B+8$ and $x^{\log(c_B+2)}\le2^x$ for all real $x\ge x_0$, and as in~\cite[eq.~(40)]{Ant26} set
\[
K_0=2^{x_0},\qquad\zeta_\ell=2^{-\ell-5},\qquad g_\ell=2^{3\ell+x_0}K_\ell,\qquad K_{\ell+1}=g_\ell^2\qquad(\ell\ge0).
\]

\begin{lemma}[Parameter sequence]\label{ps:K}
For all $\ell\ge0$:
(a) $\log K_\ell=(3x_0+6)2^\ell-6\ell-2x_0-6$, $\log K_{\ell+1}\le4\log K_\ell$, $2^\ell\le\log K_\ell$, and $K_\ell\ge2^{18(\ell+1)}$;
(b) with $e_0=\frac12+\frac1{K_0}$ and $e_{\ell+1}=(\frac1{\sqrt2}+3\zeta_\ell)e_\ell+\frac3{K_\ell}$, we have $e_\ell\le0.83\,(1/\sqrt2)^\ell\le1$.
\end{lemma}
\begin{proof}
(a) With $x_\ell=\log K_\ell$ we have $x_{\ell+1}=2(3\ell+x_0+x_\ell)$, and the formula follows by induction. Then $4x_\ell-x_{\ell+1}=(6x_0+12)(2^\ell-1)-18\ell\ge0$, and $x_\ell\ge60\cdot2^\ell-6\ell-42\ge\max\{18(\ell+1),2^\ell\}$.
(b) With $\rho=1/\sqrt2$ and $y_\ell=e_\ell\rho^{-\ell}$ we get $y_{\ell+1}\le(1+2^{-\ell-2})y_\ell+3\cdot2^{\ell+1}/K_\ell$. Using $\prod_j(1+2^{-j-2})\le e^{1/2}$ and $K_j\ge2^{18(j+1)}$, $y_\ell\le e^{1/2}(\frac12+2^{-18}+\sum_{j\ge0}6\cdot2^j2^{-18(j+1)})<0.83$.
\end{proof}

\begin{proposition}[Space-bounded Heisenberg clique recursion]\label{ps:clq}
Put $C_U=c_B+2$. There is an absolute constant $D\ge4$ such that for every $\ell\ge0$ a deterministic procedure ${\rm CLQ}_\ell$ does the following. Given $\lambda\ge1$, a prime $q\ge32(C_U^\ell K_\ell^2\lambda)^2+3$, a register width $w\ge\lceil\log q\rceil$, and a halting oracle for tables $W_1,\dots,W_{K_\ell}$ modulo $q$, it halts and returns the value of the $(K_\ell,\lambda)$-clique modulo $q$, in own space at most
\[
s_\ell(\lambda)=e_\ell K_\ell^2\lambda+DK_\ell^2\bigl(\log(\lambda+1)+w\bigr).
\]
\end{proposition}
\begin{proof}
Let $c_r\ge1$ bound the number of $w$-bit registers per activation record, and set $D=\max\{4c_r,c_B+4+4C_P\}$.

For $\ell=0$, ${\rm CLQ}_0$ loops over all edge-string tuples in $(\{0,1\}^\lambda)^{\binom{K_0}2}$, copies each node's $(K_0-1)\lambda$-bit setting into its record to query the oracle, and accumulates the sum of products modulo $q$. Its own space is at most $(\frac12+\frac1{K_0})K_0^2\lambda+c_rw\le s_0(\lambda)$.

For $\ell\to\ell+1$ write $K=K_\ell$, $g=g_\ell$, $\zeta=\zeta_\ell$, $N=g^4\lambda$. Since $w\ge\lceil\log q\rceil$ and $q\ge32(C_U^{\ell+1}g^4\lambda)^2+3$, a register holds every integer of absolute value at most $C_Ug^4\lambda$; this covers $U$, $L$, the capacities and the block offsets used below, and gives $w\ge5+2\log\lambda+8\log g\ge2\lceil\log(\lambda+1)\rceil+8$. Since moreover $q\ge32\lambda^2+3\ge2h(\lambda)+3$, Lemma~\ref{ps:pspace} applies. ${\rm CLQ}_{\ell+1}$ loops over all $\iota:\mathcal R\to I$ and keeps a running sum $\Sigma\bmod q$:
\begin{enumerate}
\item Compute $U^{\rm row},U^{\rm col}$ via Lemma~\ref{ps:pspace} and Fact~\ref{ps:fact-level}(b), choose the network of smaller total $U$, and set $L=\lceil(U+2\zeta N)/K^2\rceil$.
\item Loop over $\chi:[g]\to[K]$ to find the first grouping with $|G_\gamma|\le2g/K$ and $Y_{\gamma,\gamma'}\le L$. It exists by Fact~\ref{ps:fact-group}(b): $K\mid g$, $c_{a,a'}\le P/g$, and $\ln(2gK)\le(\ln2)\log K_{\ell+1}\le1.4(3x_0+6)2^\ell\le2^{\ell+x_0-9}$, so $2\zeta^2g=2^{\ell+x_0-9}K\ge K\ln(2gK)$.
\item Call ${\rm CLQ}_\ell(L,q,w)$ with the oracle $\widetilde W$ that evaluates~\eqref{ps:eq-clique-table} modulo $q$: it loops over $(z_a)_{a\in G_\gamma}$ (fewer than $2N/K$ bits), copies single-node settings (fewer than $N/g^2$ bits) to query the given oracle, and computes piece and factorization entries by Lemma~\ref{ps:pspace}. Add the result to $\Sigma$.
\item Return $\Sigma\cdot(d^{|\mathcal R|})^{-1}\bmod q$, with $d=h(\lambda)!$ invertible since $q>h(\lambda)$.
\end{enumerate}
By Fact~\ref{ps:fact-level}(c), $1/g\le\zeta$, $\rho+3\zeta\le1$, $\log(2\lambda)\le\lambda$ and $K^2\le g^4\lambda$, we get $K^2L\le U+2\zeta N+K^2\le(\rho+3\zeta)N+\frac{c_B}4g^4\log(2\lambda)+K^2\le C_UK_{\ell+1}^2\lambda$. So $32(C_U^\ell K^2L)^2+3\le q$ and the recursive call is legal. Correctness follows from Facts~\ref{ps:fact-group}(c) and~\ref{ps:fact-level}(a,b). All loops are finite.

For the space, put $\Lambda=\log(\lambda+1)+w\ge8$. Steps~1 and~2 run before Step~3 and use less space than it, so it suffices to bound Step~3. Since $|I|\le16\lambda^2+1$, the loop variable $\iota$ uses $|\mathcal R|\lceil\log|I|\rceil\le g^4\Lambda$ bits. During Step~3 the combined own space of ${\rm CLQ}_{\ell+1}$, of $\widetilde W$ (at most $2N/K+N/g^2+C_P(\lambda+w)+c_rw$) and of ${\rm CLQ}_\ell(L)$ is at most $(e_\ell(\rho+3\zeta)+3/K)N+E=e_{\ell+1}N+E$. Here we used $N/g^2+C_P\lambda\le N/K$, valid since $g\ge2^{x_0}K$ and $2^{x_0}\ge C_P+2$. Using $L+1\le2C_Ug^4(\lambda+1)$, $e_\ell\le1$ and $g\ge2^{36}$,
\begin{multline*}
E\le\tfrac{c_B}4g^4\log(2\lambda)+K^2+DK^2(\Lambda+\log(2C_U)+4\log g)+g^4\Lambda\\+g(\log K+1)+(2c_r+C_P)w\le Dg^4\Lambda=DK_{\ell+1}^2\Lambda.
\end{multline*}
\end{proof}

\begin{corollary}\label{ps:clq-hyp}
The procedures ${\rm CLQ}_\ell$ satisfy Hypothesis~\ref{hyp:space} with $C_{\rm g}=4$, $e_\ell$ replaced by $0.83\cdot2^{-\ell/2}$, and $C_0=\max\{4,D\}$. This proves Proposition~\ref{prop:ant-space}.
\end{corollary}
\begin{proof}
By Lemma~\ref{ps:K}(a), $K_0\ge2^{18}$, $\log K_{\ell+1}\le4\log K_\ell$ and $2^\ell\le\log K_\ell$, $K_{\ell+1}=2^{6\ell+2x_0}K_\ell^2>K_\ell$, and by Lemma~\ref{ps:K}(b) the numbers $0.83\cdot2^{-\ell/2}\le1$ decrease and bound $e_\ell$; both they and $K_\ell$ are computable from $\ell$ in time polynomial in $\log K_\ell$, hence at most $K_\ell^{C_0}$. Since $\log K_\ell\ge x_0$, the choice of $x_0$ gives $C_U^\ell=(2^\ell)^{\log C_U}\le(\log K_\ell)^{\log(c_B+2)}\le K_\ell$, so $(K_\ell^2\lambda)^4\ge32(K_\ell^3\lambda)^2+3\ge32(C_U^\ell K_\ell^2\lambda)^2+3$, and every prime $q\ge(K_\ell^2\lambda)^{C_0}$ is admissible in Proposition~\ref{ps:clq}. The space bound $s_\ell(\lambda)$ of Proposition~\ref{ps:clq} is at most $0.83\cdot2^{-\ell/2}K_\ell^2\lambda+C_0K_\ell^2(\log(\lambda+1)+w)$.
\end{proof}

\begin{proposition}[Evaluating a network modulo a prime]\label{ps:neteval}
Let $\ell\ge0$, $K=K_\ell$ and $g=3K^8$. Let $\mathcal N$ be a network on $[g]$ with parameter $P$ and total $U$, and put $L=\max\{1,\lfloor(U+gP/K)/K^2\rfloor\}$. Suppose $\mathcal N$ is given by a read-only description $X_{\rm net}$ together with halting procedures that, in work space at most $s_{\rm loc}$, test $z\in S_a$ and compute $W_a(z)$, $\Psi_{a,b}(z,z')$, $c_{a,b}$ and $f_{a,b}(z,\theta)$ modulo $q$. Then for every prime $q\ge32(C_U^\ell K^2L)^2+3$ and $w=\lceil\log q\rceil$, a halting deterministic procedure computes the value of $\mathcal N$ modulo $q$ in work space at most $s_\ell(L)+2gP/K+g\lceil\log K\rceil+O(s_{\rm loc}+w+\log g)$.
\end{proposition}
\begin{proof}
Loop over $\chi:[g]\to[K]$ ($g\lceil\log K\rceil$ bits) and take the first grouping with $|G_\gamma|\le2g/K$ and $\max_{\gamma\ne\gamma'}Y_{\gamma,\gamma'}\le L$. It exists by Fact~\ref{ps:fact-group}(a), since $Y_{\gamma,\gamma'}$ is an integer at most $(U+gP/K)/K^2$. Run ${\rm CLQ}_\ell(L,q,w)$ (Proposition~\ref{ps:clq}) with the oracle evaluating $\widetilde W_\gamma(\Theta)$ of~\eqref{ps:eq-clique-table} modulo $q$. The oracle loops over $(z_a)_{a\in G_\gamma}$, which takes at most $|G_\gamma|P\le2gP/K$ bits. It computes the offsets of the blocks $\theta_{a,b}$ from the capacities and evaluates the local factors by the given procedures. By Fact~\ref{ps:fact-group}(c) the clique value equals the network value.
\end{proof}

\subsection{Parity check families and deterministic certification}\label{ps:sec-check}

\begin{lemma}[Polynomial check family; {cf.\ \cite[Lemma~13]{Ant26}}]\label{ps:checkfam}
Let $M\ge2$ and let $v$ be a power of two with $2\le v\le M$. In deterministic time $M^{O(1)}$, one constructs a nonempty family $(\Gamma_\omega)_{\omega\in\Omega}$ of subsets of $[M]$ with $|\Omega|<(32M)^4$ such that:
(a) $|\Gamma_\omega|\le16M/v$ for all $\omega$;
(b) every $i\in[M]$ lies in at most $\frac{16}{15v}|\Omega|$ of the sets;
(c) for every $V\subseteq[M]$ with $|V|>v$, at least $|\Omega|/4$ indices $\omega$ satisfy $|\Gamma_\omega\cap V|\equiv1\pmod2$.
\end{lemma}
\begin{proof}
Let $q_2$ be the power of two in $[16M,32M)$. Construct $\mathbb F_{q_2}=\mathbb F_2[X]/(f)$ with $f$ the lexicographically first irreducible polynomial of degree $\log q_2$, found by trial division in $M^{O(1)}$ time; elements are coordinate vectors in $\mathbb F_2^{\log q_2}$. Fix distinct $\theta_1,\dots,\theta_M\in\mathbb F_{q_2}$ and put $a_i=i-1$. For $\omega=(t_1,t_2,t_3,t_4)\in\mathbb F_{q_2}^4$, let $i\in\widetilde\Gamma_\omega$ iff the first $\log v-1$ coordinates of $t_1\theta_i+t_2$ vanish and the $\mathbb F_2$-inner product $\langle t_3^{a_i},t_4\rangle$ is $1$ (with $0^0=1$). Take $\omega$ uniform. The two conditions depend on disjoint coordinates of $\omega$, hence are independent. The first has probability $2/v$. The second has probability at most $1/2$, because $t_3^{a_i}\ne0$ forces probability exactly $1/2$ over $t_4$. So $\Pr[i\in\widetilde\Gamma_\omega]\le1/v$ and $\mathbb E|\widetilde\Gamma_\omega|\le M/v$.

Let $|V|>v$ and let $V'\subseteq V$ be the indices passing the first condition. The values $t_1\theta_i+t_2$ ($i\in V$) are pairwise independent and uniform, so $\mu:=\mathbb E|V'|=2|V|/v>2$ and ${\rm Var}|V'|<\mu$. By Paley--Zygmund, $\Pr[V'\ne\emptyset]\ge\mu^2/(\mu^2+\mu)>2/3$. Condition on $(t_1,t_2)$ with $V'\ne\emptyset$. The polynomial $\sum_{i\in V'}X^{a_i}$ is nonzero of degree less than $M\le q_2/16$, so it vanishes at fewer than $q_2/16$ values $t_3$. When $P_{V'}(t_3)\ne0$, the parity $|\widetilde\Gamma_\omega\cap V|\equiv\sum_{i\in V'}\langle t_3^{a_i},t_4\rangle=\langle P_{V'}(t_3),t_4\rangle$ is odd for exactly half of all $t_4$. Hence $\Pr[|\widetilde\Gamma_\omega\cap V|\text{ odd}]>\frac23\cdot\frac{15}{16}\cdot\frac12=\frac5{16}$.

Let $\Omega=\{\omega:|\widetilde\Gamma_\omega|\le16M/v\}$ and $\Gamma_\omega=\widetilde\Gamma_\omega$. By Markov, $|\mathbb F_{q_2}^4\setminus\Omega|<q_2^4/16$ (strict because $|\widetilde\Gamma_\omega|=0$ when $t_4=0$). So $\frac{15}{16}q_2^4\le|\Omega|<(32M)^4$. Every $i$ lies in at most $q_2^4/v\le\frac{16}{15v}|\Omega|$ sets, and at least $(\frac5{16}-\frac1{16})q_2^4\ge|\Omega|/4$ indices $\omega\in\Omega$ give odd intersections.
\end{proof}

\begin{lemma}[Deterministic parity certification]\label{ps:certify}
Let $\mathcal D$ be a finite set, $M\ge0$, and $V:\mathcal D\to2^{[M]}$ (with $[0]=\emptyset$). Let $v\ge2$ be a power of two, let $L\ge\log(M+2)$ be an integer, and let $\beta\ge\log|\mathcal D|+(v+1)L+2$ be an integer. Put $\bar r=4\beta$ and $\bar t=L+\lceil32\bar r/(15v)\rceil+2$. For a list $\Lambda=(\Lambda_1,\dots,\Lambda_r)$ of subsets of $[M]$, define $\psload_\Lambda(i)=\#\{j\le r:i\in\Lambda_j\}$ and
\[
X(\Lambda)=\sum_{\xi\in\mathcal D}\binom{|V(\xi)|}{v+1}\prod_{j=1}^r\bigl[|V(\xi)\cap\Lambda_j|\text{ is even}\bigr].
\]
\begin{enumerate}[label=(\alph*)]
\item $0\le X(\Lambda)<2^{\beta-2}$ for every $\Lambda$.
\item Suppose an oracle returns $X(\Lambda)\bmod2^\beta$ for lists with $r\le\bar r$, all sets of size at most $16M/v$, and all loads at most $\bar t+2$. Then a deterministic procedure using at most $\bar r(32M)^4+1$ oracle calls, polynomial time besides the calls, and work space polynomial in $M+\beta$ outputs a list $\Lambda^\star$ with $r\le\bar r$, all sets of size at most $16M/v$, all loads at most $\bar t+1$, and $X(\Lambda^\star)=0$.
\item If $X(\Lambda)=0$, then for every $\xi\in\mathcal D$,
\[
\Bigl(\sum_{A\subseteq V(\xi),\,|A|\le v}(-1)^{|A|}\Bigr)\prod_{j=1}^r\bigl[|V(\xi)\cap\Lambda_j|\text{ even}\bigr]=[V(\xi)=\emptyset].
\]
\end{enumerate}
\end{lemma}
\begin{proof}
(a) $X(\Lambda)\le|\mathcal D|\binom M{v+1}$. If $M\le v$ this is $0$; otherwise $\binom M{v+1}\le M^{v+1}<2^{(v+1)L}$, so $X(\Lambda)<|\mathcal D|2^{(v+1)L}\le2^{\beta-2}$.

(b) If $M\le v$ then $X(\emptyset)=0$ and we output $\emptyset$. Otherwise, build the family of Lemma~\ref{ps:checkfam} for $(M,v)$ and put $p=\frac{16}{15v}$ and
\[
\Upsilon(\Lambda)=\Bigl(\frac43\Bigr)^r\frac{X(\Lambda)}{2^{\beta-1}}+(1+p)^{\bar r-r}2^{-\bar t}\sum_{i=1}^M2^{\psload_\Lambda(i)}.
\]
By~(a) the first term at $\Lambda=\emptyset$ is below $1/2$. The second is at most $e^{p\bar r}2^{-\bar t}M\le2^{32\bar r/(15v)-\bar t}M\le2^{-L-2}M\le\frac14$. So $\Upsilon(\emptyset)<1$. Starting from $\emptyset$, while $X(\Lambda)>0$, append the set $\Gamma_\omega$ minimizing $\Upsilon(\Lambda,\Gamma_\omega)$, computed exactly by $|\Omega|$ oracle calls and rational arithmetic. Averaging over $\omega\in\Omega$: every $\xi$ with a nonzero term has $|V(\xi)|>v$, so Lemma~\ref{ps:checkfam}(c) gives $\mathbb E_\omega X(\Lambda,\Gamma_\omega)\le\frac34X(\Lambda)$. By Lemma~\ref{ps:checkfam}(b), $\mathbb E_\omega2^{[i\in\Gamma_\omega]}\le1+p$. Hence $\mathbb E_\omega\Upsilon(\Lambda,\Gamma_\omega)\le\Upsilon(\Lambda)$, and the minimum keeps $\Upsilon\le2$. Then every load is at most $\bar t+1$ (tested lists have loads at most $\bar t+2$), and $X(\Lambda)\le2^\beta(3/4)^r$. At $r=\bar r=4\beta$ this is $(81/128)^\beta<1$, so $X=0$ is reached within $\bar r$ steps.

(c) If $|V(\xi)|\ge v+1$ the binomial coefficient is positive, so $X(\Lambda)=0$ forces the product to vanish, and the right side is $0$. If $|V(\xi)|\le v$, the sum is $\sum_{A\subseteq V(\xi)}(-1)^{|A|}=[V(\xi)=\emptyset]$, and when $V(\xi)=\emptyset$ every intersection is empty, so the product is $1$.
\end{proof}

\begin{lemma}[Two-adic truncation]\label{ps:twoadic}
Let $V$ be a finite set, $\Lambda_1,\dots,\Lambda_r$ sets, $a\ge0$, $p\ge1$ and $B_*\ge a+p+r$ integers, and $\alpha:\{0,\dots,a\}\to\psZ$. Then
\[
\Bigl(\sum_{A_0\subseteq V,|A_0|\le a}\alpha(|A_0|)\Bigr)\prod_{j=1}^r\bigl[|V\cap\Lambda_j|\text{ even}\bigr]\equiv\sum_{\substack{A_0\subseteq V,\ A_j\subseteq V\cap\Lambda_j\ (j\in[r])\\ |A_0|\le a,\ \sum_{j=0}^r|A_j|\le B_*}}\alpha(|A_0|)\prod_{j=1}^r\sigma_{|A_j|}\pmod{2^p}.
\]
\end{lemma}
\begin{proof}
By Lemma~\ref{ps:elem}(c), $[|V\cap\Lambda_j|\text{ even}]=\sum_{A_j\subseteq V\cap\Lambda_j}\sigma_{|A_j|}$. Multiply out. A tuple with $\sum_{j\ge0}|A_j|>B_*$ has $\sum_{j\ge1}|A_j|>p+r$, so $\prod_{j\ge1}\sigma_{|A_j|}$ is divisible by $2^{\sum_j\max(|A_j|-1,0)}$ with exponent at least $\sum_{j\ge1}|A_j|-r>p$.
\end{proof}

\subsection{Rooted connectivity: arborescence sums and sparsification}\label{ps:sec-conn}

This subsection uses no external input. It expresses connectivity of $G[A]$ as a nonnegative sum over arborescences of a graph of maximum degree less than a parameter $d$.

\begin{lemma}[Signed arborescence expansion]\label{ps:arb}
Let $Q$ be a simple graph on a finite vertex set $R$ and $r_0\in R$. Let $\mathcal C(Q,r_0)$ be the set of triples $(f,s,\pi)$ such that:
\begin{itemize}
\item $f:R\setminus\{r_0\}\to R$ with $\{y,f(y)\}\in E(Q)$ for all $y$;
\item $s:R\to\{0,1\}$ with $s(r_0)=0$;
\item $\pi:s^{-1}(1)\to s^{-1}(1)$;
\item for every $y$ with $s(y)=1$: $s(f(y))=1$ and $\pi(f(y))=y$;
\item for every $u$ with $s(u)=1$: $f(\pi(u))=u$.
\end{itemize}
For such a triple, let $\sigma=\sigma_{f,s}$ be the map $y\mapsto f(y)$ if $s(y)=1$ and $y\mapsto y$ otherwise. Then $\sigma$ is a permutation of $R$ with support $s^{-1}(1)$ and $\pi=\sigma^{-1}$ on $s^{-1}(1)$, and
\[
\tau(Q,r_0):=\sum_{(f,s,\pi)\in\mathcal C(Q,r_0)}\pssgn(\sigma_{f,s})\,(-1)^{|s^{-1}(1)|}
\]
equals the number of maps $f$ as above for which every $y\in R$ reaches $r_0$ by iterating $f$ (spanning in-arborescences of the symmetric digraph of $Q$ rooted at $r_0$). In particular, $\tau(Q,r_0)\ge1$ if $Q$ is connected and $\tau(Q,r_0)=0$ otherwise.
\end{lemma}
\begin{proof}
For $(f,s,\pi)\in\mathcal C$, $\sigma$ maps $s^{-1}(1)$ into itself and $\pi\circ\sigma={\rm id}$ there, so $\sigma$ is a bijection of $s^{-1}(1)$; as $f(y)\ne y$, its support is $s^{-1}(1)$, and $\pi=\sigma^{-1}$ is determined by $(f,s)$. Conversely, for fixed $f$, the pairs $(s,\pi)$ that occur are in bijection with the permutations $\sigma$ of $R$ satisfying $\sigma(y)\in\{y,f(y)\}$ for all $y$ (with $\sigma(r_0)=r_0$). Such a $\sigma$ restricted to its support $M$ is a fixed-point-free permutation with $\sigma=f$ on $M$, so $M$ is a union of directed cycles of the functional graph of $f$. Since out-degrees are at most one, these cycles are vertex disjoint, and every subset $\mathcal X$ of the set $\mathcal C(f)$ of directed cycles (of length at least $2$) arises exactly once. A cycle $C$ contributes $(-1)^{|C|-1}$ to $\pssgn(\sigma)$ and $(-1)^{|C|}$ to $(-1)^{|M|}$. So the inner sum for fixed $f$ is $\sum_{\mathcal X\subseteq\mathcal C(f)}(-1)^{|\mathcal X|}=[\mathcal C(f)=\emptyset]$. Finally, $\mathcal C(f)=\emptyset$ iff iterating $f$ from every vertex reaches the unique sink $r_0$. If $Q$ is connected, a breadth-first-search tree rooted at $r_0$ gives such an $f$. If not, vertices outside the component of $r_0$ never reach $r_0$, so every $f$ has a cycle.
\end{proof}

\begin{lemma}[Dominance-degree branching]\label{ps:dombranch}
Let $H$ be a simple graph on $\nu\ge1$ totally ordered vertices and $d\ge3$ an integer, and put $q_{\max}=\lfloor\nu/(d+1)\rfloor$. A deterministic depth-first procedure enumerates, in work space $O(\nu\log(\nu+2))$ and delay $\nu^{O(1)}$ per leaf, at most $(e(d+1))^{\nu/(d+1)}$ partitions $(D,F,M,U)$ of $V(H)$ such that:
(a) the families $\{A:D\subseteq A\subseteq V(H)\setminus F\}$ over all leaves partition $2^{V(H)}$;
(b) $|D|\le q_{\max}$, $M=N_H(D)\setminus(D\cup F)$, no vertex of $U$ is adjacent to $D$, and every $v\in U$ has fewer than $d$ neighbours in $U$.
\end{lemma}
\begin{proof}
Start at $(\emptyset,\emptyset,\emptyset,V(H))$ with the invariants $M=N_H(D)\setminus(D\cup F)$ and $U=V(H)\setminus(D\cup F\cup M)$. If every $w\in U$ has $\deg_{H[U]}(w)\le d-1$, output the node. Otherwise, let $w$ be the first vertex of $U$ with $\deg_{H[U]}(w)\ge d$. Recurse on $(D,F\cup\{w\},M,U\setminus\{w\})$ (the case $w\notin A$) and on $(D\cup\{w\},F,M\cup(N_H(w)\cap U),U\setminus(\{w\}\cup N_H(w)))$ (the case $w\in A$). The invariants are preserved because $w\in U$ is not adjacent to $D$. The two children partition the families, so~(a) holds by induction, and~(b) holds at leaves. The second child removes at least $d+1$ vertices from $U$, so $|D|\le q_{\max}$.

Let $\Lambda(n)$ be the maximum number of leaves below a node with $|U|=n$. Then $\Lambda(n)=1$ for $n\le d$ and $\Lambda(n)\le\Lambda(n-1)+\Lambda(n-d-1)$. The function $\phi(n)=\sum_{j\ge0}\binom{n-dj}{j}$ satisfies $\phi(n)\ge1$ for $n\ge0$ and $\phi(n-1)+\phi(n-d-1)=\sum_{j:\,n-1-dj\ge0}\binom{n-dj}{j}\le\phi(n)$ by Pascal's rule. By induction, $\Lambda(n)\le\phi(n)$. Hence there are at most $\sum_{j\le q_{\max}}\binom{\nu}{j}$ leaves. This is $1$ if $q_{\max}=0$, and otherwise at most $(e\nu/q_{\max})^{q_{\max}}\le(e(d+1))^{\nu/(d+1)}$, since $x\mapsto(e\nu/x)^x$ increases on $(0,\nu]$. The recursion depth is at most $\nu$.
\end{proof}

\begin{theorem}[Backbone--virtual-star sparsification]\label{ps:sparsify}
Let $H$ be a simple graph on $\nu\ge1$ vertices, $\rho\in V(H)$, and $d\ge3$ an integer, and put $q_{\max}=\lfloor\nu/(d+1)\rfloor$. A deterministic depth-first procedure enumerates, in work space $\nu^{O(1)}$ and delay $\nu^{O(1)}$ per branch, at most $(e(d+1))^{5\nu/(d+1)}$ \emph{branches} $\mathfrak B$. Each branch consists of:
\begin{itemize}
\item disjoint sets $W_{\rm in},F\subseteq V(H)$ with $\rho\in W_{\rm in}$, and disjoint sets $M,U''\subseteq V(H)\setminus F$ with $V(H)=W_{\rm in}\cup F\cup M\cup U''$;
\item an integer $1\le r\le\max\{1,q_{\max}\}$, new symbols $\mathcal S=\{w^*_1,\dots,w^*_r\}$ (supervertices), and a graph $H_{\rm core}$ on $\mathcal S\sqcup U''$ in which $\mathcal S$ is independent and every $v\in U''$ has at most $d-1$ neighbours.
\end{itemize}
For $A\subseteq V(H)$ and $\eta\in\{0,1\}^{U''}$, the \emph{virtual-star implication} is
\begin{equation}\label{ps:eq-virt}
\forall v\in U'':\qquad\eta_v=1\implies N_H(v)\cap M\cap A\ne\emptyset.
\end{equation}
For all $A$ and $\eta$, whether or not they satisfy~\eqref{ps:eq-virt}, let $H_{\rm virt}(A,\eta)$ be the graph obtained from $H_{\rm core}[\mathcal S\sqcup(U''\cap A)]$ by adding the edges $\{w^*_1,v\}$ for all $v\in U''\cap A$ with $\eta_v=1$. Define $\mathcal W_{\mathfrak B}(A,\eta)=0$ unless $W_{\rm in}\subseteq A\subseteq V(H)\setminus F$, and otherwise
\[
\mathcal W_{\mathfrak B}(A,\eta)=\Phi_{\mathfrak B}(A)\cdot\tau\bigl(H_{\rm virt}(A,\eta),w^*_1\bigr),\qquad \Phi_{\mathfrak B}(A)=\begin{cases}1,&r=1,\\ \sum_{U_1\subseteq U''\cap A}\tau\bigl(H_{\rm core}[\mathcal S\sqcup U_1],w^*_1\bigr),&r\ge2,\end{cases}
\]
with $\tau$ as in Lemma~\ref{ps:arb}. Then:
\begin{enumerate}[label=(\alph*)]
\item $0\le\mathcal W_{\mathfrak B}(A,\eta)\le2^\nu d^{2\nu}\nu^{2q_{\max}}$;
\item (soundness) if $\mathcal W_{\mathfrak B}(A,\eta)>0$ for some branch and some $\eta$ obeying~\eqref{ps:eq-virt}, then $\rho\in A$ and $H[A]$ is connected;
\item (completeness) if $\rho\in A$ and $H[A]$ is connected, then $\mathcal W_{\mathfrak B}(A,\eta)\ge1$ for some branch $\mathfrak B$ and some $\eta$ obeying~\eqref{ps:eq-virt};
\item $\mathcal W_{\mathfrak B}(A,\eta)>0$ iff $W_{\rm in}\subseteq A\subseteq V(H)\setminus F$, $H_{\rm virt}(A,\eta)$ is connected, and either $r=1$ or $\mathcal S$ lies in a single component of $H_{\rm core}[\mathcal S\sqcup(U''\cap A)]$.
\end{enumerate}
\end{theorem}
\begin{proof}
\emph{Construction.} Enumerate the leaves $(D,F,M,U)$ of Lemma~\ref{ps:dombranch}; if $\rho\in F$, emit nothing.
\begin{itemize}
\item If $D=\emptyset$ (so $M=\emptyset$ and $\rho\in U$): emit $W_{\rm in}=\{\rho\}$, $U''=U\setminus\{\rho\}$, $r=1$, and $H_{\rm core}=H[U]$ with $\rho$ renamed $w^*_1$.
\item If $D=\{z_1\}$: emit $W_{\rm in}=\{z_1,\rho\}$, $U''=U$, $r=1$, and $H_{\rm core}$ equal to $H[U]$ plus an isolated $w^*_1$.
\item If $|D|\ge2$: enumerate all pairs $(B_M,B_U)$ with $B_M\subseteq M$, $B_U\subseteq U$, $|B_M|,|B_U|\le2|D|-2$, $|B_M|+|B_U|\le4|D|-4$, such that every $b\in B_U$ has a neighbour in $B_M$. Put $W=D\cup B_M\cup B_U$, $W_{\rm in}=W\cup\{\rho\}$ and $U''=U\setminus B_U$. Every vertex of $B_M$ is adjacent to $D$ and every vertex of $B_U$ to $B_M$, so every component of $H[W]$ meets $D$. Let $W_1,\dots,W_r$ be these components ($r\le|D|\le q_{\max}$), with $\min D\in W_1$. The graph $H_{\rm core}$ has the edges of $H[U'']$ and an edge $\{w^*_j,v\}$ whenever $v\in U''$ is adjacent in $H$ to a vertex of $W_j\cap B_U$.
\end{itemize}
The listed set conditions hold; $\rho$ may lie in $U''$, in which case it is simply forced into $A$. In every case $\mathcal S$ is independent in $H_{\rm core}$, and every $v\in U''\subseteq U$ has $\deg_{H_{\rm core}}(v)\le|N_H(v)\cap U|\le d-1$ (supervertex edges of $v$ come from distinct neighbours in $B_U\subseteq U$). For the count: at a leaf with $|D|\ge2$, the pair is determined by $B_M\cup B_U$, a subset of $M\cup U$ of size at most $4q_{\max}\le4\nu/(d+1)\le\nu$. So there are at most $(e\nu/(4q_{\max}))^{4q_{\max}}\le(e(d+1))^{4\nu/(d+1)}$ pairs; with Lemma~\ref{ps:dombranch} this gives the claimed total.

(a) By Lemma~\ref{ps:arb}, each $\tau$ counts in-arborescences, i.e.\ certain maps $f$. In $H_{\rm virt}$, every $v\in U''$ has at most $d$ neighbours and each $w^*_j$ ($j\ge2$) at most $\nu$, so $\tau\le d^\nu\nu^{r-1}$. Likewise $\Phi_{\mathfrak B}\le2^\nu d^\nu\nu^{r-1}$, and $r-1<q_{\max}$ when $r\ge2$.

(d) By Lemma~\ref{ps:arb}, $\tau(H_{\rm virt},w^*_1)>0$ iff $H_{\rm virt}$ is connected. For $r\ge2$, $\Phi_{\mathfrak B}(A)>0$ iff $H_{\rm core}[\mathcal S\sqcup U_1]$ is connected for some $U_1\subseteq U''\cap A$. This holds iff $\mathcal S$ lies in one component of $H_{\rm core}[\mathcal S\sqcup(U''\cap A)]$: for the converse take $U_1$ to be the $U''$-part of that component.

(b) Assume $\mathcal W_{\mathfrak B}(A,\eta)>0$. Then $W_{\rm in}\subseteq A$, so $\rho\in A$, and $A\cap F=\emptyset$; hence $A\subseteq D\cup M\cup U$. If $D=\emptyset$, then $A\subseteq U$, $\eta=0$ (as $M=\emptyset$), and $H_{\rm virt}(A,0)\cong H[A]$ is connected. Now let $D\ne\emptyset$ and let $C_{\rm root}$ be the component of $H[A]$ containing $\min D$.
First, every $W_j$ is connected in $H[W]\subseteq H[A]$. Every edge of $H_{\rm core}[\mathcal S\sqcup(U''\cap A)]$ comes from an edge of $H[A]$, either inside $U''\cap A$ or between $W_j\cap B_U$ and $U''\cap A$. Since $r=1$ or some $H_{\rm core}[\mathcal S\sqcup U_1]$ ($U_1\subseteq U''\cap A$) is connected, all of $W\supseteq D$ lies in $C_{\rm root}$.
Second, every $m\in M\cap A$ is adjacent to $D$, so $M\cap A\subseteq C_{\rm root}$.
Third, every edge of $H_{\rm virt}(A,\eta)$ at a vertex $v\in U''\cap A$ joins $v$ in $H[A]$ either to a vertex of $U''\cap A$, or to $W_j\subseteq C_{\rm root}$, or (if $\eta_v=1$, by~\eqref{ps:eq-virt}) to $M\cap A\subseteq C_{\rm root}$. As $H_{\rm virt}(A,\eta)$ is connected, $U''\cap A\subseteq C_{\rm root}$.
Since $A=W\cup(M\cap A)\cup(U''\cap A)$ (for $|D|=1$, $W=D$ and $B_U=\emptyset$; the vertex $\rho$ lies in one of these sets), $H[A]$ is connected.

(c) Let $\rho\in A$ with $H[A]$ connected, and let $(D,F,M,U)$ be the unique leaf with $D\subseteq A\subseteq V(H)\setminus F$; then $\rho\notin F$. Put $\eta_v=[N_H(v)\cap M\cap A\ne\emptyset]$, which obeys~\eqref{ps:eq-virt}.
If $D=\emptyset$, then $A\subseteq U$, and $H_{\rm virt}(A,0)\cong H[A]$ is connected.
If $D=\{z_1\}$, then every component $K'$ of $H[U\cap A]$ has an $H[A]$-neighbour outside $U$; this neighbour is not in $D$, so it lies in $M\cap A$, and $\eta_v=1$ for some $v\in K'$. Hence $H_{\rm virt}(A,\eta)$ is connected.
Let $|D|\ge2$. For $z\in D$, put $S_z=\{z\}\cup\{m\in M\cap A:\min(N_H(m)\cap D)=z\}$. The sets $S_z$ ($z\in D$) and the vertex sets of the components of $H[U\cap A]$ partition $A$ into connected parts. Contract them to get a connected quotient $\mathcal Q$, in which the component vertices $\mathcal V_U$ are independent. Let $\mathcal T$ be an inclusion-minimal subtree of $\mathcal Q$ containing all $|D|$ vertices $S_z$. All leaves of $\mathcal T$ are of the form $S_z$, so each of the $t_U$ vertices of $\mathcal T$ in $\mathcal V_U$ has degree at least $2$. Let $e_0$ and $e_1$ count the edges of $\mathcal T$ of types $S$--$S$ and $S$--$\mathcal V_U$. Then $e_0+e_1=|D|+t_U-1$ and $e_1\ge2t_U$, so $t_U\le|D|-1-e_0$ and $e_1\le2|D|-2-2e_0$. For each edge of $\mathcal T$, choose one realizing edge of $H[A]$. An $S$--$S$ edge adds at most two vertices of $M$ to $B_M$. An $S_z$--$K$ edge has its $S_z$-end in $M$ (as $D$ is not adjacent to $U$); it adds that end to $B_M$ and its $K$-end to $B_U$. Then $|B_M|\le2e_0+e_1\le2|D|-2$, $|B_U|\le e_1\le2|D|-2$ and $|B_M|+|B_U|\le2(e_0+e_1)\le4|D|-4$. Every vertex of $B_U$ has a neighbour in $B_M$. So $(B_M,B_U)$ is enumerated, and $W_{\rm in}\subseteq A$.

Let $U_1$ be the set of vertices of $U''$ lying in components $K\in V(\mathcal T)\cap\mathcal V_U$. We claim $H_{\rm core}[\mathcal S\sqcup U_1]$ is connected. Every $m\in S_z\cap B_M$ is adjacent to $z$, so it lies in the same $W$-component as $z$. A realizing edge of an $S_z$--$S_{z'}$ edge joins two vertices of $W$, so $z$ and $z'$ lie in the same $W$-component. A realizing edge $\{m,b\}$ of an $S_z$--$K$ edge puts $b\in K\cap B_U$ into the $W$-component of $z$. Inside a component $K$ of $H[U\cap A]$, the edges of $H$ among $K\cap U''$, and between $K\cap U''$ and $K\cap B_U\subseteq W$, are edges of $H_{\rm core}$ (the latter after contraction). Edges inside $K\cap B_U$ stay within one $W$-component. Hence the supervertices met along $\mathcal T$ are joined through $U_1$. Every $W_j$ contains a vertex of $D$, and $\mathcal T$ meets every $S_z$. So $H_{\rm core}[\mathcal S\sqcup U_1]$ is connected and $\Phi_{\mathfrak B}(A)\ge1$.

Finally, take any component $K'$ of $H[U\cap A]$. If $K'\cap B_U\ne\emptyset$, the vertices of $K'\cap U''$ are joined in $H_{\rm core}$, inside $K'$, to a supervertex. Otherwise, $K'\subseteq U''\cap A$ has an $H[A]$-neighbour in $M\cap A$, so some $v\in K'$ has $\eta_v=1$ and is joined to $w^*_1$. Together with the connectivity of $\mathcal S$ through $U_1\subseteq U''\cap A$, this shows that $H_{\rm virt}(A,\eta)$ is connected. So $\mathcal W_{\mathfrak B}(A,\eta)\ge1$.
\end{proof}

\subsection{The decision procedure: reduction to weighted leaf sums}\label{ps:sec-dec}

\paragraph{The decision problem.}
An instance $\mathcal J=(G,c,\rho,\Phi,\theta)$ consists of a graph $G=(V,E)$ on $N\ge2$ vertices, costs $c:V\to\psZ$ with $|c(v)|\le2^B-1$, a vertex $\rho\in V$, a CNF $\Phi$ over $\{x_v:v\in V\}$, and $\theta\in\psZ$. It is \emph{feasible} if some $A\subseteq V$ with $\rho\in A$, $G[A]$ connected, $\Phi(\mathbf 1_A)=1$ and $c(A)\le\theta$ exists. We first delete repeated literals from every clause, delete clauses that contain a literal and its negation, and delete repeated clauses; this does not change the feasible sets and does not increase the number of clauses of width at least three. If an empty clause remains, $\mathcal J$ is infeasible. So we assume that every clause is a nonempty set of literals on distinct variables. Let $m_3$ be the number of clauses of width at least three of the formula \emph{before} this preprocessing, and put $N_\ast=N+m_3$. The processed formula has at most $m_3$ clauses of width at least three, and only this upper bound is used below. Assume throughout Sections~\ref{ps:sec-dec}--\ref{ps:sec-cx} that
\begin{equation}\label{ps:eq-std}
N_\ast\ge N_{\rm thr}\qquad\text{and}\qquad b_*:=B+\lceil\log N_\ast\rceil+2\le\frac{N_\ast}{(\log N_\ast)^{900}},
\end{equation}
where $N_{\rm thr}$ is an absolute constant, chosen large enough for finitely many explicit inequalities between functions of $N_\ast$ stated below. Each of these inequalities holds for all sufficiently large $N_\ast$, with constants depending only on $x_0,c_B,C_P,D,C_{\rm TM}$. Sections~\ref{ps:sec-dec} and~\ref{ps:sec-net} use three integer parameters $d,w,X$ with
\begin{equation}\label{ps:eq-dwX}
\lceil(\log N_\ast)^2\rceil\le d\le N_\ast,\qquad\lceil\log(N_\ast+16)\rceil\le w\le\min\{d,X\},\qquad\lceil(\log N_\ast)^2\rceil\le X\le N_\ast.
\end{equation}
The \emph{standard choice}, used in the proof of Theorem~\ref{ps:main}, is
\[
d=X=\lceil(\log N_\ast)^2\rceil,\qquad w=\lceil\log(N_\ast+16)\rceil;
\]
Section~\ref{ps:sec-gen} uses larger values. Put
\[
q_{\max}:=\lfloor N/(d+1)\rfloor,\qquad \lambda_\ast:=\log\Bigl(2+\frac{N_\ast}{B+\log N_\ast}\Bigr).
\]

\paragraph{Step 1: connectivity branches and virtual-star clauses.}
Apply Theorem~\ref{ps:sparsify} to $(G,\rho,d)$, so $\nu=N$. Fix a branch $\mathfrak B=(W_{\rm in},F,M,U'',r,\mathcal S,H_{\rm core})$. Introduce Boolean variables $Y_0=\{x_v:v\in V\}\sqcup\{\eta_v:v\in U''\}$, so $|Y_0|\le2N$. An assignment $\xi\in\{0,1\}^{Y_0}$ determines $A(\xi)=\{v:x_v=1\}$ and $\eta(\xi)=(\eta_v)_{v\in U''}$. For $v\in U''$ the \emph{virtual-star clause}
\[
C_v=\Bigl(\bigvee_{m\in N_G(v)\cap M}x_m\Bigr)\vee\neg\eta_v
\]
expresses the implication~\eqref{ps:eq-virt}. Let $\Phi_0$ be the clause list consisting of the clauses of $\Phi$, the unit clauses $(x_\rho)$, $(x_v)$ for $v\in W_{\rm in}$ and $(\neg x_v)$ for $v\in F$, and the clauses $C_v$ for $v\in U''$, with repeated clauses deleted. Write $\mathcal W(\xi)=\mathcal W_{\mathfrak B}(A(\xi),\eta(\xi))$ and $\psCost(\xi)=c(A(\xi))$.

\begin{lemma}\label{ps:step1}
$\mathcal J$ is feasible iff $\sum_{\mathfrak B}\sum_{\xi\in\{0,1\}^{Y_0}}[\Phi_0(\xi)]\,[\psCost(\xi)\le\theta]\,\mathcal W(\xi)>0$, the outer sum ranging over all branches. All terms are nonnegative.
\end{lemma}
\begin{proof}
Nonnegativity is Theorem~\ref{ps:sparsify}(a). If a term is positive, then $\eta(\xi)$ obeys~\eqref{ps:eq-virt} because $\Phi_0$ contains the clauses $C_v$, so Theorem~\ref{ps:sparsify}(b) shows that $\rho\in A(\xi)$ and $G[A(\xi)]$ is connected; moreover $\Phi(\mathbf 1_{A(\xi)})=1$ and $c(A(\xi))\le\theta$, so $A(\xi)$ is feasible. Conversely, for a feasible $A$, Theorem~\ref{ps:sparsify}(c) gives a branch and an $\eta$ obeying~\eqref{ps:eq-virt} with $\mathcal W_{\mathfrak B}(A,\eta)\ge1$. Then $W_{\rm in}\subseteq A\subseteq V\setminus F$ and $\rho\in A$, so the assignment $\xi$ encoding $(A,\eta)$ satisfies $\Phi_0$, and its term is positive.
\end{proof}

\paragraph{Step 2: clause sparsification.}
The list $\Phi_0$ may contain $\Theta(N^2)$ clauses of width two and clauses of width up to $N$. The next lemma reduces both, by two branching rules. Literals that occur in many $2$-clauses are branched on; setting such a literal false forces all its partners, so this branch removes many variables at once. Then long clauses are branched on by their first $w$ literals: either all of them are false, which fixes $w$ variables, or one of them is true, and the clause may be shortened to these $w$ literals.

A clause list is \emph{simplified} under a partial assignment by deleting satisfied clauses and false literals and then deleting repeated clauses.

\begin{lemma}[Clause sparsification]\label{ps:width}
Let $Y$ be a set of $n\ge1$ Boolean variables, and let $\Psi$ be a list of clauses over $Y$, each a nonempty set of literals on distinct variables with no repeated clause, of which at most $m_L$ have width at least three. Let $d\ge2$ and $w\ge3$ be integers. A depth-first procedure with polynomial work space, visiting at most $n+m_L+1$ nodes per leaf of the bound below, produces at most
\[
\bigl(e(d+1)\bigr)^{n/(d+1)}\cdot\binom{m_L+\lfloor n/w\rfloor}{\lfloor n/w\rfloor}
\]
\emph{leaves} $(Y_1,\alpha,\Psi_1)$. Each leaf has $Y_1\subseteq Y$, $\alpha\in\{0,1\}^{Y\setminus Y_1}$, and a list $\Psi_1$ of at most $(d-1)n+m_L$ nonempty clauses over $Y_1$, each of width at most $w$. For every $F:\{0,1\}^{Y}\to\psZ$,
\[
\sum_{\xi\in\{0,1\}^{Y}}[\Psi(\xi)]F(\xi)=\sum_{\text{leaves}}\ \sum_{\xi_1\in\{0,1\}^{Y_1}}[\Psi_1(\xi_1)]\,F(\xi_1\cup\alpha).
\]
\end{lemma}
\begin{proof}
Nodes are triples $(Y',\alpha,\Psi')$, where $\alpha$ fixes the variables outside $Y'$ and $\Psi'$ is $\Psi$ simplified under $\alpha$; the root is $(Y,\emptyset,\Psi)$. Every clause of $\Psi'$ comes from a distinct clause of $\Psi$, so $\Psi'$ has at most $m_L$ clauses of width at least three. A node whose list contains an empty clause is \emph{dead}: it has no children and outputs nothing. The procedure has two stages; clauses are kept as ordered lists of literals, in a fixed order.

\emph{Stage~A.} At a live node:
\begin{itemize}
\item[(A1)] if $\Psi'$ has a unit clause $(\ell)$, there is one child, which fixes $\ell$ to be true;
\item[(A2)] otherwise, if some literal $\ell$ lies in at least $d$ distinct $2$-clauses of $\Psi'$, take the first such $\ell$ and let $\ell'_1,\dots,\ell'_k$ ($k\ge d$) be its partners in these clauses. The first child fixes $\ell$ true. If no two partners are complementary, a second child fixes $\ell$ false and every $\ell'_i$ true;
\item[(A3)] otherwise the node enters Stage~B.
\end{itemize}
The partners are distinct literals, since the $2$-clauses are distinct, and none lies on the variable of $\ell$. So the second child of (A2), when it exists, fixes at least $d+1$ variables.

\emph{Stage~B.} At a live node: if every clause has width at most $w$, output the node as a leaf. Otherwise, let $C=(\ell_1,\dots,\ell_s)$, $s>w$, be the first clause of width greater than $w$. The first child fixes the $w$ distinct variables of $\ell_1,\dots,\ell_w$ so that $\ell_1=\dots=\ell_w=0$. The second child replaces $C$ by $(\ell_1,\dots,\ell_w)$.

\emph{The identity.} We show that at every node, $\sum[\Psi'(\xi')]F(\xi'\cup\alpha)$ equals the sum of the same expression over its children; induction then proves the identity, since dead nodes contribute $0$. In (A1), assignments with $\ell$ false violate $(\ell)$. In (A2), the assignments with $\ell$ true are those of the first child; an assignment with $\ell$ false satisfies $\Psi'$ only if every partner is true, and such assignments exist only if no two partners are complementary. In Stage~B the satisfying assignments split into those with $\ell_1=\dots=\ell_w=0$, which are those of the first child, and those with some $\ell_i=1$ ($i\le w$), which are exactly the satisfying assignments of the second child's list.

\emph{Clauses at a leaf.} At a node entering Stage~B, no clause is a unit clause, and each of the $2|Y'|$ literals lies in at most $d-1$ of the $2$-clauses, so there are at most $(d-1)|Y'|\le(d-1)n$ clauses of width two and at most $m_L$ of larger width. Stage~B never increases the number of clauses. So every leaf has at most $(d-1)n+m_L$ clauses, each nonempty and of width at most $w$.

\emph{Counting.} Let $\Lambda(n')$ be the largest number of Stage-B entry nodes below a Stage-A node with at most $n'$ unfixed variables; $\Lambda$ is nondecreasing. An (A1) node has one child with $n'-1$ variables. An (A2) node has a first child with $n'-1$ variables and possibly a second child with at most $n'-d-1$; the second child cannot exist when $n'\le d$. Hence $\Lambda(n')\le\Lambda(n'-1)+\Lambda(n'-d-1)$ for $n'\ge d+1$, $\Lambda(n')\le\Lambda(n'-1)$ for $1\le n'\le d$, and $\Lambda(0)\le1$. The function $\varphi(n')=\sum_{j\ge0}\binom{n'-dj}{j}$ satisfies $\varphi(n')\ge1$ for $n'\ge0$ and $\varphi(n'-1)+\varphi(n'-d-1)\le\varphi(n')$ by Pascal's rule, so $\Lambda(n')\le\varphi(n')$ by induction. Since $\binom{n'-dj}{j}\ne0$ forces $j\le n'/(d+1)$, we get $\varphi(n)\le\sum_{j\le n/(d+1)}\binom nj\le(e(d+1))^{n/(d+1)}$, using $\sum_{j\le k}\binom nj\le(en/k)^k$ and that $x\mapsto(en/x)^x$ increases on $(0,n]$.

Now fix a Stage-B entry node. For a Stage-B node let $a$ be $\lfloor n'/w\rfloor$, where $n'$ is its number of unfixed variables, and $b$ its number of clauses of width greater than $w$. A first child decreases $a$ by one and does not increase $b$; a second child decreases $b$ by one and keeps $a$. A node with $a=0$ or $b=0$ is a leaf or dead, because a clause of width greater than $w$ needs more than $w$ unfixed variables. By induction, a node with parameters $(a,b)$ has at most $\binom{a+b}{a}$ leaves below it. At the entry node, $a\le\lfloor n/w\rfloor$ and $b\le m_L$.

\emph{Resources.} Every step except a Stage-B second child fixes at least one variable, and there are at most $m_L$ second children on a path, so the depth is at most $n+m_L$. The procedure stores the current path in polynomial space and does polynomial work per node.
\end{proof}

Apply Lemma~\ref{ps:width} to $Y=Y_0$ and $\Psi=\Phi_0$ with the parameters $d$ and $w$ above. Here $n=|Y_0|\le2N$, and the clauses of width at least three in $\Phi_0$ are among those of $\Phi$ and the $C_v$, so $m_L\le m_3+N\le N_\ast$. Hence every leaf has
\begin{equation}\label{ps:eq-m1}
m_1:=|\Psi_1|\le2(d-1)N+m_3+N\le2dN_\ast
\end{equation}
clauses $C_1,\dots,C_{m_1}$ over $Y_1$, of width at most $w$. Since $x\mapsto x\log(e(m_L+x)/x)$ increases, $\binom{m_L+q}{q}\le(e(m_L+q)/q)^q$ and $q\le2N_\ast/w$ give at most
\begin{equation}\label{ps:eq-leaves}
2^{\frac{2N}{d+1}\log(e(d+1))+\frac{2N_\ast}w\log(e(1+w/2))}
\end{equation}
leaves per branch; with the standard choice this is $2^{O(N_\ast\log\log N_\ast/\log N_\ast)}$. For a leaf put $N_1=|Y_1|\le2N$ and
\[
D_1=\{\xi_1\in\{0,1\}^{Y_1}:\psCost(\xi_1\cup\alpha)\le\theta\},\quad\mathcal W_1(\xi_1)=\mathcal W(\xi_1\cup\alpha),\quad Z_{\rm leaf}=\sum_{\xi_1\in D_1}[\Psi_1(\xi_1)]\,\mathcal W_1(\xi_1).
\]
Let $P_1^0=N_1+N+\lceil2N\log d\rceil+\lceil2q_{\max}\log N\rceil+2$. By Theorem~\ref{ps:sparsify}(a), $0\le Z_{\rm leaf}<2^{P_1^0-1}$.

\begin{corollary}\label{ps:leafcor}
$\mathcal J$ is feasible iff some branch $\mathfrak B$ and some leaf satisfy $Z_{\rm leaf}\ne0$.
\end{corollary}
\begin{proof}
Combine Lemmas~\ref{ps:step1} and~\ref{ps:width}, applied with $F(\xi)=[\psCost(\xi)\le\theta]\mathcal W(\xi)$, and nonnegativity.
\end{proof}

\paragraph{Step 3: Stage-1 parity filter.}
Fix a leaf, and let $V_1(\xi_1)=\{i:C_i(\xi_1)=0\}$ be the set of clauses falsified by $\xi_1$. The parity filter is calibrated by the global size $N_\ast$ rather than by $N_1$: the leaf may have few free variables but many clauses. Put $L_1=\lceil\log(m_1+2)\rceil$, let $v_1$ be the largest power of two at most $\lfloor N_\ast/L_1\rfloor$, and set
\[
\beta_1=N_1+(v_1+1)L_1+2,\qquad\bar r_1=4\beta_1,\qquad\bar t_1=L_1+\lceil32\bar r_1/(15v_1)\rceil+2,\qquad P_1=\max\{P_1^0,\beta_1\}.
\]
By~\eqref{ps:eq-m1}, $L_1\le2\log N_\ast+2$, so $N_\ast/L_1\ge4$, $v_1\ge4$ and $v_1>N_\ast/(4L_1)$. Hence $N_\ast/4\le\beta_1\le4N_\ast$, $\bar t_1\le140L_1$, and the sets of Lemma~\ref{ps:checkfam} have size at most $16m_1/v_1\le64L_1m_1/N_\ast\le128dL_1$. Lemma~\ref{ps:certify} applies to $(\mathcal D,M,V,v,L,\beta)=(D_1,m_1,V_1,v_1,L_1,\beta_1)$, because $|D_1|\le2^{N_1}$. Write $X^{(1)}(\Lambda)$ for the corresponding quantity $X$.

For a list $\Lambda=(\Lambda_1,\dots,\Lambda_r)$ with $r\le\bar r_1$, sets of size at most $16m_1/v_1$ and loads at most $\bar t_1+2$, a function $\alpha_1:\{0,\dots,v_1+1\}\to\{-1,0,1\}$, and $\omega:D_1\to\psZ$, define the \emph{Stage-1 sum}
\[
S_1(\Lambda;\alpha_1,\omega)=\sum_{\xi_1\in D_1}\omega(\xi_1)\sum_{A_0\subseteq V_1(\xi_1),|A_0|\le v_1+1}\alpha_1(|A_0|)\prod_{j=1}^r\bigl[|V_1(\xi_1)\cap\Lambda_j|\text{ even}\bigr].
\]
With $\alpha_1(s)=[s=v_1+1]$ and $\omega\equiv1$ this is $X^{(1)}(\Lambda)$ (\emph{mode c1}). With $\alpha_1(s)=(-1)^s[s\le v_1]$ and $\omega=\mathcal W_1$ (\emph{mode e1}), Lemma~\ref{ps:certify}(c) gives $S_1(\Lambda;\alpha_1,\mathcal W_1)=Z_{\rm leaf}$ whenever $X^{(1)}(\Lambda)=0$. Since $\beta_1\le P_1$, it suffices to compute Stage-1 sums modulo $2^{P_1}$.

\paragraph{Two-adic collapse and high-degree branching.}
Put $O_1=O_1(\Lambda)=\{(i,0):i\in[m_1]\}\sqcup\{(i,j):j\in[r],i\in\Lambda_j\}$, so $|O_1|\le m_1(\bar t_1+3)$, and $B_1=v_1+1+P_1+\bar r_1$. For $z\in\{0,1\}^{O_1}$ let $|z_0|=\sum_iz_{(i,0)}$, $|z_j|=\sum_{i\in\Lambda_j}z_{(i,j)}$ and
\[
W_{\rm act}(z)=\alpha_1(|z_0|)\prod_{j=1}^r\sigma_{|z_j|},\qquad\Psi_0(\xi_1,z)=\prod_{(i,j):z_{(i,j)}=1}[C_i(\xi_1)=0].
\]
Thus $\Psi_0$ is the conjunction of the $M_0\le w|O_1|$ two-literal clauses $\neg z_{(i,j)}\vee\neg\ell$ ($\ell\in C_i$). Let $\mathcal Z_1=\{z:|z|\le B_1,\ |z_0|\le v_1+1\}$. Encoding $A_j$ as $\{i:z_{(i,j)}=1\}$, Lemma~\ref{ps:twoadic} (with $a=v_1+1$, $p=P_1$, $B_*=B_1$) gives
\begin{equation}\label{ps:eq-s1collapse}
S_1(\Lambda;\alpha_1,\omega)\equiv\sum_{\xi_1\in D_1}\sum_{z\in\mathcal Z_1}\omega(\xi_1)W_{\rm act}(z)\Psi_0(\xi_1,z)\pmod{2^{P_1}}.
\end{equation}
Every clause of $\Psi_0$ contains exactly one variable of $Y_1$. Let $\Delta=\lceil4M_0/N_\ast\rceil X$ and $H_{\rm hi}=\{y\in Y_1:\deg_{\Psi_0}(y)>\Delta\}$, so $|H_{\rm hi}|<M_0/\Delta\le N_\ast/(4X)$. For $\rho_h\in\{0,1\}^{H_{\rm hi}}$, let $Y_2=Y_1\setminus H_{\rm hi}$. Let $O_1'\subseteq O_1$ consist of those $(i,j)$ such that no literal of $C_i$ on $H_{\rm hi}$ is true under $\rho_h$; the other activation bits are \emph{pinned} to $0$. Let $\Psi'_0$ be the list $(D_1,\dots,D_{M'_0})$ of the clauses $\neg z_o\vee\neg\ell$ of $\Psi_0$ with $o\in O_1'$ and the variable of $\ell$ in $Y_2$. Then $\Psi_0(\xi_2\cup\rho_h,z)=[z|_{O_1\setminus O_1'}=0]\,\Psi_0'(\xi_2,z|_{O_1'})$, and every variable of $Y_2\sqcup O_1'$ occurs in at most $\Delta$ clauses of $\Psi'_0$ (an activation bit occurs in at most $w\le X\le\Delta$). Put
\[
D'_0(\rho_h)=\{(\xi_2,z)\in\{0,1\}^{Y_2}\times\{0,1\}^{O'_1}:\xi_2\cup\rho_h\in D_1,\ |z|\le B_1,\ |z_0|\le v_1+1\}.
\]
By Lemma~\ref{ps:elem}(a), $|D_0'(\rho_h)|\le2^{u_0}$ with $u_0:=N_1+\lceil B_1\log(e(1+m_1(\bar t_1+3)/B_1))\rceil$. Then~\eqref{ps:eq-s1collapse} becomes
\begin{equation}\label{ps:eq-s1hi}
S_1(\Lambda;\alpha_1,\omega)\equiv\sum_{\rho_h}\ \sum_{(\xi_2,z)\in D_0'(\rho_h)}\omega(\xi_2\cup\rho_h)\,W_{\rm act}(z)\,\Psi_0'(\xi_2,z)\pmod{2^{P_1}}.
\end{equation}

\paragraph{Step 4: Stage-2 parity filter.}
Fix $(\Lambda,\rho_h)$. Each clause $D_e$ is $\neg z_{o(e)}\vee\neg\ell_e$, so $D_e(\xi_2,z)=0$ iff $z_{o(e)}=1$ and $\ell_e(\xi_2)=1$. Let $V_2(\xi_2,z)=\{e:D_e(\xi_2,z)=0\}$. Put $L_2=\lceil\log(M_0+2)\rceil$, let $v_2$ be the largest power of two at most $\max\{2,\lfloor u_0/L_2\rfloor\}$, and set $\beta_2=u_0+(v_2+1)L_2+2$, $\bar r_2=4\beta_2$, $\bar t_2=L_2+\lceil32\bar r_2/(15v_2)\rceil+2$. If $M_0'\ge1$, Lemma~\ref{ps:certify} applies to $(D'_0(\rho_h),M'_0,V_2,v_2,L_2,\beta_2)$; write $X^{(2)}$ for its $X$. (If $M'_0=0$ take $\Lambda'=\emptyset$ below.) For a list $\Lambda'$ with $r'\le\bar r_2$ entries, sets of size at most $16M'_0/v_2$ and loads at most $\bar t_2+2$, for $\alpha_2:\{0,\dots,v_2+1\}\to\{-1,0,1\}$ and $\omega_2:D'_0(\rho_h)\to\psZ$, define
\[
S_2(\Lambda';\alpha_2,\omega_2)=\sum_{(\xi_2,z)\in D'_0(\rho_h)}\omega_2(\xi_2,z)\sum_{E_0\subseteq V_2,|E_0|\le v_2+1}\alpha_2(|E_0|)\prod_{j=1}^{r'}\bigl[|V_2\cap\Lambda'_j|\text{ even}\bigr],
\]
where $V_2=V_2(\xi_2,z)$. Let $p_2=\max\{\beta_2,P_1\}$, $B_2=v_2+1+p_2+\bar r_2$, $O_2=\{(e,0)\}\sqcup\{(e,j):e\in\Lambda'_j\}$ (so $|O_2|\le M_0(\bar t_2+3)$), and for $z'\in\{0,1\}^{O_2}$ put
\[
W_{\rm mk}(z')=\alpha_2(|z'_0|)\prod_{j=1}^{r'}\sigma_{|z'_j|},\qquad\Psi_1(\xi_2,z,z')=\prod_{(e,j):z'_{(e,j)}=1}[z_{o(e)}=1]\,[\ell_e(\xi_2)=1],
\]
and $\mathcal Z_2=\{z':|z'|\le B_2,|z'_0|\le v_2+1\}$. By Lemma~\ref{ps:twoadic},
\begin{equation}\label{ps:eq-TZ}
S_2(\Lambda';\alpha_2,\omega_2)\equiv T^{\psZ}:=\sum_{(\xi_2,z)\in D'_0(\rho_h)}\ \sum_{z'\in\mathcal Z_2}\omega_2(\xi_2,z)\,W_{\rm mk}(z')\,\Psi_1(\xi_2,z,z')\pmod{2^{p_2}}.
\end{equation}
We use three \emph{modes}:
\begin{itemize}
\item (c2): $\omega_2\equiv1$ and $\alpha_2(s)=[s=v_2+1]$; then $S_2=X^{(2)}(\Lambda')$.
\item (e2c1): $\omega_2=W_{\rm act}$ with $\alpha_1$ of mode c1, and $\alpha_2(s)=(-1)^s[s\le v_2]$.
\item (e2e1): $\omega_2(\xi_2,z)=\mathcal W_1(\xi_2\cup\rho_h)W_{\rm act}(z)$ with $\alpha_1$ of mode e1, and $\alpha_2(s)=(-1)^s[s\le v_2]$.
\end{itemize}
If $X^{(2)}(\Lambda')=0$, Lemma~\ref{ps:certify}(c) shows that in modes e2c1 and e2e1
\[
S_2(\Lambda';\alpha_2,\omega_2)=\sum_{(\xi_2,z)\in D'_0(\rho_h)}\omega(\xi_2\cup\rho_h)\,W_{\rm act}(z)\,\Psi'_0(\xi_2,z)
\]
exactly. This is the inner sum of~\eqref{ps:eq-s1hi}.

\paragraph{Leaf algorithm.}
Given an oracle for $T^{\psZ}\bmod2^{p_2}$ in each mode, process a leaf as follows.
\begin{enumerate}
\item Run Lemma~\ref{ps:certify}(b) for Stage~1. Its oracle computes $X^{(1)}(\Lambda)\bmod2^{\beta_1}$ as follows: for every $\rho_h$, first run Lemma~\ref{ps:certify}(b) for Stage~2 with oracle $T^{\psZ}$ in mode c2 to get $\Lambda'$ with $X^{(2)}(\Lambda')=0$, then add $T^{\psZ}$ in mode e2c1 modulo $2^{P_1}$.
\item With the resulting $\Lambda^{(1)}$, compute $Z_{\rm leaf}\bmod2^{P_1}$ in the same way, using mode e2e1 in place of e2c1.
\end{enumerate}
By~\eqref{ps:eq-s1hi}, \eqref{ps:eq-TZ}, Lemma~\ref{ps:certify}(c), and $p_2\ge P_1\ge\beta_1$, both computations are correct. Since $0\le Z_{\rm leaf}<2^{P_1}$, $Z_{\rm leaf}$ is recovered exactly.

\begin{lemma}[Sizes]\label{ps:sizes}
Put $\Lambda_d=\log d+\log\log N_\ast$ and $\Pi=d^2wX\log^3N_\ast$. For $N_\ast\ge N_{\rm thr}$ the following hold with absolute implied constants, for every leaf and every list $\Lambda$ occurring above:
$m_1=O(dN_\ast)$, $|O_1|=O(dN_\ast\log N_\ast)$, $P_1,B_1=O(N_\ast\log d)$, $B_1\ge N_\ast$, $u_0=O(N_\ast\log d\cdot\Lambda_d)$, $u_0\ge N_\ast$, $M_0=O(wdN_\ast\log N_\ast)$, $\Delta=O(wdX\log N_\ast)$, $\bar t_2=O(\log N_\ast)$, $16M_0/v_2=O(wd\log^2N_\ast)$, $|O_2|=O(wdN_\ast\log^2N_\ast)$, $p_2,B_2=O(N_\ast\log d\cdot\Lambda_d)$, and $B_1,B_2\le N_\ast^2$. Every activation group has $O(d\log N_\ast)$ elements and every mark group $O(wd\log^2N_\ast)$. With the standard choice, $\log d,\Lambda_d=O(\log\log N_\ast)$ and $\Pi=O(\log^{10}N_\ast)$.
\end{lemma}
\begin{proof}
By~\eqref{ps:eq-m1}, $m_1\le2dN_\ast$. Since $\bar t_1\le140L_1$ and $L_1=O(\log N_\ast)$, $|O_1|\le m_1(\bar t_1+3)=O(dN_\ast\log N_\ast)$. Next $P_1^0\le3N+2N\log d+2q_{\max}\log N+4=O(N_\ast\log d)$, as $q_{\max}\log N\le N\log N/d\le N$, and $\beta_1\le4N_\ast$, which gives $P_1$. Then $B_1\le v_1+1+P_1+16N_\ast=O(N_\ast\log d)$, and $B_1\ge\bar r_1=4\beta_1\ge N_\ast$. Since $|O_1|/B_1=O(d\log N_\ast)$, $u_0\le N_1+B_1\log(e(1+O(d\log N_\ast)))+1=O(N_\ast\log d\cdot\Lambda_d)$, and $u_0\ge B_1\ge N_\ast$. Then $M_0\le w|O_1|$ and $\Delta\le(4M_0/N_\ast+1)X$. Since $u_0/L_2\ge4$, $v_2>u_0/(4L_2)$; so $\beta_2\le3u_0$, $\bar r_2/v_2=O(L_2)$, $\bar t_2=O(\log N_\ast)$, and $16M_0/v_2\le64L_2M_0/u_0\le64L_2M_0/N_\ast=O(wd\log^2N_\ast)$. The bounds on $|O_2|\le M_0(\bar t_2+3)$, $p_2$ and $B_2$ follow, and $B_1,B_2\le N_\ast^2$ since $d\le N_\ast$. Activation groups have at most $\max\{1,16m_1/v_1\}=O(d\log N_\ast)$ elements and mark groups at most $\max\{1,16M_0/v_2\}$.
\end{proof}

\subsection{The coupled network}\label{ps:sec-net}

It remains to compute $T^{\psZ}$ of~\eqref{ps:eq-TZ} exactly, for fixed $(\mathfrak B,\text{leaf},\Lambda,\rho_h,\Lambda')$ and a mode. We write it as a sum of values of networks on $[g]$ whose total is $O(N_\ast\log d\cdot(\log d+\log\log N_\ast)^2)$, which is $O(N_\ast(\log\log N_\ast)^3)$ with the standard choice. The variables, activation bits and mark bits are spread evenly over the $g$ nodes. A mark at one node talks to the variables of its clause at other nodes through \emph{mark channels}, which transmit only the set of active incidences in combinadic form, so their capacity is governed by the number of active marks rather than by the number of potential incidences. A chain register passes running totals (cost and Hamming weights) from node to node. In mode e2e1, the arborescence expansion of $\mathcal W_1$ is distributed in the same way. Each vertex stores its successor $f(v)$ and, when it lies on a cycle of the permutation, also its predecessor. The predecessor lets the node holding a vertex check its in-degree under the permutation and compute its sign contribution from local data.

\begin{lemma}[Block-local sign of a permutation]\label{ps:blocksign}
Let $\sigma$ be a permutation of a finite set $\mathcal U=\mathcal B_0\sqcup\mathcal B_1\sqcup\dots\sqcup\mathcal B_g$, let $\psblk(x)$ be the index of the block containing $x$, and let $\prec$ be a total order on $\mathcal U$ with $\psblk(x)<\psblk(y)\Rightarrow x\prec y$. For each $b$ put
\begin{align*}
I_b&=\#\{(x,y)\in\mathcal B_b^2:x\prec y,\ \sigma(y)\prec\sigma(x)\},\\
J_b&=\#\{(u,u')\in\mathcal B_b^2:u'\prec u,\ \psblk(\sigma^{-1}(u))<\psblk(\sigma^{-1}(u'))\},\\
p_{b,k}&=\#\{x\in\mathcal B_b:\psblk(\sigma(x))=k\}\bmod2,
\end{align*}
$R_b(k')=\sum_{k>k'}p_{b,k}\bmod2$, and $D_b=\sum_{a<b}R_a\in\mathbb F_2^{\{0,\dots,g\}}$. Then
\[
\pssgn(\sigma)=\prod_{b=0}^g(-1)^{I_b+J_b+\sum_{k'}p_{b,k'}D_b(k')}.
\]
\end{lemma}
\begin{proof}
$\pssgn(\sigma)=(-1)^{\rm inv}$, where inv counts pairs $x\prec y$ with $\sigma(y)\prec\sigma(x)$. Such a pair is of one of three disjoint kinds. (1) $\psblk(x)=\psblk(y)$: counted by $\sum_bI_b$. (2) $\psblk(x)<\psblk(y)$ and $\sigma(x),\sigma(y)$ lie in a common block $b$: then $(u,u')=(\sigma(x),\sigma(y))$ ranges bijectively over the pairs counted by $J_b$. (3) $\psblk(x)=a<b=\psblk(y)$ and $\psblk(\sigma(x))=k\ne k'=\psblk(\sigma(y))$: this is an inversion iff $k>k'$. Its parity is $\sum_{a<b}\sum_{k>k'}p_{a,k}p_{b,k'}=\sum_b\sum_{k'}p_{b,k'}D_b(k')$.
\end{proof}

\paragraph{Tree expansion of $\mathcal W_1$.}
For a full assignment with set $A$ and vector $\eta$ we have $W_{\rm in}\subseteq A\subseteq V\setminus F$: the unit clauses $(x_v)$, $v\in W_{\rm in}$, and $(\neg x_v)$, $v\in F$, of Step~1 are fixed by steps of rule (A1) of Lemma~\ref{ps:width} taken before any other step, so $\alpha$ fixes these variables accordingly at every leaf (a unit clause leaves the list only when it is satisfied, and a node where it becomes empty is dead). Then Lemma~\ref{ps:arb} expands $\mathcal W_{\mathfrak B}(A,\eta)$ as follows. \emph{Stage~2:} $\tau(H_{\rm virt}(A,\eta),w^*_1)$ is a sum over $(f_2,s_2,\pi_2)\in\mathcal C(H_{\rm virt}(A,\eta),w^*_1)$. \emph{Stage~1}, present only if $r\ge2$: $\Phi_{\mathfrak B}(A)$ is a sum over $U_1\subseteq U''\cap A$, encoded by bits $u(v)\le x_v$, and over $(f_1,s_1,\pi_1)\in\mathcal C(H_{\rm core}[\mathcal S\sqcup U_1],w^*_1)$. Each term carries the sign $\prod_\iota\pssgn(\sigma_\iota)(-1)^{|s_\iota^{-1}(1)|}$. Call $y\in U''$ \emph{active} in stage~$\iota$ if $x_y=1$ ($\iota=2$) or $u(y)=1$ ($\iota=1$); the supervertices are always active, and $w^*_1$ is the root. A \emph{pointer tuple} $\pi_{\rm sup}$ lists, for each stage $\iota$ and $j\in\{2,\dots,r\}$, the value $f_\iota(w^*_j)\in N_{H_{\rm core}}(w^*_j)\subseteq U''$, the bit $s_\iota(w^*_j)$, and, if that bit is $1$, the vertex $\pi_\iota(w^*_j)\in N_{H_{\rm core}}(w^*_j)$. There are at most $(N(N+1))^{2(r-1)}\le2^{8N\log(2N)/(d+1)}$ pointer tuples, which is at most $2^{9N/\log N_\ast}$ with the standard choice. For a slot $v\in U''$ let ${\rm Out}_1(v)=N_{H_{\rm core}}(v)$, ${\rm Out}_2(v)=N_{H_{\rm core}}(v)\cup\{w^*_1\}$ and ${\rm In}(v)=N_{H_{\rm core}}(v)\setminus\{w^*_1\}$; each has at most $d$ elements by Theorem~\ref{ps:sparsify}.

\paragraph{Layout.}
Let $K=K_\ell$ and $g=3K^8$, with $\ell$ chosen by the caller (in Section~\ref{ps:sec-cx}, or in Section~\ref{ps:sec-gen}). Order $V$ and assign the $i$-th vertex to node $1+(i\bmod g)$; let ${\rm Vert}_a$ be the vertices of node $a$, so $|{\rm Vert}_a|\le\lceil N/g\rceil$. Put ${\rm Var}_a=Y_2\cap\{x_v,\eta_v:v\in{\rm Vert}_a\}$ and ${\rm Slot}_a=U''\cap{\rm Vert}_a$. The \emph{activation groups} are the singletons $\{(i,0)\}\cap O_1'$ and the blocks $O'_1\cap\{(i,j):i\in\Lambda_j\}$. Assign them one by one to a node currently holding the fewest activation bits, giving sets ${\rm Act}_a$ with $|{\rm Act}_a|\le|O_1|/g+16m_1/v_1+1$. Similarly assign the \emph{mark groups}, the singletons $\{(e,0)\}$ and blocks $\{(e,j):e\in\Lambda'_j\}$, to get sets ${\rm Mark}_a$ with $|{\rm Mark}_a|\le|O_2|/g+16M_0/v_2+1$. For signs (mode e2e1) let $\mathcal U=\{1,2\}\times(\mathcal S\sqcup U'')$, with blocks $\mathcal B_0=\{1,2\}\times\mathcal S$ and $\mathcal B_a=\{1,2\}\times{\rm Slot}_a$, and fix an order $\prec$ compatible with the blocks. Inactive slots and inactive stages are fixed points. If $r=1$, drop stage~1 throughout.

Write $\theta'=\theta-\sum\{c(v):x_v\text{ fixed to }1\text{ by }\alpha\text{ or }\rho_h\}+(2^B-1)\cdot\#\{v:x_v\in Y_2\}$, and let $b_c=B+2+\lceil\log N\rceil$. Then $c(A)\le\theta$ iff $\kappa:=\sum_{x_v\in Y_2}(c(v)x_v+2^B-1)\le\theta'$, and $0\le\kappa<2^{b_c}$. If $\theta'<0$ then $T^{\psZ}=0$; if $\theta'\ge2^{b_c}$, replace $\theta'$ by $2^{b_c}-1$. Let $\tilde b=b_c+4(2\lceil\log N_\ast\rceil+1)$ be the bit length of a \emph{chain register} $\Sigma=(\kappa,h^{1,0},h^1,h^{2,0},h^2)$. Its \emph{range} is $\kappa<2^{b_c}$, $h^{1,0}\le v_1+1$, $h^1\le B_1$, $h^{2,0}\le v_2+1$, $h^2\le B_2$.

\paragraph{The network $\mathcal N=\mathcal N(\pi_{\rm sup},\pi)$.}
A \emph{profile} $\pi$ consists of integers $\mu^{\rm mk}_{a\to b}$ and, in mode e2e1, $\mu^\iota_{a\to b}$, for ordered pairs $a\ne b$ and stages $\iota$, with $\sum\mu^{\rm mk}_{a\to b}\le2B_2$ and $\sum_{a\ne b}\mu^\iota_{a\to b}\le N$ for each $\iota$. In modes c2 and e2c1 there is no pointer tuple, no tree data and no $D$-register.

\emph{Settings.} A setting $z_a$ of node $a$ consists of:
\begin{enumerate}[label=(S\arabic*)]
\item the values of the variables in ${\rm Var}_a$, of the activation bits in ${\rm Act}_a$, and of the mark bits in ${\rm Mark}_a$;
\item (mode e2e1) for each $v\in{\rm Slot}_a$: the bit $u(v)$ (if $r\ge2$), and for each stage $\iota$ a triple $(f_\iota(v),s_\iota(v),\pi_\iota(v))$ with $f_\iota(v)\in{\rm Out}_\iota(v)\cup\{\bot\}$, $s_\iota(v)\in\{0,1\}$ and $\pi_\iota(v)\in{\rm In}(v)\cup\{\bot\}$;
\item an incoming chain register $\Sigma^{\rm in}_a$ and, in mode e2e1, a register $D^{\rm in}_a\in\mathbb F_2^{\{0,\dots,g\}}$.
\end{enumerate}
Variables fixed by $\alpha$ or $\rho_h$ are constants known to every node. From $z_a$, node $a$ computes $\Sigma^{\rm out}_a=\Sigma^{\rm in}_a+\delta_a$, where $\delta_a$ adds $\sum_{x_v\in{\rm Var}_a}(c(v)x_v+2^B-1)$ to $\kappa$, the numbers of ones among the singleton and among all activation bits of ${\rm Act}_a$ to $h^{1,0}$ and $h^1$, and likewise for marks to $h^{2,0}$ and $h^2$. In mode e2e1, it also computes $\sigma_\iota(y)=f_\iota(y)$ if $s_\iota(y)=1$ and $\sigma_\iota(y)=y$ otherwise, $\sigma_\iota^{-1}(y)=\pi_\iota(y)$ if $s_\iota(y)=1$ and $\sigma_\iota^{-1}(y)=y$ otherwise, then $I_a,J_a,p_{a,\cdot},R_a$ of Lemma~\ref{ps:blocksign} for $\mathcal B_a$, and $D^{\rm out}_a=D^{\rm in}_a+R_a$.

\emph{Node weights.} $W_a(z_a)$ is the product of the following factors.
\begin{enumerate}[label=(W\arabic*)]
\item \emph{Range and start:} $[\Sigma^{\rm out}_a\text{ in range}]$; for $a=1$, also $[\Sigma^{\rm in}_1=0]$ and, in mode e2e1, $[D^{\rm in}_1=R_0]$, where $R_0$ is computed from $\pi_{\rm sup}$ for the block $\mathcal B_0$.
\item \emph{Local marks:} for every mark $(e,j)\in{\rm Mark}_a$ with value $1$, each of the two conditions $z_{o(e)}=1$ and $\ell_e=1$ whose variable lies in ${\rm Var}_a\sqcup{\rm Act}_a$ holds. Conditions on fixed variables are evaluated directly.
\item \emph{Local tree validity} (mode e2e1), for each $v\in{\rm Slot}_a$ and stage $\iota$:
\begin{itemize}
\item $u(v)\le x_v$;
\item if $v$ is inactive then $(f_\iota,s_\iota,\pi_\iota)(v)=(\bot,0,\bot)$; if active then $f_\iota(v)\ne\bot$, and $\pi_\iota(v)\ne\bot$ iff $s_\iota(v)=1$;
\item if $f_2(v)=w^*_1$ then $w^*_1\in N_{H_{\rm core}}(v)$ or $\eta_v=1$;
\item if $s_\iota(v)=1$ then $f_\iota(v)\ne w^*_1$;
\item if $f_\iota(v)=u\in{\rm Slot}_a$: $u$ is active, and $s_\iota(v)=1$ implies $s_\iota(u)=1$ and $\pi_\iota(u)=v$;
\item if $s_\iota(v)=1$ and $\pi_\iota(v)=y\in{\rm Slot}_a$: $s_\iota(y)=1$ and $f_\iota(y)=v$;
\item consistency with $\pi_{\rm sup}$: if $s_\iota(v)=1$ and $f_\iota(v)=w^*_j$ ($j\ge2$), then $s_\iota(w^*_j)=1$ and $\pi_\iota(w^*_j)=v$; if $s_\iota(v)=1$ and $\pi_\iota(v)=w^*_j$, then $s_\iota(w^*_j)=1$ and $f_\iota(w^*_j)=v$; if $f_\iota(w^*_j)=v$, then $v$ is active, and $s_\iota(w^*_j)=1$ implies $s_\iota(v)=1$ and $\pi_\iota(v)=w^*_j$; if $s_\iota(w^*_j)=1$ and $\pi_\iota(w^*_j)=v$, then $s_\iota(v)=1$ and $f_\iota(v)=w^*_j$.
\end{itemize}
\item \emph{Weights:} $\prod\sigma_{|z'_j|}$ over the mark blocks in ${\rm Mark}_a$; in modes e2c1 and e2e1 also $\prod\sigma_{|z_j|}$ over the activation blocks in ${\rm Act}_a$; in mode e2e1 also $\prod_{v,\iota}(-1)^{s_\iota(v)}\cdot(-1)^{I_a+J_a+\sum_{k'}p_{a,k'}D^{\rm in}_a(k')}$, and for $a=1$ the constant $\varepsilon_0(\pi_{\rm sup})=(-1)^{I_0+J_0}\prod_{\iota,j}(-1)^{s_\iota(w^*_j)}$ computed from $\pi_{\rm sup}$.
\item \emph{Terminal factors at $a=g$:} $[\kappa^{\rm out}_g\le\theta']\cdot\alpha_2(h^{2,0,{\rm out}}_g)$, and in modes e2c1 and e2e1 also $\alpha_1(h^{1,0,{\rm out}}_g)$.
\end{enumerate}

\emph{Edge functions.} For $a<b$ put $\Psi_{a,b}=\mathrm{Mk}_{a\to b}\,\mathrm{Mk}_{b\to a}\,\prod_\iota\mathrm{Tr}^\iota_{a\to b}\mathrm{Tr}^\iota_{b\to a}\cdot(\mathrm{Ch}_a\text{ if }b=a+1)$, where the factors are defined as follows.
\begin{itemize}
\item \emph{Mark channels.} Let $\mathcal T^{\rm mk}_{a\to b}$ be the canonically ordered set of incidences $(o',\lambda)$ with $o'=(e,j)\in{\rm Mark}_a$ and $\lambda$ one of the conditions $z_{o(e)}=1$, $\ell_e=1$ whose variable lies in ${\rm Var}_b\sqcup{\rm Act}_b$. Let $S^{\rm mk}_{a\to b}(z_a)=\{(o',\lambda)\in\mathcal T^{\rm mk}_{a\to b}:z'_{o'}=1\}$ and
\[
\mathrm{Mk}_{a\to b}(z_a,z_b)=\bigl[|S^{\rm mk}_{a\to b}(z_a)|=\mu^{\rm mk}_{a\to b}\bigr]\prod_{(o',\lambda)\in S^{\rm mk}_{a\to b}(z_a)}[\lambda\text{ holds in }z_b].
\]
It factors through $c^{\rm mk}_{a\to b}=\lceil\log\binom{|\mathcal T^{\rm mk}_{a\to b}|}{\mu^{\rm mk}_{a\to b}}\rceil$ bits via $f(z_a,\theta)=[S^{\rm mk}_{a\to b}(z_a)=\mathcal A_\theta]$ and $f'(z_b,\theta)=\prod_{(o',\lambda)\in\mathcal A_\theta}[\lambda\text{ holds in }z_b]$. Here $\mathcal A_\theta$ is the $\mu^{\rm mk}_{a\to b}$-subset of colexicographic rank $\theta$ (Lemma~\ref{ps:elem}(d)), and $f=f'=0$ if $\theta\ge\binom{|\mathcal T^{\rm mk}|}{\mu^{\rm mk}}$.
\item \emph{Tree channels} (mode e2e1). Let $\mathcal T^{\rm tr}_{a\to b}=\{(y,u):y\in{\rm Slot}_a,u\in{\rm Slot}_b,\{y,u\}\in E(G)\}$. Let $S^\iota_{a\to b}(z_a)=\{(y,f_\iota(y)):y\in{\rm Slot}_a\text{ active},\ f_\iota(y)\in{\rm Slot}_b\}$ and $S^{\iota,\sigma}_{a\to b}(z_a)=\{(y,u)\in S^\iota_{a\to b}(z_a):s_\iota(y)=1\}$. Then $\mathrm{Tr}^\iota_{a\to b}(z_a,z_b)$ is the product of $[|S^\iota_{a\to b}(z_a)|=\mu^\iota_{a\to b}]$ with the indicators that
\begin{itemize}
\item every $u$ with $(y,u)\in S^\iota_{a\to b}$ is active in $z_b$;
\item every $(y,u)\in S^{\iota,\sigma}_{a\to b}$ has $s_\iota(u)=1$ and $\pi_\iota(u)=y$ in $z_b$;
\item every $u\in{\rm Slot}_b$ with $s_\iota(u)=1$ and $\pi_\iota(u)\in{\rm Slot}_a$ has $(\pi_\iota(u),u)\in S^{\iota,\sigma}_{a\to b}(z_a)$.
\end{itemize}
It factors through $c^\iota_{a\to b}=\lceil\log\binom{|\mathcal T^{\rm tr}_{a\to b}|}{\mu^\iota_{a\to b}}\rceil+\mu^\iota_{a\to b}$ bits. The first part of $\theta$ ranks the set $S^\iota_{a\to b}$, the second part is the indicator vector of $S^{\iota,\sigma}_{a\to b}$ inside it, and $f'$ evaluates the three conditions with the decoded sets.
\item \emph{Chain.} $\mathrm{Ch}_a(z_a,z_{a+1})=[\Sigma^{\rm out}_a=\Sigma^{\rm in}_{a+1}]$, times $[D^{\rm out}_a=D^{\rm in}_{a+1}]$ in mode e2e1. It factors through $\tilde b+g+1$ bits (Definition~\ref{ps:def-ant}(a)).
\end{itemize}
The capacity of $\{a,b\}$ is $c_{a,b}=c^{\rm mk}_{a\to b}+c^{\rm mk}_{b\to a}+\sum_\iota(c^\iota_{a\to b}+c^\iota_{b\to a})+[b=a+1](\tilde b+g+1)$. Profiles with some $\mu>|\mathcal T|$ give value $0$ and are skipped.

\begin{lemma}[Network identity]\label{ps:netvalue}
In modes c2 and e2c1, $\sum_\pi Z(\mathcal N(\pi))=T^{\psZ}$. In mode e2e1, $\sum_{\pi_{\rm sup}}\sum_\pi Z(\mathcal N(\pi_{\rm sup},\pi))=T^{\psZ}$.
\end{lemma}
\begin{proof}
Call a \emph{configuration} a tuple $(\xi_2,z,z')\in\{0,1\}^{Y_2}\times\{0,1\}^{O_1'}\times\{0,1\}^{O_2}$; in mode e2e1 it also includes $\pi_{\rm sup}$, the bits $u$, and the slot triples. A configuration determines all node settings except the registers $\Sigma^{\rm in}_a,D^{\rm in}_a$. The factors (W1) and Ch force these registers to be the prefix sums $\sum_{a'<a}\delta_{a'}$ and $R_0+\sum_{0<a'<a}R_{a'}$. So the setting tuples with nonzero product correspond bijectively to configurations satisfying all factor conditions. The mark channels and (W2) together say exactly $\Psi_1(\xi_2,z,z')=1$. The range and terminal factors say $(\xi_2,z)\in D'_0(\rho_h)$ (the pinned activation bits being absent) and $z'\in\mathcal Z_2$, using $c(A)\le\theta\Leftrightarrow\kappa\le\theta'$. The weights (W4), (W5) multiply to $W_{\rm mk}(z')$, times $W_{\rm act}(z)$ in modes e2c1 and e2e1.

In mode e2e1, consider the conditions of Lemma~\ref{ps:arb} for $Q_2=H_{\rm virt}(A,\eta)$ and $Q_1=H_{\rm core}[\mathcal S\sqcup U_1]$ with $U_1=\{v:u(v)=1\}\subseteq U''\cap A$. Each condition involves either one slot and $\pi_{\rm sup}$, or one slot together with its image or its preimage. It is therefore checked by (W3) when both slots lie in the same node, and by exactly one tree channel otherwise. Here: an arc $v\to u$ of $Q_\iota$ with $u\in U''$ is a core edge, which is an edge of $G[U'']$; arcs into $w^*_1$ in $Q_2$ are allowed iff $w^*_1\in N_{H_{\rm core}}(v)$ or $\eta_v=1$; arcs from $w^*_j$ go to active core neighbours. Hence the indicator conditions hold iff $(f_\iota,s_\iota,\pi_\iota)$ together with $\pi_{\rm sup}$ lies in $\mathcal C(Q_\iota,w^*_1)$ for each $\iota$. The sign factors are evaluated only on configurations accepted by (W3) and the tree channels, where $\pi_\iota=\sigma_\iota^{-1}$. By Lemma~\ref{ps:blocksign} applied to $\sigma_1\sqcup\sigma_2$ on $\mathcal U$, extended by the identity on inactive vertices, the sign factors multiply to $\pssgn(\sigma_1)\pssgn(\sigma_2)(-1)^{|s_1^{-1}(1)|+|s_2^{-1}(1)|}$. The block-$0$ terms enter through $\varepsilon_0$ and $D^{\rm in}_1=R_0$; the triples of $\mathcal B_0$ are determined by $\pi_{\rm sup}$, and $D_0=0$. Summing over all tree data therefore gives $\mathcal W_{\mathfrak B}(A,\eta)=\mathcal W_1(\xi_2\cup\rho_h)$ by Lemma~\ref{ps:arb} and the definition of $\mathcal W_{\mathfrak B}$.

Finally, every configuration has exactly one profile with nonzero channel factors. It satisfies $\sum\mu^{\rm mk}\le2|z'|\le2B_2$, since each mark has two incidences, and $\sum_{a\ne b}\mu^\iota\le|U''|\le N$. Summing over profiles gives the claim.
\end{proof}

\begin{lemma}[Network parameters]\label{ps:netparams}
There is an absolute constant $C_*$ such that, for $N_\ast\ge N_{\rm thr}$, every $\mathcal N$ above is a network in the sense of Definition~\ref{ps:def-ant}(b) with parameter
\[
P=C_*\Bigl(\frac{N_\ast\Pi}{g}+\Pi+\tilde b+g\Bigr)
\]
and total $U\le C_*N_\ast\log d\cdot\Lambda_d^2+10g^2+4g\tilde b$, with $\Pi$ and $\Lambda_d$ as in Lemma~\ref{ps:sizes}. With the standard choice, $P=C_*(N_\ast\log^{10}N_\ast/g+\log^{10}N_\ast+\tilde b+g)$ and $U\le C_*N_\ast(\log\log N_\ast)^3+10g^2+4g\tilde b$, after enlarging $C_*$.
\end{lemma}
\begin{proof}
\emph{Setting length.} $|{\rm Var}_a|\le2\lceil N/g\rceil$; by Lemma~\ref{ps:sizes}, $|{\rm Act}_a|=O(dN_\ast\log N_\ast/g+d\log N_\ast)$ and $|{\rm Mark}_a|=O(wdN_\ast\log^2N_\ast/g+wd\log^2N_\ast)$; slot data take $O(\lceil N/g\rceil\log d)$ bits, since each of $f_\iota(v)$, $\pi_\iota(v)$ has at most $d+1$ values; the registers take $\tilde b+g+1$ bits.

\emph{Incident capacity at $a$.} Since $\binom t\mu\le2^t$, $c^{\rm mk}_{a\to b}\le|\mathcal T^{\rm mk}_{a\to b}|$. Then $\sum_b|\mathcal T^{\rm mk}_{a\to b}|\le2|{\rm Mark}_a|$, and $\sum_b|\mathcal T^{\rm mk}_{b\to a}|\le(|{\rm Var}_a|+|{\rm Act}_a|)\Delta(\bar t_2+3)$: a variable or activation bit lies in at most $\Delta$ clauses $D_e$, and each clause carries at most $\bar t_2+3$ marks. By Lemma~\ref{ps:sizes} this is $O((dN_\ast\log N_\ast/g+d\log N_\ast)\,wdX\log^2N_\ast)=O(N_\ast\Pi/g+\Pi)$. For the tree channels, $c^\iota_{a\to b}\le2|\mathcal T^{\rm tr}_{a\to b}|$, and every slot has at most $d-1$ neighbours in $U''$ (they are core neighbours), so $\sum_b(|\mathcal T^{\rm tr}_{a\to b}|+|\mathcal T^{\rm tr}_{b\to a}|)\le2(d-1)|{\rm Slot}_a|$. The chain contributes at most $2(\tilde b+g+1)$.

\emph{Total.} $U=2\sum_{a\ne b}(c^{\rm mk}_{a\to b}+\sum_\iota c^\iota_{a\to b})+2(g-1)(\tilde b+g+1)$. Apply Lemma~\ref{ps:elem}(b) to the mark channels with $M_*=2B_2$ and $T=2|O_2|$: their sum is at most $g^2+2B_2\log(e\max\{1,|O_2|/B_2\})$. By Lemma~\ref{ps:sizes}, $B_2=O(N_\ast\log d\cdot\Lambda_d)$ and $|O_2|/B_2=O(wd\log^2N_\ast)$, as $B_2\ge N_\ast$; since $w\le d$, we have $\log(wd\log^2N_\ast)\le2\Lambda_d$, so this is $g^2+O(N_\ast\log d\cdot\Lambda_d^2)$. For each tree stage, apply it with $M_*=N$ and $T=(d-1)N$, adding at most $\sum\mu^\iota\le N$ mask bits: the sum is at most $g^2+N\log(ed)+N$.
\end{proof}

\subsection{Evaluation and complexity of the decision procedure}\label{ps:sec-cx}

Put $\Psi=N_\ast/\tilde b$. By~\eqref{ps:eq-std}, $\tilde b\le9b_*$, so $\Psi\ge(\log N_\ast)^{900}/9$. Let $\ell\ge0$ be the largest integer with $K_\ell\le\min\{\Psi^{1/9},N_\ast^{1/18}\}$; it exists for $N_\ast\ge N_{\rm thr}$. Put $K=K_\ell$ and $g=3K^8$.

\begin{lemma}\label{ps:Kbounds}
For $N_\ast\ge N_{\rm thr}$:
(a) $K\ge(\log N_\ast)^{24}$ and $K^9\tilde b\le N_\ast$;
(b) $\log K\ge\lambda_\ast/144$, hence $e_\ell\le c_e/\sqrt{\lambda_\ast}$ for an absolute constant $c_e$;
(c) $C_U^\ell\le(\log N_\ast)^{\log C_U}$;
(d) $gP/K\le N_\ast/\log^2N_\ast$ and $U+gP/K+K^2\le2C_*N_\ast(\log\log N_\ast)^3$.
\end{lemma}
\begin{proof}
(a) By maximality, $K_{\ell+1}>m:=\min\{\Psi^{1/9},N_\ast^{1/18}\}$. Lemma~\ref{ps:K}(a) gives $\log K_{\ell+1}\le4\log K_\ell$, so $K>m^{1/4}=\min\{\Psi^{1/36},N_\ast^{1/72}\}\ge(\log N_\ast)^{24}$. Also $K^9\le\Psi$.
(b) We have $\tilde b\le9b_*\le36(B+\log N_\ast)$, so $\Psi\ge N_\ast/(36(B+\log N_\ast))$. Under~\eqref{ps:eq-std}, $N_\ast/(B+\log N_\ast)\ge2$, so $\lambda_\ast\le\log(N_\ast/(B+\log N_\ast))+1$. Hence $\log\Psi\ge\lambda_\ast-7\ge\lambda_\ast/2$ and $\log N_\ast\ge\lambda_\ast/2$ (as $\lambda_\ast\ge14$). So $\log K\ge\frac14\min\{\frac19\log\Psi,\frac1{18}\log N_\ast\}\ge\lambda_\ast/144$. Lemma~\ref{ps:K} gives $e_\ell\le0.83\cdot2^{-\ell/2}$ and $\log K\le(3x_0+6)2^\ell$, so $e_\ell\le0.83\sqrt{144(3x_0+6)/\lambda_\ast}$.
(c) $2^\ell\le\log K\le\log N_\ast$.
(d) By Lemma~\ref{ps:netparams}, $gP/K=O(N_\ast\log^{10}N_\ast/K+K^7\log^{10}N_\ast+K^7\tilde b+K^{15})$. Using (a), $K\le N_\ast^{1/18}$ and $K^7\tilde b\le N_\ast/K^2$, this is $O(N_\ast/(\log N_\ast)^{14}+N_\ast^{15/18})$. Also $10g^2+4g\tilde b=O(N_\ast^{16/18}+N_\ast/K)$ and $K^2\le N_\ast^{1/9}$.
\end{proof}

\begin{proposition}[Decision procedure]\label{ps:decide}
There is an absolute constant $C_2$ such that every instance $\mathcal J$ satisfying~\eqref{ps:eq-std} is decided deterministically in work space $(N_\ast+\|\Phi\|)^{C_2}$ and time $(N_\ast+\|\Phi\|)^{C_2}2^{C_2N_\ast(\log\log N_\ast)^3/\sqrt{\lambda_\ast}}$.
\end{proposition}
\begin{proof}
The preprocessing of $\Phi$ takes time and space polynomial in $\|\Phi\|$. Afterwards $\Phi$ has at most $(2N)^2$ clauses of width at most two and $m_3$ longer clauses of width at most $N$, so its length is $N_\ast^{O(1)}$, and $B\le N_\ast$ by~\eqref{ps:eq-std}.

\emph{Evaluating one network exactly.} Fix all data and a profile. Let $X_{\rm sub}$ be the explicit description of $G$, $c$, $\theta'$, the branch, the leaf (including $\Psi_1$), $\Lambda$, $\rho_h$, $\Lambda'$, $\pi_{\rm sup}$, $\pi$, the layout and the mode; then $\|X_{\rm sub}\|\le N_\ast^{O(1)}$. The procedures of Proposition~\ref{ps:neteval} (membership, $W_a$, $\Psi_{a,b}$, $c_{a,b}$, $f_{a,b}$ modulo $q$) need $s_{\rm loc}=O(P\log N_\ast+\log^2N_\ast)$ bits: decoding a ranked subset takes $O(P\log N_\ast)$ bits, and the counts $I_a,J_a$ take $O(\log N_\ast)$-bit counters. Let $L=\max\{1,\lfloor(U+gP/K)/K^2\rfloor\}$. By Lemma~\ref{ps:Kbounds}(c,d), $32(C_U^\ell K^2L)^2+3\le N_\ast^9$ for $N_\ast\ge N_{\rm thr}$, so Proposition~\ref{ps:neteval} applies to every prime $q\in(N_\ast^9,2N_\ast^9]$ with $w=\lceil\log q\rceil$.

Its space is at most $S_{\rm sub}=e_\ell K^2L+DK^2(\log(L+1)+w)+2gP/K+g\lceil\log K\rceil+O(s_{\rm loc}+\log N_\ast)$. By Lemma~\ref{ps:Kbounds}, $e_\ell K^2L\le2c_eC_*N_\ast(\log\log N_\ast)^3/\sqrt{\lambda_\ast}$, $K^2\le N_\ast^{1/9}$, $g\le3N_\ast^{4/9}$, and $gP/K,s_{\rm loc}\le N_\ast/\log^2N_\ast$; here $s_{\rm loc}=O(P\log N_\ast+\log^2N_\ast)$ with $g\ge(\log N_\ast)^{192}$ and $\tilde b\le N_\ast/(\log N_\ast)^{899}$. Since $\lambda_\ast\le2\log N_\ast$, $S_{\rm sub}=O(N_\ast(\log\log N_\ast)^3/\sqrt{\lambda_\ast})$. By Lemma~\ref{ps:halt}, each run takes $(\|X_{\rm sub}\|+2)2^{O(S_{\rm sub})}$ steps; the lemma applies although $X_{\rm sub}$ lies on a work tape, since the sub-run never modifies it, so the configuration count is unchanged.

The number of terms of $Z(\mathcal N)$ with nonzero product is at most $2^{2N}$ choices of $\xi_2$, times $(e(1+|O_1|/B_1))^{B_1}$ choices of $z$, times $(e(1+|O_2|/B_2))^{B_2}$ choices of $z'$, times $(2(d+2)^2)^{2N}2^N$ choices of tree data. Each term has absolute value at most $2^{B_1+B_2}$. By Lemma~\ref{ps:sizes}, $|Z(\mathcal N)|<2^{N_\ast^2}$. By Fact~\ref{ps:fact-primes} with $Y=N_\ast^9$, the primes in $(N_\ast^9,2N_\ast^9]$ have product greater than $e^{N_\ast^9/4}>2^{N_\ast^2+1}$. Hence the residues determine $Z(\mathcal N)$ by the Chinese remainder theorem, computed in time and space $N_\ast^{O(1)}$ (primes found by trial division).

\emph{Counting.} For one instance $\mathcal J$ the procedure enumerates:
\begin{itemize}
\item at most $(e(d+1))^{5N/(d+1)}=2^{O(N_\ast\log\log N_\ast/\log^2N_\ast)}$ branches (Theorem~\ref{ps:sparsify});
\item at most $2^{O(N_\ast\log\log N_\ast/\log N_\ast)}$ leaves per branch, by~\eqref{ps:eq-leaves};
\item per leaf, at most $\bar r_1(32m_1)^4+2=N_\ast^{O(1)}$ Stage-1 sums (Lemma~\ref{ps:certify}), each a sum over at most $2^{N_\ast/(4\log^2N_\ast)}$ values $\rho_h$;
\item per $(\Lambda,\rho_h)$, at most $\bar r_2(32M_0)^4+2=N_\ast^{O(1)}$ values $T^{\psZ}$;
\item per value $T^{\psZ}$, at most $2^{9N/\log N_\ast}$ pointer tuples and at most $\binom{2B_2+g^2}{g^2}\binom{N+g^2}{g^2}^2=2^{O(N_\ast^{8/9}\log N_\ast)}$ profiles;
\item per network, at most $N_\ast^9$ primes.
\end{itemize}
Every enumeration is depth-first. Lists $\Lambda,\Lambda'$ have $N_\ast^{O(1)}$ bits, and all running sums are kept modulo $2^{p_2}$, with $p_2=O(N_\ast(\log\log N_\ast)^2)$. So the work space is $N_\ast^{O(1)}$ after preprocessing. Every enumeration count is $2^{O(N_\ast\log\log N_\ast/\log N_\ast)}\le2^{O(N_\ast(\log\log N_\ast)^3/\sqrt{\lambda_\ast})}$. Correctness follows from Corollary~\ref{ps:leafcor}, the leaf algorithm of Section~\ref{ps:sec-dec}, and Lemma~\ref{ps:netvalue}.
\end{proof}

\subsection{Proof of Theorem~\ref{ps:main}}\label{ps:sec-proof}

\begin{proof}[Proof of Theorem~\ref{ps:main}]
Let $\rho$ be the first terminal and let $\Phi_T$ be $\Phi$ together with the unit clauses $(x_t)$, $t\in T$. Unit clauses do not change $m_3$, so every formula used below has the same $N_\ast$.

\emph{Small instances.} Hypothesis~\eqref{ps:eq-hyp} is the second part of~\eqref{ps:eq-std}. Suppose~\eqref{ps:eq-std} fails. Under~\eqref{ps:eq-hyp} this happens only if $N_\ast<N_{\rm thr}$. Under $B\le B_0$, it happens only if $N_\ast<N_1(B_0)$ for a constant $N_1(B_0)$. In either case $N\le N_\ast$ is bounded by a constant, and we enumerate all $A\supseteq T$, testing $\Phi$ and connectivity by breadth-first search. This takes time and space $(N+B+\|\Phi\|)^{O(1)}$, with a constant depending on $B_0$.

\emph{Optimization.} Assume~\eqref{ps:eq-std}. Every feasible value lies in $[-N(2^B-1),N(2^B-1)]$. Run Proposition~\ref{ps:decide} on $(G,c,\rho,\Phi_T,N(2^B-1))$; if it is infeasible, report that no feasible set exists. Otherwise, binary search over $\theta$ with $O(B+\log N)$ calls on $(G,c,\rho,\Phi_T,\theta)$ finds ${\rm OPT}=\min\{c(A):T\subseteq A,\ G[A]\text{ connected},\ \Phi(\mathbf 1_A)=1\}$.

\emph{Witness.} Start with $\Phi'=\Phi_T$ and process the vertices $v\notin T$ in order. If $(G,c,\rho,\Phi'\wedge(\neg x_v),{\rm OPT})$ is feasible, replace $\Phi'$ by $\Phi'\wedge(\neg x_v)$; otherwise by $\Phi'\wedge(x_v)$. The invariant ``$(G,c,\rho,\Phi',{\rm OPT})$ is feasible'' is preserved: if excluding $v$ is infeasible, every witness contains $v$. At the end $\Phi'$ fixes every variable, so the set $A$ it fixes to $1$ is feasible with $c(A)\le{\rm OPT}$; hence it is optimal.

In total there are $N+O(B+\log N)$ calls to Proposition~\ref{ps:decide}, each in space $(N_\ast+\|\Phi\|)^{O(1)}$ and time $(N_\ast+\|\Phi\|)^{O(1)}2^{O(N_\ast(\log\log N_\ast)^3/\sqrt{\lambda_\ast})}$, with $\lambda_\ast=\log(2+N_\ast/(B+\log N_\ast))$. Reading the input costs $(N+B+\|\Phi\|)^{O(1)}$.
\end{proof}

\subsection{General clique algorithms}\label{ps:sec-gen}

The proof of Theorem~\ref{ps:main} uses the clique recursion only through Proposition~\ref{ps:neteval}, and it fixes the standard choice of $d,w,X$. Here we replace the recursion by an arbitrary clique algorithm and choose $d,w,X$ according to its savings factor. Let $\theta_\delta$, $\gamma_\delta$ and $\bar e_\delta$ be as in Section~\ref{sec:ant}.

\begin{theorem}[Connected sets under clause constraints, general form]\label{ps:general}
Assume Hypothesis~\ref{hyp:time}, let $0<\delta<1$, and put $\gamma'_\delta=\gamma_\delta/40$. There are a constant $C$, depending only on $\delta$ and on the constants of the hypothesis, and a deterministic algorithm that solves the problem of Theorem~\ref{ps:main} for inputs with $B\le N_\ast^{1-\delta}$ in time
\[
(N_\ast+\|\Phi\|)^{C}\cdot2^{\,C\left(e\,N_\ast(\log(2/e)+\log\log N_\ast)^3\,+\,N_\ast^{1-\gamma'_\delta}\right)},\qquad e=\bar e_\delta(N_\ast).
\]
If Hypothesis~\ref{hyp:space} holds, the same holds for an algorithm that also uses work space at most $(N_\ast+\|\Phi\|)^{C}$; this needs only Hypothesis~\ref{hyp:space}, and then $e$ and $\gamma_\delta$ refer to its sequences.
\end{theorem}

\begin{proof}
In this proof $e$ is the savings factor, and Euler's number is written $\mathrm e$; in the formulas cited from earlier sections, such as~\eqref{ps:eq-leaves}, the letter $e$ is Euler's number. Let $N'$ be a constant, depending only on $\delta$ and on the hypothesis, large enough for the finitely many inequalities marked ``(large $N_\ast$)'' below; each compares $N_\ast^a$ times a polylogarithm of $N_\ast$ with $N_\ast^b$ for some $a<b$. If $N_\ast<N'$, enumerate all sets as in the proof of Theorem~\ref{ps:main}. Otherwise~\eqref{ps:eq-std} holds, since $B\le N_\ast^{1-\delta}$ (large $N_\ast$; we also take $N'\ge N_{\rm thr}$). We follow Sections~\ref{ps:sec-dec}--\ref{ps:sec-proof} with three changes.

\emph{The parameters $d,w,X$.} Compute $\tilde e\in[e,2e]$ and put
\[
d=w=X=\min\Bigl\{\bigl\lceil N_\ast^{\gamma_\delta/20}\bigr\rceil,\ \max\bigl\{\lceil(\log N_\ast)^2\rceil,\ \lceil\log N_\ast/\tilde e\rceil\bigr\}\Bigr\}.
\]
These satisfy~\eqref{ps:eq-dwX}, so Sections~\ref{ps:sec-dec} and~\ref{ps:sec-net}, including Lemmas~\ref{ps:sizes} and~\ref{ps:netparams}, apply. Here $\Pi=d^4\log^3N_\ast\le16N_\ast^{\gamma_\delta/5}\log^3N_\ast$ and $\log d\le\Lambda_d\le\log(2/e)+3\log\log N_\ast+2$.

\emph{The clique size.} Let $\ell$ be the largest index with $K_\ell\le N_\ast^{\theta_\delta}$, and put $K=K_\ell$ and $g=3K^8$. As in Lemma~\ref{ct:K}, $N_\ast^{\gamma_\delta}<K\le N_\ast^{\theta_\delta}\le N_\ast^{1/18}$. Since $\tilde b\le9b_*\le37N_\ast^{1-\delta}$ (large $N_\ast$) and $K^9\le N_\ast^{9\delta/10}$, we have $K^9\tilde b\le N_\ast$ (large $N_\ast$). By Lemma~\ref{ps:netparams},
\[
gP/K=O\bigl(N_\ast\Pi/K+K^7\Pi+K^7\tilde b+K^{15}\bigr)\le N_\ast^{1-\gamma_\delta/2}\qquad(\text{large }N_\ast),
\]
using $\Pi/K\le N_\ast^{-4\gamma_\delta/5}\log^3N_\ast$, $K^7\tilde b\le N_\ast/K^2$ and $K^{15}\le N_\ast^{15/18}$. Also $U+gP/K+K^2\le2C_*N_\ast\log d\cdot\Lambda_d^2$ (large $N_\ast$), since $10g^2+4g\tilde b=O(N_\ast^{8/9}+N_\ast/K)$.

\emph{Evaluating one network.} Fix the data of a network $\mathcal N$ as in Proposition~\ref{ps:decide}, and let $L=\max\{1,\lfloor(U+gP/K)/K^2\rfloor\}$, so $K^2L\le2C_*N_\ast\log d\cdot\Lambda_d^2$. Let $c_q=6C_0+9$; then $(K^2L)^{C_0}\le N_\ast^{c_q}$ (large $N_\ast$), and we use the primes $q\in(N_\ast^{c_q},2N_\ast^{c_q}]$. By Fact~\ref{ps:fact-primes} their product exceeds $e^{N_\ast^{c_q}/4}>2^{N_\ast^2+1}$, so, as in Proposition~\ref{ps:decide}, the residues of $Z(\mathcal N)$ modulo these primes determine it. To compute $Z(\mathcal N)\bmod q$, find a grouping as in the proof of Proposition~\ref{ps:neteval} and evaluate the clique of Fact~\ref{ps:fact-group}(c) with the tables $\widetilde W_\gamma$ of~\eqref{ps:eq-clique-table} reduced modulo $q$:
\begin{itemize}
\item Under Hypothesis~\ref{hyp:time}, run its algorithm with $\lambda=L$ and table length $\lceil\log q\rceil$ in place of $B$ on these residues, and reduce its output modulo $q$. Since the clique value is a polynomial in the table entries with integer coefficients, the result is $Z(\mathcal N)\bmod q$. A query is answered by looping over the settings of the nodes in one group, in time $2^{2gP/K}N_\ast^{O(1)}$, and the grouping is found in time $K^gN_\ast^{O(1)}=2^{O(N_\ast^{4/9}\log N_\ast)}$. By the paragraph on operations in Section~\ref{ct:sec-external}, the network takes time
\[
2^{eK^2L}\bigl(K(L+\log q)\bigr)^{C_0K^2}\,2^{2gP/K}N_\ast^{O(1)}\le2^{2C_*e\,N_\ast\log d\cdot\Lambda_d^2+O(N_\ast^{1-\gamma_\delta/2})}.
\]
\item Under Hypothesis~\ref{hyp:space}, Proposition~\ref{ps:neteval} holds verbatim with ${\rm CLQ}_\ell$ replaced by the procedure of the hypothesis, $s_\ell(L)$ replaced by $eK^2L+C_0K^2(\log(L+1)+w_q)$, where $w_q=\lceil\log q\rceil$ is the register width (not the clause width $w$), and the condition on $q$ replaced by $q\ge(K^2L)^{C_0}$, because its proof uses ${\rm CLQ}_\ell$ only through these properties. With $s_{\rm loc}=O(P\log N_\ast+\log^2N_\ast)$ as in Proposition~\ref{ps:decide}, the space of one run is at most $2C_*e\,N_\ast\log d\cdot\Lambda_d^2+O(N_\ast^{1-\gamma_\delta/2})$ (large $N_\ast$), and by Lemma~\ref{ps:halt} its time is $2^{O(\text{space})}N_\ast^{O(1)}$.
\end{itemize}

\emph{Counting.} As in Proposition~\ref{ps:decide}, one decision enumerates at most $(\mathrm e(d+1))^{5N/(d+1)}$ branches; at most the number~\eqref{ps:eq-leaves} of leaves per branch; per leaf, $N_\ast^{O(1)}$ Stage-1 sums, each over at most $2^{N_\ast/(4X)}$ values $\rho_h$; per $(\Lambda,\rho_h)$, $N_\ast^{O(1)}$ values $T^{\psZ}$; per value, at most $2^{8N\log(2N)/(d+1)}$ pointer tuples and $2^{O(g^2\log N_\ast)}$ profiles; and $N_\ast^{O(1)}$ primes per network. With $d=w=X$ the product of these counts is $2^{O(N_\ast\log N_\ast/d+N_\ast^{8/9}\log N_\ast)}$. Correctness is as in Proposition~\ref{ps:decide}, and the work space outside the network evaluations is $N_\ast^{O(1)}$, as there.

\emph{The bound.} One decision therefore takes time $2^{O(e\,N_\ast\log d\cdot\Lambda_d^2+N_\ast\log N_\ast/d+N_\ast^{1-\gamma_\delta/2})}$. If $d=\lceil\log N_\ast/\tilde e\rceil$, then $N_\ast\log N_\ast/d\le2eN_\ast$. If $d=\lceil(\log N_\ast)^2\rceil$, then $\log N_\ast/\tilde e\le\lceil(\log N_\ast)^2\rceil$, so $N_\ast\log N_\ast/d\le N_\ast/\log N_\ast\le2\tilde eN_\ast\le4eN_\ast$. In both cases $\log d\le\Lambda_d\le\log(2/e)+3\log\log N_\ast+2$, so the time is $2^{O(eN_\ast(\log(2/e)+\log\log N_\ast)^3+N_\ast^{1-\gamma_\delta/2})}$. If $d=\lceil N_\ast^{\gamma_\delta/20}\rceil$, then $\tilde e<\log N_\ast/(N_\ast^{\gamma_\delta/20}-1)\le2N_\ast^{-\gamma_\delta/20}\log N_\ast$, so $e\,N_\ast\log d\cdot\Lambda_d^2=O(N_\ast^{1-\gamma_\delta/20}\log^4N_\ast)$ and $N_\ast\log N_\ast/d\le N_\ast^{1-\gamma_\delta/20}\log N_\ast$; both are at most $N_\ast^{1-\gamma'_\delta}$ (large $N_\ast$). Optimization and the witness are obtained from $N+O(B+\log N)$ decisions exactly as in the proof of Theorem~\ref{ps:main}.
\end{proof}
\endgroup